\documentclass[aps,english,prl,floatfix,amsmath,superscriptaddress,tightenlines,twocolumn,nofootinbib]{revtex4-2}
\usepackage[top=2.5cm, left=2cm, right=2cm, bottom=2.5cm]{geometry} 
\usepackage{xcolor}
\usepackage{comment}
\usepackage{graphicx,amsmath,wasysym}
\usepackage[caption=false]{subfig}
\usepackage{dcolumn}

\usepackage{bm}

\usepackage[colorlinks=true,linkcolor=blue,allcolors=blue]{hyperref}%
\usepackage{natbib}
\usepackage{geometry} 
\usepackage{ifthen}
\usepackage{slashed}
\usepackage{graphicx}
\usepackage{amssymb}
\usepackage{physics}
\usepackage{MnSymbol}
\usepackage{dsfont}
\usepackage{upgreek}
\usepackage{hyperref}
\usepackage{ulem}

\usepackage{booktabs}       
\usepackage{array}

\usepackage{hhline}
\usepackage{bbold}

\usepackage[all,matrix,arrow,curve,arc]{xy}

\usepackage{tikz,xcolor,hyperref}
\usetikzlibrary{decorations.markings}
\usetikzlibrary {arrows.meta}
\usetikzlibrary{patterns}

\definecolor{lime}{HTML}{A6CE39}
\DeclareRobustCommand{\orcidicon}{\hspace{-4pt}
\begin{tikzpicture}
\draw[lime, fill=lime] (0,0)
circle [radius=0.16]
node[white] {\hspace{0.1mm}{\fontfamily{qag}\selectfont \tiny ID}};
\draw[white, fill=white] (-0.07,0.1)
circle [radius=0.01];
\end{tikzpicture}
\hspace{-3.2mm}
}

\foreach \x in {A, ..., Z}{\expandafter\xdef\csname
orcid\x\endcsname{\noexpand\href{https://orcid.org/\csname orcidauthor\x\endcsname}
{\noexpand\orcidicon}}
}

\usepackage{pdfpages} 
\usepackage{pgffor} 
\makeatletter
\AtBeginDocument{\let\LS@rot\@undefined}
\makeatother

\usepackage{xr}
\makeatletter
\newcommand*{\addFileDependency}[1]{
 \typeout{(#1)}
 \@addtofilelist{#1}
  \IfFileExists{#1}{}{\typeout{No file #1.}}
}
\makeatother

\newcommand*{\myexternaldocument}[1]{
    \externaldocument{#1}
    \addFileDependency{#1.tex}
    \addFileDependency{#1.aux}
}
\myexternaldocument{Supplementary}
\usepackage{pdfpages}

\makeatletter
\AtBeginDocument{\let\LS@rot\@undefined}
\makeatother

\begin{document}
\title{Crystalline symmetry fractionalization}

\author{{Susmit Walve}\orcidB{}}
\email{susmit.walve@tifr.res.in}
\affiliation{Department of Theoretical Physics, Tata Institute of
Fundamental Research, Homi Bhabha Road, Colaba, Mumbai 400005, India}

\author{{Naren Manjunath}\orcidD{}}
\email{nmanjunath@perimeterinstitute.ca}
\affiliation{Perimeter Institute for Theoretical Physics, 31 Caroline Street North,
Waterloo, Ontario N2L 2Y5, Canada}

\author{{Avijit Maity}\orcidA{}}
\email{avijit.maity@tifr.res.in}
\affiliation{Department of Theoretical Physics, Tata Institute of
Fundamental Research, Homi Bhabha Road, Colaba, Mumbai 400005, India}

\author{{Vikram Tripathi}\orcidC{}}
\email{vtripathi@theory.tifr.res.in}
\affiliation{Department of Theoretical Physics, Tata Institute of
Fundamental Research, Homi Bhabha Road, Colaba, Mumbai 400005, India}


\begin{abstract}
We study the effect of gauging fractional quantum Hall (FQH) states enriched by crystalline symmetries. We construct a continuum framework for gauging crystalline symmetries and show that such a procedure maps the original FQH phase to one with fracton topological order. We show that the restricted mobility of the excitations regulates the very feasibility of braiding processes. This has a very important consequence -- not all symmetry fluxes become deconfined excitations upon gauging. The reason behind this unexpected result becomes transparent when we examine the procedure of gauging crystalline symmetries on the lattice. We construct crystalline defects in this lattice gauge theory and show that they are indeed fractonic.
\end{abstract}

\maketitle

\textit{Introduction.---}Symmetries endow topological phases with a richer structure -- their excitations can carry fractionalized symmetry quantum numbers \cite{CHEN20173, PhysRevB.100.115147, PhysRevB.93.155121}. For crystalline symmetries, this fractionalization yields additional topological invariants leading to observation of, for example, fractional angular and linear momenta \cite{PhysRevResearch.3.013040}. These invariants are relevant to a broad range of lattice systems and are now becoming experimentally accessible in fractional Chern insulators \cite{doi:10.1126/science.aan8458, cite-key, FCI1}, photonic topological materials \cite{photop, RevModPhys.91.015006, doi:10.1126/science.ado3912, photon1}, and ultracold atoms \cite{RevModPhys.91.015005, ultracold1}. Theory has advanced in parallel, revealing consequences of lattice symmetries for anomalies \cite{PhysRevX.6.041068, SciPostPhys.15.2.051, SciPostPhys.16.3.064, SciPostPhys.19.2.031}, and a complete classification of the associated invariants \cite{manjunath2020classificationfractionalquantumhall, PhysRevResearch.3.013040, PhysRevB.109.035168,calvera2025invariants21dbosoniccrystalline,annurev:/content/journals/10.1146/annurev-conmatphys-062226-113723} has been obtained, some of which have been verified numerically \cite{PhysRevLett.129.275301} in the Hofstadter model \cite{PhysRevB.14.2239}.

Gauging a symmetry is a powerful probe of such phases. It can distinguish symmetry-protected topological phases \cite{PhysRevB.86.115109,PhysRevLett.112.141602, PhysRevB.91.165119} and symmetry fractionalization patterns \cite{CHEN20173, PhysRevB.93.155121, PhysRevB.100.115147}, and generate new topological orders from known ones. Yet the structure of gauged crystalline symmetry-enriched topological (SET) phases remains largely unexplored. In this Letter we show that it differs qualitatively from the internal-symmetry case. Gauging an internal symmetry deconfines its fluxes, which become anyons of a new topological order. Crystalline symmetry fluxes instead have restricted mobility. As a result, their braiding is subtle, and for certain excitations no topological braiding process exists. We establish these results by constructing a gauging framework based on the topological response theory of Ref. \cite{PhysRevResearch.3.013040}, and use a lattice gauge theory to expose the origin of this distinction between internal and spatial symmetries.

\textit{Gauging continuum field theory}.---We focus on a 2+1D bosonic system described by the intrinsic topological order of the Laughlin state at low energies, which is symmetric under the non-Abelian group $\mathbb{Z}^2\rtimes\mathbb{Z}_4$ corresponding to the wallpaper group $p4$.
An extension to more general rotational symmetries is discussed in the Supplemental Material \cite{supp}. While we don't explicitly discuss topological orders other than the Laughlin state, we expect our qualitative results to hold true more generally and we leave their detailed study for future works.

We consider the continuum Lagrangian density previously introduced for static crystalline deformations in \cite{PhysRevResearch.3.013040,PhysRevLett.129.275301}, to describe the $1/2k_1$ Laughlin state with the effects of the given lattice symmetry being captured by the background gauge fields $\vec{R}$, and $\omega$:
\begin{equation}\label{eqn4}
\begin{split}
    \mathcal{L}&=\frac{2k_1}{4\pi}a\wedge da+\frac{k_2}{2\pi}a\wedge d\omega+\frac{1}{2\pi}a\wedge \vec{k}_4.\vec{T}+\frac{k_6}{2\pi}a \wedge A_{XY} \\
    &+\frac{2k_3}{4\pi}\omega\wedge d\omega+\frac{1}{2\pi}\omega\wedge \vec{k}_5.\vec{T}+\frac{k_7}{2\pi}\omega\wedge A_{XY}.
\end{split}
\end{equation}
 Here $\omega$ is the spin connection field, $\vec{R}=[R^x,R^y]^T$ is the coframe field and $a$ is a dynamical $U(1)$ gauge field. The symmetry fluxes $\vec{T}:=d\vec{R}+i\sigma_y\omega\wedge \vec{R}$, $R^C:=d\omega$ and $A_{XY}$ are respectively the torsion, curvature and area element two-forms. Physically, the gauge-invariant parts of $\vec{T}=[T^x,T^y]^T$ and $R^C$ correspond to lattice dislocations and disclinations, respectively. The $T^x$ and $T^y$ components are associated with the dislocations with Burgers vector along the $x-$axis ($x-$dislocations) and $y-$axis ($y-$dislocations), respectively.
 
 The SET phase in Eq. (\ref{eqn4}) is specified by three types of topological parameters: (1) Level $2k_1$ of the bosonic FQH state, specifying the intrinsic topological order. (2) Invariants $k_2, \vec{k}_4$ and $k_6$ (discrete spin, torsion, and area vectors, respectively) characterizing the symmetry fractionalization. (3) SPT invariants $k_3, \vec{k}_5$ and $k_7$.
 The topological coefficients are quantized as follows: $k_1,k_6\in\mathbb{Z}$, $k_2,k_3,k_7\in\mathbb{Z}_4$ and $\vec{k}_5,\vec{k}_4\in\{(0,0), (\frac{1}{2},\frac{1}{2})\}$ \cite{PhysRevResearch.3.013040, PhysRevLett.129.275301} 
 The terms with $k_6$ and $k_7$ have the effect of associating an anyon specified by $k_6 \mod 2k_1$, and an angular momentum specified by $k_7 \mod 4$, to each unit cell. Since our discussion in this Letter treats conservation of area as a constraint, the area terms will effectively result in a uniform background charge density. For simplicity, we will only consider phases with $k_6=k_7=0$ while leaving a careful study of such terms to future work. As we intend to primarily discuss the braiding between defects, we do not expect these area terms to affect our results.
 
 To formulate the exact transformations of the above gauge fields, consider an arbitrary matter theory that is invariant under global translations and rotations corresponding to the $p4$ space group. Requiring local invariance would inevitably lead to gauge transformations that cancel the changes in the matter theory \cite{RevModPhys.48.393,hehl2023lecturespoincaregaugefield,blagojevic2003lecturespoincaregaugetheory}. Eq. (\ref{eqn4}) can then be envisaged as the result of integrating out the matter degrees of freedom and keeping the leading order gradient terms. Our discussion in this Letter treats discrete defects with finite Burgers and Franks vectors as infinitesimal defects in the continuum with near deformation-free conditions $\omega_\mu\approx 0$ and $R^a_\mu\approx l^{-1}\delta^a_\mu$ (we have introduced lattice spacing in the undeformed lattice as a fundamental length scale since the mass dimension of gauge fields is 1). Although such an approximation fails to capture the non-Abelian structure of discrete defects \cite{doi:10.1142/0356}
 , we will see that the disclinations are immobile, having no straightforward notion of braiding. Therefore, in later parts of the paper, we focus only on dislocations, which admit an Abelian description, thereby making our approximation reasonable.
 
Hereafter we will use Greek indices $\mu,\nu,\ldots\in\{t,x,y\}$ for spacetime vector components, Latin indices $i,j,\ldots\in\{x,y\}$ for spatial vector components in the coordinate frame, and Latin indices $a,b,\ldots\in\{x,y\}$ to label spatial components in the crystal's frame \cite{geometricdefects}. We also define the 3-index Levi-Civita symbol as $\epsilon^{txy}=\epsilon^{xyt}=\epsilon^{ytx}=-\epsilon^{yxt}=-\epsilon^{xty}=-\epsilon^{tyx}=1$, and the 2-index Levi-Civita symbol as $\epsilon^{xy}=-\epsilon^{yx}=1$ and $\epsilon^{tx}=\epsilon^{xt}=\epsilon^{ty}=\epsilon^{yt}=0$. Repeated indices are implicitly summed over unless otherwise stated. The coframe field components $R^x_\mu$ and $R^y_\mu$ are the continuum analogs of vectors pointing towards the adjacent atoms of a crystal in the basis of some coordinate chart $x^\mu$ \cite{geometricdefects}, while the spin connection field $\omega_\mu$ is a field that keeps track of the orientation of coordinate axes along the $x^\mu$ axis. An infinitesimal Poincaré transformation in the continuum generates a coordinate transformation $x^a\mapsto x^a+\alpha^a+\int^{\vec{x}}_{\vec{0}}dx_1^b \epsilon^{ab}\beta(x_1)$ where $\alpha^a$ and $\beta$ are the translation and rotation parameters respectively varying with spacetime and $x^a$ are the coordinates in the reference frame of the crystal. The crystalline gauge fields transform as 
\begin{gather}\label{eqn5}
    R^a_{\mu}\to\frac{dx^a}{dx^\mu}\approx R^a_{\mu}+\partial_\mu\alpha^a+l^{-1}\beta\epsilon^{a\mu},\\
    \omega_\mu\to\omega_\mu-\partial_\mu\beta,
\end{gather}
in the infinitesimal-defect approximation.

Since the crystalline symmetry group is discrete, only certain field configurations with quantized fluxes should be included in the configuration space of the continuum gauge fields. To impose this constraint, we embed the discrete groups as $\mathbb{Z}_4\subset U(1)$, $\mathbb{Z}^2\subset \mathbb{R}^2$, and study the symmetry-broken scalar field theory of $\mathcal{L}^G=\mathcal{L}+\mathcal{L}_{\rm{Higgs}}$ to impose flux quantization \cite{PhysRevLett.112.141602,propitius1995topologicalinteractionsbrokengauge} where
\begin{widetext}
\begin{equation}\label{eqn7}
	\mathcal{L}_{\rm{Higgs}}=-|(-i\partial_\mu+R^x_\mu-l^{-1}\omega_\mu y)\Phi_x|^2-|(-i\partial_\mu+R^y_\mu+l^{-1}\omega_\mu x)\Phi_y|^2-v_\omega^2(\partial_\mu \theta+4\omega_\mu)^2
    -\frac{\lambda}{4}(|\Phi_x|^2-v_R^2)^2-\frac{\lambda}{4}(|\Phi_y|^2-v_R^2)^2.
\end{equation}
\end{widetext}
A similar Lagrangian density ($\varphi^a$--XY model) was discussed in \cite{SciPostPhys.15.4.153} to study particle-vortex duality with dipole symmetry. Motivated by the symmetries of harmonic elasticity theory discussed in \cite{PhysRevLett.124.050402}, we introduce new internal degrees of freedom that transform identical to the spatial symmetries. The first two terms in Eq. (\ref{eqn7}) describe scalar fields with a local dipole-like symmetry $\Phi_x\to\Phi_x e^{-i(\alpha^x+\beta y/l)}$ and $\Phi_y\to\Phi_y e^{-i(\alpha^y-\beta x/l)}$; the third term describes a Goldstone field transforming as $\theta\to\theta+4\beta$ and the last two terms are the potential terms that assign a positive amplitude to the $\Phi_x$ and $\Phi_y$ fields in the symmetry-broken phase. $v_\omega$ and $v_R$ are some real constants with mass dimension $\frac{1}{2}$. The inclusion of the Higgs term in the original theory enforces the flux quantization conditions \cite{supp}
\begin{equation}\label{eqn8}
    \int R^C\in\frac{2\pi\mathbb{Z}}{4} \mod{(2\pi)}\ \text{and}\ \int (T^a-l^{-1}\epsilon^{ai}r^i R^C) \in2\pi\mathbb{Z}.
\end{equation}
where $r^i$ are the spatial coordinates in the coordinate chart $x^\mu$. The first expression in Eq. (\ref{eqn8}) describes the condition that the Frank vector that defines the topological charge of a disclination \cite{doi:10.1142/0356} can only be an integer multiple of $\pi/2$ in a square lattice. The second expression indicates that the total contribution to the Burgers vector from dislocations and disclinations is quantized to integer multiples of $2\pi$.

In the Higgs phase, the gauged effective Lagrangian takes the following form (see Supplemental Material \cite{supp} for details): 
\begin{equation}\label{eqn9}
    \mathcal{L}^G=\frac{1}{2\pi}B^a\wedge T^a+\frac{4}{2\pi}b\wedge d\omega+\mathcal{L},
\end{equation}
where the new (dynamical) gauge fields transform as $B^a_{\mu}\to B^a_{\mu}+\partial_\mu\lambda_{a}$ and $b_\mu\to b_\mu+\partial_\mu\lambda+\frac{1}{4l}\epsilon^{ab}\delta^b_\mu\lambda_{a}$. It is evident from Eq. (\ref{eqn9}) that the charges of the gauge fields $B^a$ and $b$ are dislocations and disclinations, respectively. The number of unit cells in a crystal is constant, and including such a restriction in our calculation imposes an additional constraint \cite{supp} 
$T^a_{[at]}-l^{-1}\epsilon^{ai}R^C_{[at]}r^i=0$ (The square brackets around the indices imply that the tensor is completely antisymmetric with respect to those indices). The above derived condition is the well-known result of the crystalline theory: dislocations can glide but not climb in isolation when the creation or annihilation of interstitials is prohibited \cite{PhysRevLett.120.195301, RevModPhys.96.011001}. The motion of an $x-$dislocation along the $y-$direction would result in a current $\frac{\delta\mathcal{L}^G}{\delta B^x_y}=T^x_{[tx]}\neq0$, and hence when considered in isolation, such motion would be forbidden as a result of the above area conservation constraint.

We discuss now the construction of defects corresponding to dislocations and disclinations in the gauged theory. These line defects can be understood as the worldlines of particles which extend through time and are charged under a gauge field \cite{PhysRevB.106.045112}. The dislocation defect with a Burgers vector along the $x-$axis is 
\begin{equation}\label{eqn7a}
    W^x=\exp\Biggl(i\int  dt \ B^x_t(x,y_1)+i\int_{x_1}^{x_2} dx \ B^x_x(x,y_1)\Biggr),
\end{equation}
where, since the gauge field $B^x_y$ corresponds to the current $T^x_{[tx]}$, the defect cannot bend along the $y-$axis because of the constraint discussed in the previous paragraph. Analogously, we can construct a dislocation defect $W^y$ that can move only along the Burgers vector in the $y-$direction. For disclinations, the only possible gauge-invariant defect operator is $W=\exp\left(i\int dt \ b_t\right)$, where the motion in the spatial directions is forbidden because of the unusual gauge transformation property of the $b_\mu$ gauge field. Such defects for which no operator can be constructed to locomote them are known as fractons \cite{RevModPhys.96.011001, PhysRevB.106.045112, PhysRevLett.120.195301, PhysRevLett.124.050402,SciPostPhys.15.4.153}. Though such defects cannot move in isolation, their motion can be facilitated by creating additional excitations. For example, a pair of disclinations separated by some arbitrary distance $x_0$ can move by exchanging dislocations, as can be seen in
\begin{widetext}
    \begin{equation}\label{eqn12}
    W'=\exp \Biggl( ic\int dt \ \left[b_t(x_3+x_0,y)-b_t(x_3,y)\right]\\
    +ic\int_{y_3}^{y_4} dy \ \left[b_y(x_3+x_0,y)-b_y(x_3,y)-\frac{1}{4l}\int_{x_3}^{x_3+x_0}dx' \ B^x_x(x',y)\right] \Biggr),
    \end{equation}
\end{widetext}
(where $c$ is some real constant). A continuous worldline corresponding to the Eq. (\ref{eqn12}) extending from $t\to-\infty$ to $t\to\infty$ with spatial bends along the $y-$axis will be gauge-invariant since the unusual gauge transformation of the $b_y$ field will be canceled by the transformation of the $B_x^x$ field. 

\begin{figure}
\begin{tikzpicture}[scale=0.78]
  \definecolor{custom1}{RGB}{74,80,188}
  \definecolor{custom2}{RGB}{255,173,0}
  \definecolor{custom3}{RGB}{161,255,127}

  \coordinate (A) at (4.00, 2.50);
  \coordinate (B) at (2.50, 1.00);
  \coordinate (C) at (10.00, 1.00);
  \coordinate (D) at (11.50, 2.50);
  \coordinate (E) at (4.01, 4.49);
  \coordinate (F) at (2.51, 2.99);
  \coordinate (G) at (10.01, 2.99);
  \coordinate (H) at (11.51, 4.49);
  \coordinate (Q) at (1.50, 0.50);
  \coordinate (R) at (4.25, 0.50);
  \coordinate (S) at (1.52, 0.51);
  \coordinate (T) at (3.28, 2.30);
  \coordinate (U) at (1.52, 0.48);
  \coordinate (V) at (1.43, 10.34);
  \coordinate (W) at (6.93, 1.14);
  \coordinate (X) at (7.28, 1.51);
  \coordinate (Y) at (7.01, 1.52);
  \coordinate (Z) at (6.65, 1.15);
  \coordinate (AA) at (4.00, 1.79);
  \coordinate (AB) at (4.50, 1.79);
  \coordinate (AC) at (4.00, 1.95);
  \coordinate (AD) at (4.50, 1.95);
  \coordinate (AF) at (5.00, 3.00);
  \coordinate (AG) at (9.00, 2.75);
  \coordinate (AH) at (9.20, 3.95);
  \coordinate (AI) at (9.71, 3.94);
  \coordinate (AJ) at (6.99, 3.52);
  \coordinate (AK) at (6.63, 3.15);
  \coordinate (AL) at (4.00, 3.81);
  \coordinate (AM) at (4.50, 3.81);
  \coordinate (AN) at (6.90, 3.14);
  \coordinate (AO) at (7.25, 3.51);
  \coordinate (I) at (3.99, 6.51);
  \coordinate (K) at (9.19, 5.97);
  \coordinate (L) at (9.70, 5.96);
  \coordinate (AP) at (6.99, 5.54);
  \coordinate (AQ) at (6.64, 5.17);
  \coordinate (AR) at (3.99, 5.83);
  \coordinate (AS) at (4.49, 5.83);
  \coordinate (AT) at (8.37, 6.07);
  \coordinate (AU) at (8.73, 6.43);
  \coordinate (AV) at (2.49, 5.01);
  \coordinate (AW) at (9.99, 5.01);
  \coordinate (AX) at (11.49, 6.51);
  \coordinate (BA) at (8.50, 4.25);
  \coordinate (BB) at (7.00, 5.00);
  \coordinate (BD) at (4.00, 7.96);
  \coordinate (BE) at (4.51, 7.94);
  \coordinate (BF) at (4.00, 7.82);
  \coordinate (BG) at (4.50, 7.82);
  \coordinate (BH) at (8.38, 8.05);
  \coordinate (BI) at (8.73, 8.42);
  \coordinate (BJ) at (7.00, 7.52);
  \coordinate (BK) at (6.64, 7.16);
  \coordinate (BL) at (4.00, 8.50);
  \coordinate (BM) at (2.50, 7.00);
  \coordinate (BN) at (10.00, 7.00);
  \coordinate (BO) at (11.50, 8.50);
  \coordinate (M) at (9.75, 7.00);
  \coordinate (N) at (4.50, 6.75);
  \coordinate (P) at (4.00, 9.97);
  \coordinate (BP) at (4.51, 9.95);
  \coordinate (BQ) at (4.00, 9.83);
  \coordinate (BR) at (4.50, 9.83);
  \coordinate (BS) at (6.88, 9.16);
  \coordinate (BT) at (7.23, 9.53);
  \coordinate (BU) at (7.00, 9.53);
  \coordinate (BV) at (6.64, 9.17);
  \coordinate (BW) at (4.00, 10.51);
  \coordinate (BX) at (2.50, 9.01);
  \coordinate (BY) at (10.00, 9.01);
  \coordinate (BZ) at (11.50, 10.51);
  \coordinate (CA) at (8.50, 9.00);
  \coordinate (CB) at (6.75, 8.75);
  \coordinate (CC) at (8.38, 6.75);
  \coordinate (CD) at (8.38, 6.75);
  \coordinate (CE) at (7.01, 6.86);
  \coordinate (CF) at (7.01, 6.86);
  \coordinate (CG) at (6.96, 2.85);
  \coordinate (CH) at (6.96, 2.85);
  \coordinate (CI) at (1.10, 6.10);
  \coordinate (T_1) at (2.81, 1.96);
  \coordinate (CJ) at (4.00, 8.49);
  \coordinate (CK) at (2.50, 6.99);
  \coordinate (CL) at (10.00, 6.99);
  \coordinate (CM) at (11.50, 8.49);
  \coordinate (CN) at (7.10, 7.60);
  \coordinate (CO) at (6.58, 7.10);
  \coordinate (CP) at (8.80, 8.50);
  \coordinate (CQ) at (8.28, 8.00);
  \coordinate (CR) at (4.63, 7.96);
  \coordinate (CS) at (3.90, 7.95);
  \coordinate (CT) at (4.63, 7.78);
  \coordinate (CU) at (3.90, 7.77);
  \coordinate (CV) at (4.57, 5.85);
  \coordinate (CW) at (3.84, 5.84);
  \coordinate (CX) at (9.82, 5.97);
  \coordinate (CY) at (9.09, 5.96);
  \coordinate (CZ) at (7.07, 5.61);
  \coordinate (DA) at (6.55, 5.11);
  \coordinate (DB) at (8.78, 6.49);
  \coordinate (DC) at (8.26, 5.99);
  \coordinate (DD) at (3.99, 6.51);
  \coordinate (DE) at (2.49, 5.01);
  \coordinate (DF) at (9.99, 5.01);
  \coordinate (DG) at (11.49, 6.51);
  \coordinate (DH) at (4.01, 4.49);
  \coordinate (DI) at (2.51, 2.99);
  \coordinate (DJ) at (10.01, 2.99);
  \coordinate (DK) at (11.51, 4.49);
  \coordinate (DL) at (7.30, 3.55);
  \coordinate (DM) at (6.78, 3.05);
  \coordinate (DN) at (7.07, 3.61);
  \coordinate (DO) at (6.55, 3.11);
  \coordinate (DP) at (4.58, 3.81);
  \coordinate (DQ) at (3.85, 3.80);
  \coordinate (DR) at (9.84, 3.94);
  \coordinate (DS) at (9.10, 3.93);
  \coordinate (DT) at (4.00, 2.50);
  \coordinate (DU) at (2.50, 1.00);
  \coordinate (DV) at (10.00, 1.00);
  \coordinate (DW) at (11.50, 2.50);
  \coordinate (DX) at (7.11, 1.61);
  \coordinate (DY) at (6.59, 1.11);
  \coordinate (DZ) at (7.38, 1.57);
  \coordinate (EA) at (6.86, 1.07);
  \coordinate (EB) at (4.59, 1.81);
  \coordinate (EC) at (3.86, 1.80);
  \coordinate (ED) at (4.66, 2.00);
  \coordinate (EE) at (3.93, 1.99);
  \coordinate (EF) at (4.00, 10.51);
  \coordinate (EG) at (2.50, 9.01);
  \coordinate (EH) at (10.00, 9.01);
  \coordinate (EI) at (11.50, 10.51);
  \coordinate (EJ) at (4.63, 9.80);
  \coordinate (EK) at (3.89, 9.79);
  \coordinate (EL) at (4.61, 9.98);
  \coordinate (EM) at (3.88, 9.98);
  \coordinate (EN) at (7.08, 9.59);
  \coordinate (EO) at (6.56, 9.10);
  \coordinate (EP) at (7.35, 9.56);
  \coordinate (EQ) at (6.83, 9.07);
  \coordinate (ER) at (8.25, 2.50);
  \coordinate (ES) at (8.35, 4.40);
  \coordinate (ET) at (9.15, 6.50);
  \coordinate (EU) at (8.15, 8.50);

  \filldraw[white, pattern color=blue, fill opacity=0.4, pattern=horizontal lines] (A) -- (B) -- (C) -- (D) -- cycle;
  \filldraw[white, pattern color=red, fill opacity=0.4, pattern=north east lines] (DT) -- (DU) -- (DV) -- (DW) -- cycle;
  \draw[fill=white, rotate around={-136.2:(6.85, 1.36)}] (6.85, 1.36) ellipse (0.40 and 0.17);
  \draw[fill=white, rotate around={-136.2:(7.12, 1.32)}] (7.12, 1.32) ellipse (0.40 and 0.17);
  \draw[fill=white, rotate around={-179.4:(4.23, 1.80)}] (4.23, 1.80) ellipse (0.40 and 0.16);
  \draw[-Stealth, >={Stealth[scale=2]}, thick] (Q) -- (R);
  \draw[-Stealth, >={Stealth[scale=2]}, thick] (S) -- (T);
  \draw[-Stealth, >={Stealth[scale=2]}, thick] (U) -- (V);
  \draw[-Stealth, red] (W) -- (X);
  \draw[-Stealth, red] (Y) -- (Z);
  \draw[fill=white, rotate around={-179.4:(4.30, 1.99)}] (4.30, 1.99) ellipse (0.40 and 0.16);
  \draw[-Stealth, blue] (AA) -- (AB);
  \draw[Stealth-, blue] (AC) -- (AD);
  \draw[custom1, very thick, dashed] (AD) .. controls (5.00, 3.00) and (9.00, 2.75) .. (AI);
  \draw[white, fill=white] (CG) circle (0.30);
  \draw[magenta, very thick, dashed] (AJ) -- (Y);
  \draw[magenta, very thick, dashed] (AN) -- (W);
  \draw[custom1, very thick, dashed] (AL) -- (AA);
  \filldraw[white, pattern color=blue, fill opacity=0.4, pattern=horizontal lines] (E) -- (F) -- (G) -- (H) -- cycle;
  \filldraw[white, pattern color=red, fill opacity=0.4, pattern=north east lines] (DH) -- (DI) -- (DJ) -- (DK) -- cycle;
  \draw[fill=white, rotate around={-179.4:(9.47, 3.94)}] (9.47, 3.94) ellipse (0.40 and 0.16);
  \draw[fill=white, rotate around={-179.4:(4.22, 3.80)}] (4.22, 3.80) ellipse (0.40 and 0.16);
  \draw[fill=white, rotate around={-136.2:(7.04, 3.30)}] (7.04, 3.30) ellipse (0.40 and 0.17);
  \draw[Stealth-, blue] (AH) -- (AI);
  \draw[fill=white, rotate around={-136.2:(6.81, 3.36)}] (6.81, 3.36) ellipse (0.40 and 0.17);
  \draw[-Stealth, red] (AJ) -- (AK);
  \draw[-Stealth, blue] (AL) -- (AM);
  \draw[-Stealth, red] (AN) -- (AO);
  \draw[magenta, very thick, dashed] (AT) .. controls (8.50, 4.25) and (7.00, 5.00) .. (AN);
  \draw[magenta, very thick, dashed] (AP) -- (AJ);
  \draw[custom1, very thick, dashed] (AR) -- (AL);
  \draw[custom1, very thick, dashed] (L) -- (AI);
  \filldraw[white, pattern color=blue, fill opacity=0.4, pattern=horizontal lines] (I) -- (AV) -- (AW) -- (AX) -- cycle;
  \filldraw[white, pattern color=red, fill opacity=0.4, pattern=north east lines] (DD) -- (DE) -- (DF) -- (DG) -- cycle;
  \draw[fill=white, rotate around={-179.4:(4.21, 5.84)}] (4.21, 5.84) ellipse (0.40 and 0.16);
  \draw[fill=white, rotate around={-179.4:(9.46, 5.96)}] (9.46, 5.96) ellipse (0.40 and 0.16);
  \draw[fill=white, rotate around={-136.2:(6.81, 5.36)}] (6.81, 5.36) ellipse (0.40 and 0.17);
  \draw[fill=white, rotate around={-136.2:(8.52, 6.24)}] (8.52, 6.24) ellipse (0.40 and 0.17);
  \draw[-Stealth, red] (AT) -- (AU);
  \draw[magenta, very thick, dashed] (BH) -- (AT);
  \draw[-Stealth, red] (AP) -- (AQ);
  \draw[Stealth-, blue] (K) -- (L);
  \draw[-Stealth, blue] (AR) -- (AS);
  \draw[custom1, very thick, dashed] (AR) -- (BF);
  \draw[white, fill=white] (CC) circle (0.20);
  \draw[custom1, very thick, dashed] (L) .. controls (9.75, 7.00) and (4.50, 6.75) .. (BE);
  \draw[white, fill=white] (CE) circle (0.30);
  \draw[magenta, very thick, dashed] (AP) -- (BJ);
  \filldraw[white, pattern color=blue, fill opacity=0.4, pattern=horizontal lines] (BL) -- (BM) -- (BN) -- (BO) -- cycle;
  \filldraw[white, pattern color=red, fill opacity=0.4, pattern=north east lines] (CJ) -- (CK) -- (CL) -- (CM) -- cycle;
  \draw[fill=white, rotate around={-136.2:(6.84, 7.35)}] (6.84, 7.35) ellipse (0.40 and 0.17);
  \draw[fill=white, rotate around={-136.2:(8.54, 8.25)}] (8.54, 8.25) ellipse (0.40 and 0.17);
  \draw[fill=white, rotate around={-179.4:(4.27, 7.95)}] (4.27, 7.95) ellipse (0.40 and 0.16);
  \draw[Stealth-, blue] (BD) -- (BE);
  \draw[fill=white, rotate around={-179.4:(4.27, 7.77)}] (4.27, 7.77) ellipse (0.40 and 0.16);
  \draw[-Stealth, blue] (BF) -- (BG);
  \draw[-Stealth, red] (BJ) -- (BK);
  \draw[-Stealth, red] (BH) -- (BI);
  \draw[custom1, very thick, dashed] (BQ) -- (BF);
  \draw[custom1, very thick, dashed] (BP) -- (BE);
  \draw[magenta, very thick, dashed] (BU) -- (BJ);
  \draw[magenta, very thick, dashed] (BH) .. controls (8.50, 9.00) and (6.75, 8.75) .. (BS);
  \filldraw[white, pattern color=red, fill opacity=0.4, pattern=north east lines] (BW) -- (BX) -- (BY) -- (BZ) -- cycle;
  \filldraw[white, pattern color=blue, fill opacity=0.4, pattern=horizontal lines] (EF) -- (EG) -- (EH) -- (EI) -- cycle;
  \draw[fill=white, rotate around={-136.2:(6.82, 9.34)}] (6.82, 9.34) ellipse (0.40 and 0.17);
  \draw[fill=white, rotate around={-179.4:(4.26, 9.79)}] (4.26, 9.79) ellipse (0.40 and 0.16);
  \draw[fill=white, rotate around={-136.2:(7.09, 9.31)}] (7.09, 9.31) ellipse (0.40 and 0.17);
  \draw[-Stealth, red] (BU) -- (BV);
  \draw[-Stealth, red] (BS) -- (BT);
  \draw[-Stealth, blue] (BQ) -- (BR);
  \draw[fill=white, rotate around={-179.4:(4.24, 9.98)}] (4.24, 9.98) ellipse (0.40 and 0.16);
  \draw[Stealth-, blue] (P) -- (BP);
  \node[above, font=\Large] at (CI) {$t$};
  \node[above, font=\Large] at (T_1) {$y$};
  \node[below, font=\Large] at (R) {$x$};
  \node[above, text=custom1] at (ER) {$\mathbf{W_1^x}$};
  \node[above, text=magenta] at (ES) {$\mathbf{W_1^y}$};
  \node[above, text=custom1] at (ET) {$\mathbf{W_2^x}$};
  \node[above, text=magenta] at (EU) {$\mathbf{W_2^y}$};
\end{tikzpicture}
\caption{The temporal slices of the braiding procedure we evaluate on the ground state of our theory are illustrated. The process begins with the creation of particle-antiparticle dislocation pairs with $x-$ and $y-$Burgers vectors (blue and red arrows, respectively). Under area-conservation constraints, dislocations can only move along their Burgers vectors. Subject to such a restriction, there are two ways to form loops: one in which the loops are interlocked, corresponding to a nontrivial linking number, and the other in which we get two separate loops.}
	\label{fig3}
\end{figure}
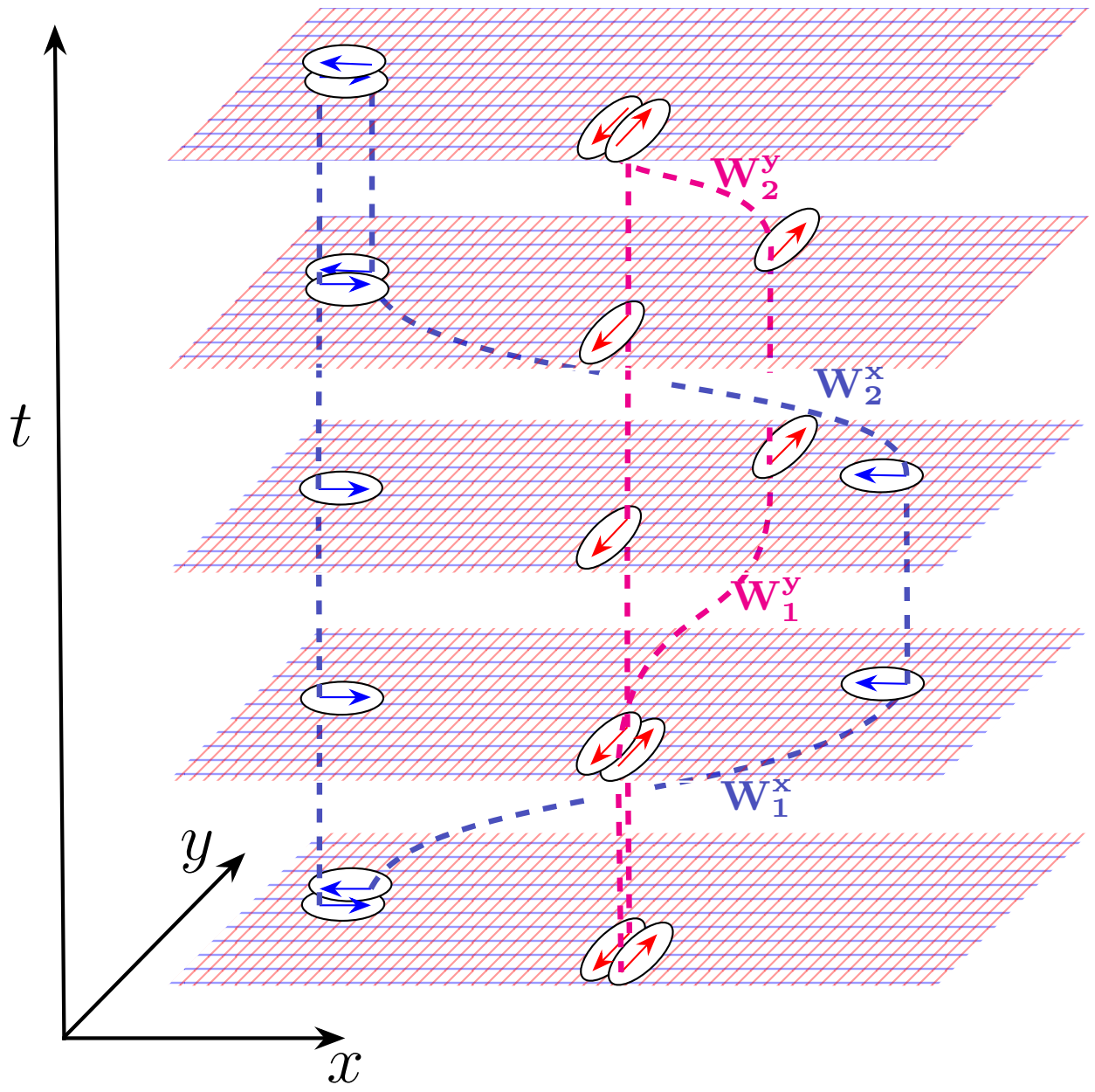

\textit{Braiding of defects}.--- Gauging of global symmetries is a powerful technique that maps different theories to distinct topologically ordered phases with the braiding properties of their gauge fluxes acting as physical probes for classifying them \cite{PhysRevB.86.115109, PhysRevLett.112.141602, CHEN20173, PhysRevB.91.165119,PhysRevB.100.115147}.  Ref. \cite{PhysRevB.100.195136} discusses certain conditions under which it is physically meaningful to braid excitations with restricted mobility: (1) The braiding process needs to be a sequence of local moves on each excitation, with the length scale over which we perform the braiding being much larger than the length scale of each local move. (2) A local move can only be in the neighborhood of a single excitation. (3) The action of braiding should not depend on small deformations of the path. The only statistical processes that satisfy these conditions are the exchanges between anyon - anyon, dislocation - anyon, and $x-$dislocation - $y-$dislocation.  

The Lagrangian density Eq. (\ref{eqn9}) is of the form $\mathcal{L}^G=\frac{\epsilon^{ij}}{4\pi}c^I_i\partial_t c^J_j K^{IJ}+\frac{\epsilon^{ij}}{2\pi}c^I_t F^J_{[ij]} K^{IJ}$ where the gauge field $c^I_\mu\in\{a_\mu,\omega_\mu,R^a_\mu,B^a_\mu,b_\mu\}$ and $F^I_{[ij]}$ is the corresponding two-form. To proceed with quantizing the theory, we use the Dirac brackets in the classical theory to impose the canonical quantization relations
\begin{equation}\label{eqn13}
    [c^I_{x}(\mathbf{r}),c^J_{y}(\mathbf{r'})]=2\pi i(K^{-1})^{IJ}\delta^2(\mathbf{r}-\mathbf{r'}),
\end{equation}
in the quantum theory. The details of quantizing the theory subject to various constraints on the phase space have been discussed in SM \cite{supp}.

The braiding procedure begins by creating quasiparticle-quasihole pairs of $x-$ and $y-$dislocations at some time. The worldlines of all the quasiparticles are propagated for some time, as shown in Fig. \ref{fig3}, before annihilating at some point in the future. The propagation of the worldlines can proceed in two distinct ways, $W_1^x W_1^y W_2^x W_2^y$ or $W_1^x W_1^y W_2^y W_2^x$, which correspond to the cases where the loops are linked or unlinked, respectively. The difference in phases accumulated during the two processes can be obtained using Eq. (\ref{eqn13}) and the Baker–Campbell–Hausdorff formula:
\begin{equation}\label{eqn14}
    \theta=\frac{2\pi k_4^x k_4^y}{2 k_1}=\frac{2\pi (k_{F4}^{x} k_{F4}^y+k_{F4}^x k_{I4}^y+k_{I4}^x k_{F4}^y+k_{I4}^x k_{I4}^y)}{2 k_1},
\end{equation}
where $k_{F4}^{x/y}:=k_4^{x/y}\mod{1}$ and $k_{I4}^{x/y}:=k_4^{x/y}-k_{F4}^{x/y}$ are the fractional and integer parts of $k_4^{x/y}$ respectively. It is evident from Eq. (\ref{eqn14}) that the braiding of dislocations in the $(k_4^x,k_4^y)$ state can be equivalently be interpreted as the braiding of dislocations in a $(k_{F4}^x,k_{F4}^y)$ state, together with $k_{I4}^x$ elementary Laughlin anyons attached to the $y-$dislocation and $k_{I4}^y$ elementary Laughlin $U(1)$ anyons attached to the $x-$dislocation. Therefore, the unique braiding statistics for dislocations in the four-fold symmetric lattice are $\theta\in\{0,\frac{2\pi}{8k_1}\}$. For instance, in the $1/2$ Laughlin state with $k_1=1$, $x$- and $y$-dislocations have a mutual braiding phase $\pi/4$, whereas two Laughlin quasiparticles (in this case, semions) have mutual braiding phase $\pi$. 
Unique values of dislocation braiding for different rotational symmetries have been shown in Table \ref{table1}. While this mutual statistics between dislocations has also been obtained in \cite{PhysRevResearch.3.013040}, the key outcome of our analysis is the absence of braiding between any other defect pairs; a fact that cannot be appreciated without taking the dynamics of the gauge fields into account. In other words, the restricted mobility of the excitations in the gauged theory puts a strong constraint on what quasiparticle braidings are allowed.

In phases with $k_1=0$, the canonical quantization of the classical theory using Dirac brackets imposes the trivial commutation relations $[B^x_x(\mathbf{r}),B^y_y(\mathbf{r}')]=[B^y_x(\mathbf{r}),B^x_y(\mathbf{r}')]=0$. Therefore, while the excitations remain fractonic in these phases, braiding an $x-$dislocation with a $y-$dislocation yields trivial statistics.

\begin{table}[]
    \centering
    \begin{tabular}{|c|c|c|c|}
    \hline
    \hline
        M &  Possible distinct braiding statistics ($\times \frac{2\pi}{2k_1}$)\\
        \hline
        2 & $\{[1,0,0,0], \ [1,\frac{1}{2},0,0],\  [1,0,\frac{1}{2},0],\ [1,\frac{1}{2},\frac{1}{2}, \frac{1}{4}]\}$\\
        3 & $\{[1,0,0,0],\ [1,\frac{1}{3},\frac{1}{3},\frac{1}{9}],\ [1,\frac{2}{3},\frac{2}{3},\frac{4}{9}]\}$\\
        4 & $\{[1,0,0,0],\ [1,\frac{1}{2},\frac{1}{2},\frac{1}{4}]\}$\\
        6 & $\{[1,0,0,0]\}$\\
        \hline
        \hline
    \end{tabular}
    \caption{Summary of the phases that can be distinguished by braiding excitations of crystalline gauge theory while taking into consideration the fractonic nature of disclinations and restricted mobility of dislocations. The order of the rotation subgroup is labeled by $M$. A phase labeled by $[\alpha,\beta,\gamma,\delta]$ should be interpreted as a state with the braiding statistics of the interchanges between anyon -- anyon, $x-$dislocation -- anyon, $y-$dislocation -- anyon, and $x-$dislocation -- $y-$dislocation being $\frac{2\pi\alpha}{2k_1}$, $\frac{2\pi\beta}{2k_1}$, $\frac{2\pi\gamma}{2k_1}$, and $\frac{2\pi\delta}{2k_1}$ respectively.}
    \label{table1}
\end{table}

\textit{Lattice gauge theory}.---
The surprising fact that gauging the crystalline global symmetries -- evidently internal symmetries in our continuum theory -- results in fractionally charged fractons instead of anyons is ultimately traceable to the fact that the dynamical gauge fields $a_\mu$ are not independent of the $B_{\mu}^{a}$ (see discussion following Eq. (\ref{eqn9})). To see this more clearly, we revisit the gauging procedure for the crystalline symmetry $G=\mathbb{Z}^2\rtimes\mathbb{Z}_4$ in a quantum system \cite{PhysRevX.5.011024,CHEN20173}. Consider a two-dimensional simplicial complex $\Lambda$ where an arbitrary orientation is assigned to each 1-simplex or edge ($e$), and the matter degrees of freedom are defined on the 0-simplexes or vertices ($v$). A general Hamiltonian $\hat{H}$ can be defined as a Hermitian operator acting on the Hilbert space $\mathcal{H}=\otimes_v \mathcal{H}_v$. The global action of some group element $g\in G$ will be of the form $U(g)=\otimes_v U_v(g)$ where $U_v(g)$ is the onsite action of the symmetry group. To make the global symmetry local, a Hilbert space $\mathcal{H}^G_e$ is defined on each edge $e$ with the space spanned by states of the form $|g\rangle_{g\in G}$. The free set of generators for the group $G$ includes clockwise rotation $r$, right translation $R$, and up translation $U$. Any group element can be denoted as $g=x_1^{i_1}x_2^{i_2}\ldots x_k^{i_k}$ where the product is called a word and the constituent generators $x_i$ are called letters. The group presentation in terms of the generators is given by
\begin{equation}\label{eqn1}
    G=(r, R, U  ; \ r^4,\ rRr^{-1}U,\  rUr^{-1}R^{-1}, \ RUR^{-1}U^{-1}),
\end{equation}
where the words after the semicolon denote the group relations. Any two words that can be simplified to the same word using the relations correspond to the same group element. For example, the words $RRRrR^{-1}R^{-1}R^{-1}$ and $R^3 U^3 r$ denote the same group element. Correspondingly, the states in $\mathcal{H}^G_e$ labeled by such equivalent words need to be identified. The relations in Eq. (\ref{eqn1}) can be used to reduce any general word in the group $G$ to the form $R^a U^b r^c$ where $a,b\in\mathbb{Z}$ and $c\in\mathbb{Z}_4$. Therefore, distinct states in the space can be labeled by $|a,b,c\rangle$. We can also define the operators 
\begin{equation}\label{eqn2}
\begin{split}
    &\hat{N}^e_R|a,b,c\rangle_e=a|a,b,c\rangle_e, \quad\hat{N}^e_U|a,b,c\rangle_e=b|a,b,c\rangle_e, \\
    &\hat{N}^e_r|a,b,c\rangle_e=c|a,b,c\rangle_e,
\end{split}
\end{equation}
on any edge $e$. In the context of crystalline theory, the operators in the first line of Eq. (\ref{eqn2}) measure the plastic part of the displacement field between the sites at the two ends of the edge. The displacement field of a particle at some lattice site can be written as $\vec{u}=\vec{u}_{elastic}+\vec{u}_{plastic}$ where the mean value of the first term is $\vec{0}$ over long times. The plastic component serves as the translation gauge field because it captures the ambiguity in labeling lattice sites \cite{doi:10.1142/0356}. The operator in the second line of Eq. (\ref{eqn2}) measures the relative orientation of the coordinate axes at the two vertices that the edge connects.

We now demonstrate that the Hilbert space that we have obtained as a result of following the usual gauging prescription contains spurious states, which have no physical analog. Consider the state $|000\rangle_{e_1}\otimes|000\rangle_{e_2}\otimes\ldots\otimes|00(\pm1)\rangle_{\bar{e}_1}\otimes|00(\pm1)\rangle_{\bar{e}_2}\otimes\ldots\otimes|000\rangle_{e_n}$ in the edge Hilbert space $\otimes_e \mathcal{H}^G_e$ of the simplicial complex $\Lambda$ illustrated in Fig. \ref{fig2}, where the states on all edges are trivial except at the edges $\{\bar{e}_i\}$ that lie on the pink dotted line that extends from some 2-simplex to infinity which have a rotational strain of fixed magnitude. The sign of the rotational strain on the edges will be positive or negative depending on whether the orientation of the edge is from left to right of the pink-dotted line or right to left, respectively. If $\mathcal{C}$ is some closed path in $\Lambda$ such that it includes odd number of edges belonging to $\{\bar{e}_i\}$, then the string of operators $\sum_{e\in\mathcal{C}}\pm\hat{N}^e_R$, $\sum_{e\in\mathcal{C}}\pm\hat{N}^e_U$ and $\sum_{e\in\mathcal{C}}\pm\hat{N}^e_r$ will act on the state to give $0$, $0$ and $\pm 1$ respectively. The sign in front of the operators will depend on whether the orientation of $e$ is parallel or anti-parallel to $\mathcal{C}$. The construction of rotational strain in a real crystal involves removing an angular wedge of atoms and stitching the open edges together. Such a procedure must simultaneously result in a radially increasing plastic displacement; hence, the state mentioned above, with $\sum_{e\in\mathcal{C}}\pm\hat{N}^e_R=0$ and  $\sum_{e\in\mathcal{C}}\pm\hat{N}^e_U=0$ but $\sum_{e\in\mathcal{C}}\pm\hat{N}^e_r\neq0$, is unphysical.

The reason why the above procedure fails to construct the correct Hilbert space is that the gauging of spatial symmetries involves certain subtleties that are absent in the gauging of internal symmetries \cite{LectureA}. The configurations obtained by applying a rotational transformation in space can also be obtained by acting with a local translation at each site. For example, consider a square lattice in which we rotate the coordinate axes at each lattice site clockwise by $\pi/2$. An equivalent symmetry transformation involves implementing a local translation of $(-i\sigma_y-1)\vec{r}$ at all lattice sites $\vec{r}$ where $\sigma_y$ is the Pauli-y matrix. Similar nuances contrasting spatial and internal symmetries have been discussed in \cite{PhysRevLett.88.101602}, leading to outcomes such as the number of Goldstone modes expected from spontaneous breaking of spatial symmetry being less than the number of independent generators of the group. 

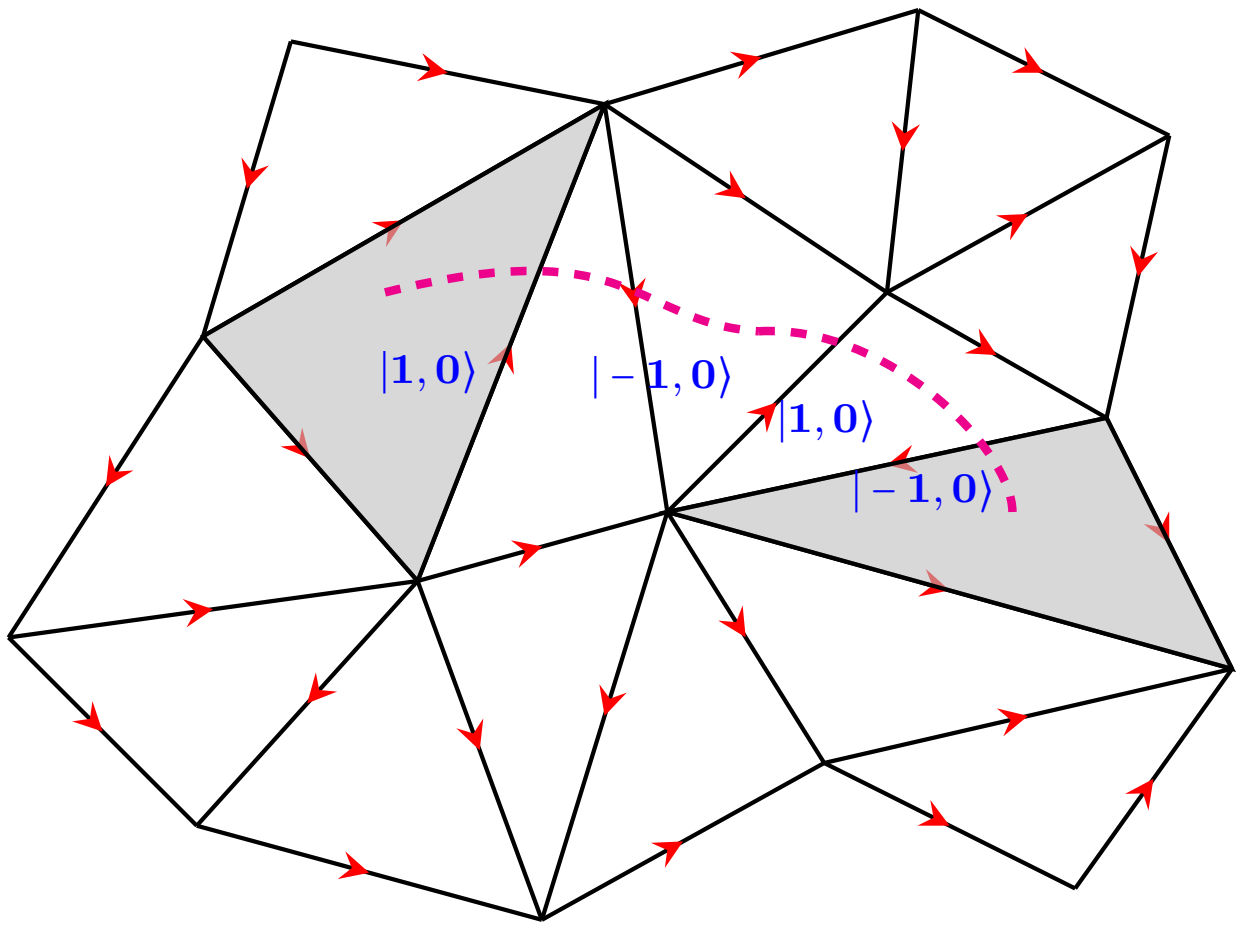
\begin{figure}
\begin{tikzpicture}[scale=0.83,thick,decoration={
    markings,
    mark=at position 0.5 with {\arrow[red,scale=1.3]{stealth}}}]
  \coordinate (A) at (5.00, 8.75);
  \coordinate (B) at (4.30, 6.4);
  \coordinate (C) at (6.01, 4.45);
  \coordinate (D) at (4.25, 2.50);
  \coordinate (E) at (7.00, 1.75);
  \coordinate (F) at (9.25, 3.00);
  \coordinate (G) at (11.25, 2.00);
  \coordinate (H) at (7.50, 8.25);
  \coordinate (I) at (10.00, 9.00);
  \coordinate (J) at (12.00, 8.00);
  \coordinate (K) at (12.50, 3.75);
  \coordinate (L) at (11.50, 5.75);
  \coordinate (M) at (8.0, 5);
  \coordinate (N) at (9.75, 6.75);
  \coordinate (O) at (2.75, 4.00);
  \coordinate (P) at (5.75, 6.75);
  \coordinate (Q) at (8.73, 6.44);
  \coordinate (R) at (7.75, 7.25);
  \coordinate (S) at (7.75, 6.50);
  \coordinate (T) at (10.75, 5.00);
  \coordinate (U) at (9.75, 6.50);
  \coordinate (V) at (10.75, 5.50);
  \coordinate (W) at (6.1, 5.8);
  \coordinate (X) at (7.96, 5.76);
  \coordinate (Y) at (9.27, 5.41);
  \coordinate (Z) at (10.04, 4.85);

  \draw[postaction=decorate] (A) -- (B);
  \draw[postaction=decorate](B) -- (C);
  \draw[postaction=decorate](C) -- (D);
  \draw[postaction=decorate](D) -- (E);
  \draw[postaction=decorate](E) -- (F);
  \draw[postaction=decorate](F) -- (G);
  \draw[postaction=decorate](A) -- (H);
  \draw[postaction=decorate](H) -- (I);
  \draw[postaction=decorate](I) -- (J);
  \draw[postaction=decorate](G) -- (K);
  \draw[postaction=decorate](J) -- (L);
  \draw[postaction=decorate](L) -- (K);
  \draw[postaction=decorate](B) -- (H);
  \draw[postaction=decorate](C) -- (H);
  \draw[postaction=decorate](C) -- (E);
  \draw[postaction=decorate](C) -- (M);
  \draw[postaction=decorate](M) -- (F);
  \draw[postaction=decorate](H) -- (M);
  \draw[postaction=decorate](M) -- (N);
  \draw[postaction=decorate](M) -- (E);
  \draw[postaction=decorate](N) -- (L);
  \draw[postaction=decorate](I) -- (N);
  \draw[postaction=decorate](H) -- (N);
  \draw[postaction=decorate](N) -- (J);
  \draw[postaction=decorate](M) -- (K);
  \draw[postaction=decorate](F) -- (K);
  \draw[postaction=decorate](L) -- (M);
  \draw[postaction=decorate](B) -- (O);
  \draw[postaction=decorate](O) -- (D);
  \draw[postaction=decorate](O) -- (C);
  \filldraw[fill=lightgray, fill opacity=0.6] (H) -- (B) -- (C) -- cycle;
  \filldraw[fill=lightgray, fill opacity=0.6] (M) -- (K) -- (L) -- cycle;
  \draw[magenta, ultra thick, dashed] (P) .. controls (7.75, 7.25) and (7.75, 6.50) .. (Q);
  \draw[magenta, ultra thick, dashed] (Q) .. controls (9.75, 6.50) and (10.75, 5.50) .. (T);
  \node[above, text=blue, font=\footnotesize] at (W) {$\mathbf{|1,0\rangle}$};
  \node[above, text=blue, font=\footnotesize] at (X) {$\mathbf{|-1,0\rangle}$};
  \node[above, text=blue, font=\footnotesize] at (Y) {$\mathbf{|1,0\rangle}$};
  \node[above, text=blue, font=\footnotesize] at (Z) {$\mathbf{|-1,0\rangle}$};
\end{tikzpicture}
\caption{A pair of $x-$dislocation defects can be created in the graph $\Lambda$ by applying consecutive edges with the operator $T^e_{\pm1,0}$ where the sign depends on the orientation of the edge. The dotted pink line represents the path along which the dislocations were separated. The gray triangles at the ends of the path depict the dislocation defects. Moving any one of the dislocations to the adjacent triangle can be achieved by the local operation $T^e_{\pm1,0}$ on one of the triangle's edges. The non-trivial states encoded by the edges intersected by the pink dashed line are shown in blue text.}
\label{fig1}
\end{figure}

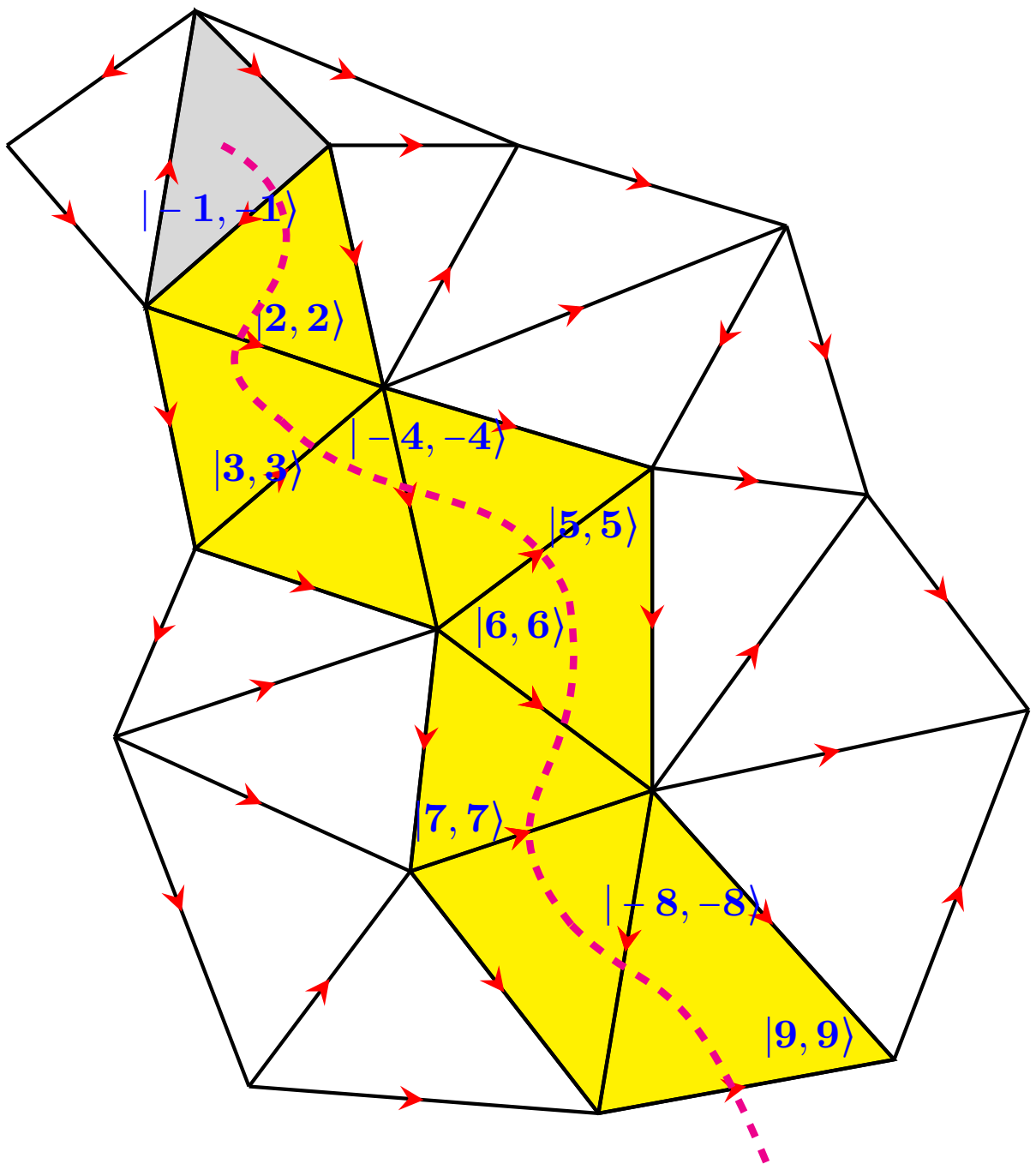
\begin{figure}
\usetikzlibrary{decorations.markings}
\usetikzlibrary {arrows.meta}
\begin{tikzpicture}[scale=0.83,thick,decoration={
    markings,
    mark=at position 0.5 with {\arrow[red,scale=1.3]{stealth}}}]
  \coordinate (A) at (5.50, 9.25);
  \coordinate (B) at (3.79, 7.75);
  \coordinate (C) at (6.00, 7.00);
  \coordinate (D) at (4.25, 5.50);
  \coordinate (E) at (6.50, 4.75);
  \coordinate (F) at (3.50, 3.75);
  \coordinate (G) at (6.25, 2.50);
  \coordinate (H) at (8.50, 6.25);
  \coordinate (I) at (7.25, 9.25);
  \coordinate (J) at (9.75, 8.50);
  \coordinate (K) at (8.50, 3.25);
  \coordinate (L) at (10.50, 6.00);
  \coordinate (M) at (4.75, 0.50);
  \coordinate (N) at (8.00, 0.25);
  \coordinate (O) at (4.25, 10.50);
  \coordinate (P) at (10.75, 0.75);
  \coordinate (Q) at (12.00, 4.00);
  \coordinate (R) at (2.50, 9.25);
  \coordinate (S) at (4.48, 8.30);
  \coordinate (U) at (5.23, 7.28);
  \coordinate (V) at (4.84, 5.89);
  \coordinate (W) at (6.42, 6.18);
  \coordinate (X) at (7.96, 5.36);
  \coordinate (Y) at (7.28, 4.43);
  \coordinate (Z) at (6.71, 2.63);
  \coordinate (AA) at (8.79, 1.85);
  \coordinate (AB) at (9.97, 0.62);
  \coordinate (AC) at (4.50, 9.25);
  \coordinate (AD) at (5.00, 8.00);
  \coordinate (AE) at (5.00, 9.00);
  \coordinate (AF) at (5.25, 8.50);
  \coordinate (AG) at (5.05, 6.69);
  \coordinate (AH) at (4.75, 7.50);
  \coordinate (AI) at (4.25, 7.25);
  \coordinate (AJ) at (7.73, 5.01);
  \coordinate (AK) at (6.00, 5.75);
  \coordinate (AL) at (7.25, 6.25);
  \coordinate (AM) at (7.75, 2.00);
  \coordinate (AN) at (8.00, 3.25);
  \coordinate (AO) at (6.75, 3.25);
  \coordinate (AP) at (9.58, -0.25);
  \coordinate (AQ) at (8.50, 1.25);
  \coordinate (AR) at (8.75, 1.75);

  \filldraw[fill=lightgray,fill opacity=0.6] (O) -- (B) -- (A) -- cycle;
  \filldraw[fill=yellow] (A) -- (B) -- (C) -- cycle;
  \filldraw[fill=yellow] (B) -- (D) -- (C) -- cycle;
  \filldraw[fill=yellow] (C) -- (D) -- (E) -- (G) -- (N) -- (P) -- (K) -- (H) -- cycle;
  \draw[postaction=decorate](A) -- (B);
  \draw[postaction=decorate](B) -- (C);
  \draw[postaction=decorate](A) -- (C);
  \draw[postaction=decorate](B) -- (D);
  \draw[postaction=decorate](D) -- (C);
  \draw[postaction=decorate](D) -- (E);
  \draw[postaction=decorate](C) -- (E);
  \draw[postaction=decorate](D) -- (F);
  \draw[postaction=decorate](F) -- (E);
  \draw[postaction=decorate](E) -- (G);
  \draw[postaction=decorate](F) -- (G);
  \draw[postaction=decorate](C) -- (H);
  \draw[postaction=decorate](E) -- (H);
  \draw[postaction=decorate](C) -- (I);
  \draw[postaction=decorate](I) -- (J);
  \draw[postaction=decorate](J) -- (H);
  \draw[postaction=decorate](C) -- (J);
  \draw[postaction=decorate](A) -- (I);
  \draw[postaction=decorate](E) -- (K);
  \draw[postaction=decorate](G) -- (K);
  \draw[postaction=decorate](K) -- (L);
  \draw[postaction=decorate](H) -- (L);
  \draw[postaction=decorate](H) -- (K);
  \draw[postaction=decorate](J) -- (L);
  \draw[postaction=decorate](F) -- (M);
  \draw[postaction=decorate](M) -- (G);
  \draw[postaction=decorate](M) -- (N);
  \draw[postaction=decorate](K) -- (N);
  \draw[postaction=decorate](G) -- (N);
  \draw[postaction=decorate](B) -- (O);
  \draw[postaction=decorate](O) -- (A);
  \draw[postaction=decorate](O) -- (I);
  \draw[postaction=decorate](N) -- (P);
  \draw[postaction=decorate](K) -- (P);
  \draw[postaction=decorate](P) -- (Q);
  \draw[postaction=decorate](L) -- (Q);
  \draw[postaction=decorate](K) -- (Q);
  \draw[postaction=decorate](O) -- (R);
  \draw[postaction=decorate](R) -- (B);
  \draw[postaction=decorate](E) -- (H);
  \draw[postaction=decorate](C) -- (E);
  \draw[postaction=decorate](G) -- (K);
  \draw[postaction=decorate](E) -- (K);
  \draw[postaction=decorate](K) -- (N);
  \node[above, text=blue] at (S) {$\mathbf{|-1,-1\rangle}$};
  \node[above, text=blue] at (U) {$\mathbf{|2,2\rangle}$};
  \node[above, text=blue] at (V) {$\mathbf{|3,3\rangle}$};
  \node[above, text=blue] at (W) {$\mathbf{|-4,-4\rangle}$};
  \node[above, text=blue] at (X) {$\mathbf{|5,5\rangle}$};
  \node[above, text=blue] at (Y) {$\mathbf{|6,6\rangle}$};
  \node[above, text=blue] at (Z) {$\mathbf{|7,7\rangle}$};
  \node[above, text=blue] at (AA) {$\mathbf{|-8,-8\rangle}$};
  \node[above, text=blue] at (AB) {$\mathbf{|9,9\rangle}$};
  \draw[magenta, ultra thick, dashed] (AC) .. controls (5.00, 9.00) and (5.25, 8.50) .. (AD);
  \draw[magenta, ultra thick, dashed] (AD) .. controls (4.75, 7.50) and (4.25, 7.25) .. (AG);
  \draw[magenta, ultra thick, dashed] (AG) .. controls (6.00, 5.75) and (7.25, 6.25) .. (AJ);
  \draw[magenta, ultra thick, dashed] (AJ) .. controls (8.00, 3.25) and (6.75, 3.25) .. (AM);
  \draw[magenta, ultra thick, dashed] (AM) .. controls (8.50, 1.25) and (8.75, 1.75) .. (AP);
\end{tikzpicture}
\caption{A disclination defect can be constructed in a physical material by removing a wedge of atoms. Analogous construction in the simplicial complex $\Lambda$ involves introducing a radially increasing plastic displacement in consecutive edges. The pink dotted line represents the disclination cut. The yellow triangles depict the 2-simplexes with nonzero plastic displacement, whereas the gray triangle depicts the disclination defect.}
	\label{fig2}
\end{figure}

To incorporate the interdependence of the configurations obtained by local rotations and local translations into our gauge theory on $\Lambda$, we replace the space $\mathcal{H}^G_e$ with a smaller space $\mathcal{H}^{G_{space}}_e$ that is spanned by states of the form $\{|a,b\rangle\}$ where $a,b\in\mathbb{Z}$.  The states in the Hilbert space describing dislocation and disclination defects have been shown in Figs. \ref{fig1} and \ref{fig2}. We define the operator $\hat{T}^e_{m,n}|a,b\rangle_e=|a+m,b+n\rangle_e,$ where $m,n\in\mathbb{Z}$. Applying the operator $\hat{T}^e_{\pm 1,0}$ on the edge of the triangle at the end of the string in Fig. \ref{fig1} moves the dislocation excitation to the adjacent triangle, where the sign of the plastic displacement is dependent on the orientation of the edge. Therefore, dislocations appear as deconfined excitations upon gauging crystalline symmetries. Note that we have not imposed lattice site number conservation in the above construction, and hence, the motion of dislocations is not restricted to a line.

On the other hand, a disclination is a nonlocal defect characterized by a string of radially increasing plastic displacements extending from the disclination point to infinity, see Fig. \ref{fig2}. There is no local operator that moves the defect without the simultaneous creation of additional excitations (see Supplemental Material \cite{supp} for details of creating defects and moving them). Hence, it appears as a fracton in the gauged crystalline theory.

\textit{Discussion}.--- We constructed a procedure for gauging crystalline SETs in the continuum and showed that the gauge theory is fractonic, i.e., not all symmetry fluxes of the crystalline SET phase become deconfined excitations. We presented a prescription for braiding certain excitations that abides by the mobility limitations.  The underlying mechanism behind the gauged SET's unusual characteristics becomes clear upon carefully examining the crystalline symmetry gauging procedure on the lattice.

The crystalline equivalence principle studied in Refs.~\cite{PhysRevX.8.011040,Else2019DN,Manjunath2023mzm} states that there is in general a one-to-one correspondence between the classifications of topological phases with a spatial symmetry $G$ and with an effective internal symmetry $G_{\text{eff}}$, with concrete algebraic formulas relating $G_{\text{eff}}$ to $G$. Given that gauged crystalline SET phases are fractonic rather than exhibiting conventional topological order, it would be interesting to understand how our results relate to the crystalline equivalence principle. The results discussed in the continuum description are calculated by using the approximation that the space is near-defect-free, and an analysis considering large defects (and their non-Abelian characteristics) would be an important step forward. The significant difference in outcomes between the gauging procedure we discussed here and the prescription for gauging internal symmetries deserves a more detailed study. For example, the latter yields excitations labeled by the group's conjugacy classes. While this classification is believed to hold for crystalline symmetries, our construction is distinct in that we correctly treat rotation defects not as independent but as non-local configurations of the translation gauge field. In phases with non-Abelian topological order, a crude deterministic way to move an anyon $a$ is to create a short string $a-a^{-1}$ from the vacuum and fuse the $a^{-1}$ with the original $a$ anyon; hence moving $a$ by the length of the short string. When $a$ is non-Abelian, the fusion step need not give the identity, and repeated fusions result in a string of fusion products of $a \times a^{-1}$ along the direction of motion. This is reminiscent of the fractonic nature of disclinations, in that moving a disclination creates additional dislocations.\\

S.W. would like to thank Shiraz Minwalla for useful discussions. This work is supported by the Department of Atomic Energy, Government of India, under Project Identification Number RTI-4012. Research at Perimeter Institute is supported in part by the Government of Canada through the Department of Innovation, Science and Economic Development; and by the Province of Ontario through the Ministry of Colleges, Universities, Research Excellence and Security.

\bibliography{refs}
\onecolumngrid 
\setcounter{equation}{0}
\renewcommand{\theequation}{EM\arabic{equation}}
\setcounter{figure}{0}
\renewcommand{\thefigure}{EM\arabic{figure}}
\appendix
\section{End Matter}
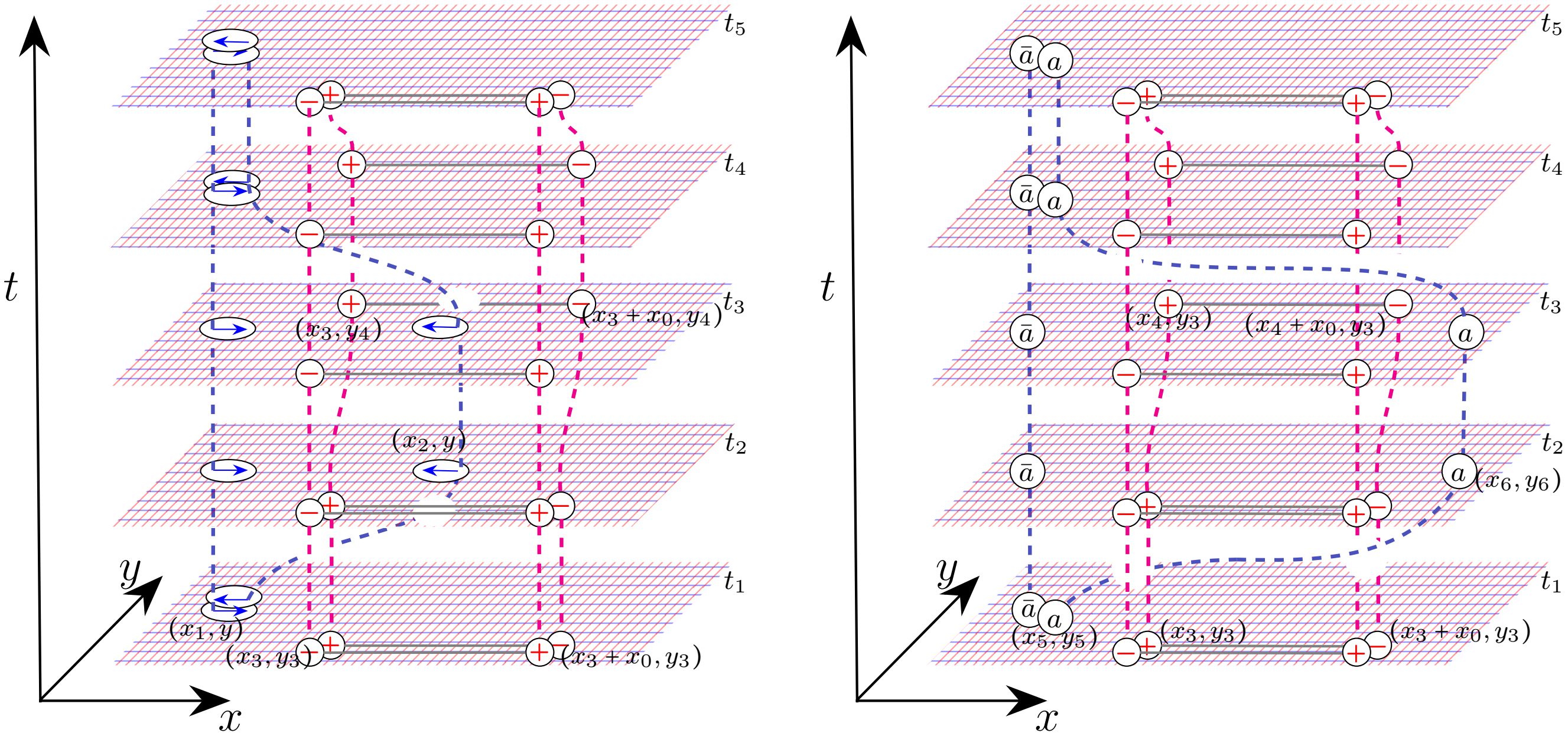
\begin{figure}[!h]
\hspace{-2cm}
\begin{minipage}[b]{.4\textwidth}
\begin{tikzpicture}[scale=0.78]
  \definecolor{custom1}{RGB}{74,80,188}
  \definecolor{custom2}{RGB}{255,173,0}
  \definecolor{custom3}{RGB}{161,255,127}

  \coordinate (A) at (4.00, 2.50);
  \coordinate (B) at (2.50, 1.00);
  \coordinate (C) at (10.00, 1.00);
  \coordinate (D) at (11.50, 2.50);
  \coordinate (E) at (4.014158, 4.490069);
  \coordinate (F) at (2.514158, 2.990069);
  \coordinate (G) at (10.014158, 2.990069);
  \coordinate (H) at (11.514158, 4.490069);
  \coordinate (Q) at (1.50, 0.50);
  \coordinate (R) at (4.25, 0.50);
  \coordinate (S) at (1.517211, 0.510315);
  \coordinate (T) at (3.277814, 2.295436);
  \coordinate (U) at (1.520085, 0.475962);
  \coordinate (V) at (1.430068, 10.33941);
  \coordinate (AA) at (4.00, 1.79);
  \coordinate (AB) at (4.50, 1.79);
  \coordinate (AC) at (4.00, 1.95);
  \coordinate (AD) at (4.50, 1.95);
  \coordinate (AF) at (5.00, 3.00);
  \coordinate (AG) at (7.50, 2.75);
  \coordinate (AH) at (7.00, 3.81);
  \coordinate (AI) at (7.512753, 3.797759);
  \coordinate (AL) at (4.00, 3.81);
  \coordinate (AM) at (4.50, 3.81);
  \coordinate (I) at (3.985863, 6.512508);
  \coordinate (K) at (6.991705, 5.872439);
  \coordinate (L) at (7.504458, 5.860198);
  \coordinate (AR) at (3.991705, 5.832439);
  \coordinate (AS) at (4.491705, 5.832439);
  \coordinate (AV) at (2.485863, 5.012508);
  \coordinate (AW) at (9.985863, 5.012508);
  \coordinate (AX) at (11.485863, 6.512508);
  \coordinate (BD) at (3.998918, 7.955912);
  \coordinate (BE) at (4.511671, 7.943671);
  \coordinate (BF) at (3.998918, 7.815912);
  \coordinate (BG) at (4.498918, 7.815912);
  \coordinate (BL) at (4.003075, 8.495981);
  \coordinate (BM) at (2.503075, 6.995981);
  \coordinate (BN) at (10.003075, 6.995981);
  \coordinate (BO) at (11.503075, 8.495981);
  \coordinate (M) at (7.75, 7.00);
  \coordinate (N) at (4.50, 6.75);
  \coordinate (P) at (3.998918, 9.965912);
  \coordinate (BP) at (4.511671, 9.953671);
  \coordinate (BQ) at (3.998918, 9.825912);
  \coordinate (BR) at (4.498918, 9.825912);
  \coordinate (BW) at (4.003075, 10.505981);
  \coordinate (BX) at (2.503075, 9.005981);
  \coordinate (BY) at (10.003075, 9.005981);
  \coordinate (BZ) at (11.503075, 10.505981);
  \coordinate (CC) at (8.38, 6.75);
  \coordinate (CD) at (8.38, 6.75);
  \coordinate (CI) at (1.10, 6.10);
  \coordinate (T_1) at (2.811619, 1.959492);
  \coordinate (CJ) at (4.002403, 8.493971);
  \coordinate (CK) at (2.502403, 6.993971);
  \coordinate (CL) at (10.002403, 6.993971);
  \coordinate (CM) at (11.502403, 8.493971);
  \coordinate (CR) at (4.634213, 7.956043);
  \coordinate (CS) at (3.901778, 7.94796);
  \coordinate (CT) at (4.634213, 7.776043);
  \coordinate (CU) at (3.901778, 7.76796);
  \coordinate (CV) at (4.574213, 5.846043);
  \coordinate (CW) at (3.841778, 5.83796);
  \coordinate (CX) at (7.624213, 5.866043);
  \coordinate (CY) at (6.891778, 5.85796);
  \coordinate (DD) at (3.985863, 6.512508);
  \coordinate (DE) at (2.485863, 5.012508);
  \coordinate (DF) at (9.985863, 5.012508);
  \coordinate (DG) at (11.485863, 6.512508);
  \coordinate (DH) at (4.014158, 4.490069);
  \coordinate (DI) at (2.514158, 2.990069);
  \coordinate (DJ) at (10.014158, 2.990069);
  \coordinate (DK) at (11.514158, 4.490069);
  \coordinate (DP) at (4.584866, 3.805166);
  \coordinate (DQ) at (3.852432, 3.797083);
  \coordinate (DR) at (7.636154, 3.802697);
  \coordinate (DS) at (6.903719, 3.794613);
  \coordinate (DT) at (4.00, 2.50);
  \coordinate (DU) at (2.50, 1.00);
  \coordinate (DV) at (10.00, 1.00);
  \coordinate (DW) at (11.50, 2.50);
  \coordinate (EB) at (4.594866, 1.805166);
  \coordinate (EC) at (3.862432, 1.797083);
  \coordinate (ED) at (4.664866, 1.995166);
  \coordinate (EE) at (3.932432, 1.987083);
  \coordinate (EF) at (4.003075, 10.505981);
  \coordinate (EG) at (2.503075, 9.005981);
  \coordinate (EH) at (10.003075, 9.005981);
  \coordinate (EI) at (11.503075, 10.505981);
  \coordinate (EJ) at (4.626613, 9.797024);
  \coordinate (EK) at (3.894178, 9.788941);
  \coordinate (EL) at (4.610189, 9.983836);
  \coordinate (EM) at (3.877754, 9.975753);
  \coordinate (L_1) at (7.549884, 5.876912);
  \coordinate (AI_1) at (7.558179, 3.854473);
  \coordinate (Y) at (5.68, 1.01);
  \coordinate (W_1) at (5.689224, 1.297178);
  \coordinate (Y_1) at (5.689224, 1.297178);
  \coordinate (W) at (8.989224, 1.297178);
  \coordinate (X) at (8.989224, 1.297178);
  \coordinate (Z) at (8.783045, 1.291076);
  \coordinate (Y_2) at (5.883045, 1.291076);
  \coordinate (AJ) at (8.981886, 1.011017);
  \coordinate (AK) at (5.689224, 3.297178);
  \coordinate (AN) at (5.689224, 3.297178);
  \coordinate (AQ) at (8.989224, 3.297178);
  \coordinate (AT) at (8.989224, 3.297178);
  \coordinate (BB) at (5.883045, 3.291076);
  \coordinate (BH) at (8.783045, 3.291076);
  \coordinate (BJ) at (5.311438, 2.733144);
  \coordinate (BT) at (8.981886, 3.011017);
  \coordinate (AO) at (9.083045, 6.191076);
  \coordinate (AP) at (9.289224, 6.197178);
  \coordinate (AU) at (5.989224, 6.197178);
  \coordinate (BA) at (5.989224, 6.197178);
  \coordinate (BI) at (9.289224, 6.197178);
  \coordinate (BK) at (6.183045, 6.191076);
  \coordinate (BS) at (5.98, 5.91);
  \coordinate (BU) at (9.281886, 5.911017);
  \coordinate (BV) at (9.083045, 8.191076);
  \coordinate (CA) at (9.289224, 8.197178);
  \coordinate (CB) at (5.989224, 8.197178);
  \coordinate (CE) at (5.989224, 8.197178);
  \coordinate (CF) at (9.289224, 8.197178);
  \coordinate (CG) at (6.183045, 8.191076);
  \coordinate (CH) at (5.98, 7.91);
  \coordinate (CN) at (9.281886, 7.911017);
  \coordinate (CO) at (8.783045, 9.191076);
  \coordinate (CP) at (8.989224, 9.197178);
  \coordinate (CQ) at (5.689224, 9.197178);
  \coordinate (CZ) at (5.689224, 9.197178);
  \coordinate (DA) at (8.989224, 9.197178);
  \coordinate (DB) at (5.883045, 9.191076);
  \coordinate (DC) at (5.68, 8.91);
  \coordinate (DL) at (8.981886, 8.911017);
  \coordinate (DM) at (5.70, 3.11);
  \coordinate (DN) at (5.70, 1.49);
  \coordinate (DO) at (9.00, 3.11);
  \coordinate (DX) at (9.00, 1.49);
  \coordinate (DY) at (5.769561, 2.709579);
  \coordinate (DZ_1) at (5.677823, 3.015576);
  \coordinate (DZ) at (5.68326, 3.510855);
  \coordinate (EA) at (5.99326, 5.990855);
  \coordinate (EN_1) at (5.63, 4.50);
  \coordinate (EP_1) at (6.00, 4.75);
  \coordinate (EN) at (8.98326, 3.510855);
  \coordinate (EO) at (8.93, 4.50);
  \coordinate (EP) at (9.30, 4.75);
  \coordinate (EQ) at (9.29326, 5.990855);
  \coordinate (ER) at (7.38, 3.27);
  \coordinate (ES) at (6.964035, 3.18655);
  \coordinate (ET) at (7.78, 6.25);
  \coordinate (EU) at (7.283678, 6.260558);
  \coordinate (EV) at (6.00, 8.00);
  \coordinate (EW) at (6.00, 6.38);
  \coordinate (EX) at (9.30, 8.00);
  \coordinate (EY) at (9.30, 6.38);
  \coordinate (EZ) at (5.98, 6.91);
  \coordinate (FA) at (6.02, 6.81);
  \coordinate (FB) at (6.00, 8.40);
  \coordinate (FC) at (6.00, 8.75);
  \coordinate (FD) at (5.722667, 8.635333);
  \coordinate (FE) at (9.30, 8.40);
  \coordinate (FF) at (9.30, 8.75);
  \coordinate (FG) at (9.022667, 8.635333);
  \coordinate (FH) at (8.98, 9.01);
  \coordinate (FI) at (5.38, 0.91);
  \coordinate (FJ) at (5.389224, 1.197178);
  \coordinate (FK) at (5.389224, 1.197178);
  \coordinate (FL) at (8.689224, 1.197178);
  \coordinate (FM) at (8.689224, 1.197178);
  \coordinate (FN) at (8.483045, 1.191076);
  \coordinate (FO) at (5.583045, 1.191076);
  \coordinate (FP) at (8.681886, 0.911017);
  \coordinate (FS) at (5.389224, 3.197178);
  \coordinate (FT) at (5.389224, 3.197178);
  \coordinate (FU) at (8.689224, 3.197178);
  \coordinate (FV) at (8.689224, 3.197178);
  \coordinate (FW) at (5.583045, 3.191076);
  \coordinate (FX) at (8.483045, 3.191076);
  \coordinate (FY) at (5.38, 2.91);
  \coordinate (FZ) at (8.681886, 2.911017);
  \coordinate (GA) at (5.389224, 5.197178);
  \coordinate (GB) at (5.389224, 5.197178);
  \coordinate (GC) at (8.689224, 5.197178);
  \coordinate (GD) at (8.689224, 5.197178);
  \coordinate (GE) at (5.583045, 5.191076);
  \coordinate (GF) at (8.483045, 5.191076);
  \coordinate (GG) at (5.38, 4.91);
  \coordinate (GH) at (8.681886, 4.911017);
  \coordinate (GI) at (5.389224, 7.197178);
  \coordinate (GJ) at (5.389224, 7.197178);
  \coordinate (GK) at (8.689224, 7.197178);
  \coordinate (GL) at (8.689224, 7.197178);
  \coordinate (GM) at (5.583045, 7.191076);
  \coordinate (GN) at (8.483045, 7.191076);
  \coordinate (GO) at (5.38, 6.91);
  \coordinate (GP) at (8.681886, 6.911017);
  \coordinate (GQ) at (5.389224, 9.097178);
  \coordinate (GR) at (5.389224, 9.097178);
  \coordinate (GS) at (8.689224, 9.097178);
  \coordinate (GT) at (8.689224, 9.097178);
  \coordinate (GU) at (5.583045, 9.091076);
  \coordinate (GV) at (8.483045, 9.091076);
  \coordinate (GW) at (5.38, 8.81);
  \coordinate (GX) at (8.681886, 8.811017);
  \coordinate (GY) at (8.68, 3.01);
  \coordinate (GZ) at (8.68, 1.39);
  \coordinate (HA) at (5.38, 3.01);
  \coordinate (HB) at (5.38, 1.39);
  \coordinate (HC) at (8.68, 5.01);
  \coordinate (HD) at (8.68, 3.39);
  \coordinate (HE) at (5.38, 5.01);
  \coordinate (HF) at (5.38, 3.39);
  \coordinate (HG) at (8.68, 7.01);
  \coordinate (HH) at (8.68, 5.39);
  \coordinate (HI) at (5.38, 7.01);
  \coordinate (HJ) at (5.38, 5.39);
  \coordinate (HK) at (8.68, 9.01);
  \coordinate (HL) at (8.68, 7.39);
  \coordinate (HM) at (5.38, 9.01);
  \coordinate (HN) at (5.38, 7.39);
  \coordinate (HO) at (3.90, 1.20);
  \coordinate (HP) at (7.10, 3.90);
  \coordinate (HQ) at (4.80, 0.80);
  \coordinate (HR) at (10.00, 0.80);
  \coordinate (HS) at (5.80, 5.50);
  \coordinate (HT) at (10.30, 5.70);

  \filldraw[white, pattern color=blue, fill opacity=0.4, pattern=horizontal lines] (A) -- (B) -- (C) -- (D) -- cycle;
  \filldraw[white, pattern color=red, fill opacity=0.4, pattern=north east lines] (DT) -- (DU) -- (DV) -- (DW) -- cycle;
  \draw[fill=white, rotate around={-179.367681:(4.228649, 1.801125)}] (4.228649, 1.801125) ellipse (0.4 and 0.160837);
  \draw[-{Stealth[scale=2]}, thick] (Q) -- (R);
  \draw[-{Stealth[scale=2]}, thick] (S) -- (T);
  \draw[-{Stealth[scale=2]}, thick] (U) -- (V);
  \draw[fill=white, rotate around={-179.367681:(4.298649, 1.991125)}] (4.298649, 1.991125) ellipse (0.4 and 0.160837);
  \draw[-Stealth, blue] (AA) -- (AB);
  \draw[Stealth-, blue] (AC) -- (AD);
  \draw[custom1, very thick, dashed] (AD) .. controls (5.00, 3.00) and (7.50, 2.75) .. (AI);
  \draw[white, fill=white, rotate around={-125.843728:(6.081522, 8.050538)}] (6.081522, 8.050538) ellipse (0.3 and 0.244831);
  \draw[custom1, very thick, dashed] (AL) -- (AA);
  \filldraw[white, pattern color=blue, fill opacity=0.4, pattern=horizontal lines] (E) -- (F) -- (G) -- (H) -- cycle;
  \filldraw[white, pattern color=red, fill opacity=0.4, pattern=north east lines] (DH) -- (DI) -- (DJ) -- (DK) -- cycle;
  \draw[fill=white, rotate around={-179.367681:(7.269937, 3.798655)}] (7.269937, 3.798655) ellipse (0.4 and 0.160837);
  \draw[fill=white, rotate around={-179.367681:(4.218649, 3.801125)}] (4.218649, 3.801125) ellipse (0.4 and 0.160837);
  \draw[Stealth-, blue] (AH) -- (AI);
  \draw[-Stealth, blue] (AL) -- (AM);
  \draw[custom1, very thick, dashed] (AR) -- (AL);
  \draw[custom1, very thick, dashed] (L_1) -- (AI_1);
  \filldraw[white, pattern color=blue, fill opacity=0.4, pattern=horizontal lines] (I) -- (AV) -- (AW) -- (AX) -- cycle;
  \filldraw[white, pattern color=red, fill opacity=0.4, pattern=north east lines] (DD) -- (DE) -- (DF) -- (DG) -- cycle;
  \draw[fill=white, rotate around={-179.367681:(4.207995, 5.842001)}] (4.207995, 5.842001) ellipse (0.4 and 0.160837);
  \draw[fill=white, rotate around={-179.367681:(7.257995, 5.862001)}] (7.257995, 5.862001) ellipse (0.4 and 0.160837);
  \draw[magenta, very thick, dashed] (BH) -- (AT);
  \draw[Stealth-, blue] (K) -- (L);
  \draw[-Stealth, blue] (AR) -- (AS);
  \draw[custom1, very thick, dashed] (AR) -- (BF);
  \draw[white, fill=white] (CC) circle (0.20);
  \filldraw[white, pattern color=blue, fill opacity=0.4, pattern=horizontal lines] (BL) -- (BM) -- (BN) -- (BO) -- cycle;
  \filldraw[white, pattern color=red, fill opacity=0.4, pattern=north east lines] (CJ) -- (CK) -- (CL) -- (CM) -- cycle;
  \draw[fill=white, rotate around={-179.367681:(4.267995, 7.952001)}] (4.267995, 7.952001) ellipse (0.4 and 0.160837);
  \draw[Stealth-, blue] (BD) -- (BE);
  \draw[fill=white, rotate around={-179.367681:(4.267995, 7.772001)}] (4.267995, 7.772001) ellipse (0.4 and 0.160837);
  \draw[-Stealth, blue] (BF) -- (BG);
  \draw[gray, thick] (BK) -- (AO);
  \draw[white, fill=white, rotate around={178.781348:(7.531839, 6.255279)}] (7.531839, 6.255279) ellipse (0.3 and 0.168488);
  \draw[custom1, very thick, dashed] (BQ) -- (BF);
  \draw[custom1, very thick, dashed] (BP) -- (BE);
  \filldraw[white, pattern color=red, fill opacity=0.4, pattern=north east lines] (BW) -- (BX) -- (BY) -- (BZ) -- cycle;
  \filldraw[white, pattern color=blue, fill opacity=0.4, pattern=horizontal lines] (EF) -- (EG) -- (EH) -- (EI) -- cycle;
  \draw[fill=white, rotate around={-179.367681:(4.260396, 9.792982)}] (4.260396, 9.792982) ellipse (0.4 and 0.160837);
  \draw[-Stealth, blue] (BQ) -- (BR);
  \draw[fill=white, rotate around={-179.367681:(4.243971, 9.979794)}] (4.243971, 9.979794) ellipse (0.4 and 0.160837);
  \draw[Stealth-, blue] (P) -- (BP);
  \node[above, font=\Large] at (CI) {$t$};
  \node[above, font=\Large] at (T_1) {$y$};
  \node[below, font=\Large] at (R) {$x$};
  \draw[fill=white] (W_1) circle (0.20);
  \draw[fill=white] (W) circle (0.20);
  \draw[gray, thick] (Y_2) -- (Z);
  \node[above, text=red, font=\large] at (Y) {$\mathbf{+}$};
  \node[above, text=red, font=\large] at (AJ) {$\mathbf{-}$};
  \draw[fill=white] (AK) circle (0.20);
  \draw[white, fill=white, rotate around={-168.655984:(7.172017, 3.228275)}] (7.172017, 3.228275) ellipse (0.3 and 0.212137);
  \draw[fill=white] (AQ) circle (0.20);
  \draw[gray, thick] (BB) -- (BH);
  \node[above, text=red, font=\large] at (BT) {$\mathbf{-}$};
  \draw[magenta, very thick, dashed] (AO) -- (AP);
  \draw[fill=white] (AU) circle (0.20);
  \draw[fill=white] (BI) circle (0.20);
  \node[above, text=red, font=\large] at (BS) {$\mathbf{+}$};
  \node[above, text=red, font=\large] at (BU) {$\mathbf{-}$};
  \draw[magenta, very thick, dashed] (BV) -- (CA);
  \draw[fill=white] (CB) circle (0.20);
  \draw[fill=white] (CF) circle (0.20);
  \draw[gray, thick] (CG) -- (BV);
  \node[above, text=red, font=\large] at (CH) {$\mathbf{+}$};
  \node[above, text=red, font=\large] at (CN) {$\mathbf{-}$};
  \draw[magenta, very thick, dashed] (CO) -- (CP);
  \draw[fill=white] (CQ) circle (0.20);
  \draw[fill=white] (DA) circle (0.20);
  \draw[gray, thick] (DB) -- (CO);
  \node[above, text=red, font=\large] at (DC) {$\mathbf{+}$};
  \node[above, text=red, font=\large] at (DL) {$\mathbf{-}$};
  \draw[white, fill=white, rotate around={-2.944598:(5.5405, 2.721362)}] (5.5405, 2.721362) ellipse (0.3 and 0.19337);
  \draw[magenta, very thick, dashed] (DM) -- (DN);
  \draw[magenta, very thick, dashed] (DO) -- (DX);
  \node[above, text=red, font=\large] at (DZ_1) {$\mathbf{+}$};
  \draw[magenta, very thick, dashed] (DZ) .. controls (5.63, 4.50) and (6.00, 4.75) .. (EA);
  \draw[magenta, very thick, dashed] (EN) .. controls (8.93, 4.50) and (9.30, 4.75) .. (EQ);
  \draw[magenta, very thick, dashed] (EV) -- (EW);
  \draw[magenta, very thick, dashed] (EX) -- (EY);
  \draw[white, fill=white, rotate around={-68.198591:(6, 6.86)}] (6, 6.86) ellipse (0.21095 and 0.203961);
  \draw[custom1, very thick, dashed] (L) .. controls (7.75, 7.00) and (4.50, 6.75) .. (BE);
  \draw[magenta, very thick, dashed] (FB) .. controls (6.00, 8.75) and (5.722667, 8.635333) .. (DC);
  \draw[magenta, very thick, dashed] (FE) .. controls (9.30, 8.75) and (9.022667, 8.635333) .. (FH);
  \draw[fill=white] (FJ) circle (0.20);
  \draw[fill=white] (FL) circle (0.20);
  \draw[gray, thick] (FO) -- (FN);
  \node[above, text=red, font=\large] at (FI) {$\mathbf{-}$};
  \node[above, text=red, font=\large] at (FP) {$\mathbf{+}$};
  \draw[fill=white] (FS) circle (0.20);
  \draw[fill=white] (FU) circle (0.20);
  \draw[gray, thick] (FW) -- (FX);
  \node[above, text=red, font=\large] at (FY) {$\mathbf{-}$};
  \node[above, text=red, font=\large] at (FZ) {$\mathbf{+}$};
  \draw[fill=white] (GA) circle (0.20);
  \draw[fill=white] (GC) circle (0.20);
  \draw[gray, thick] (GE) -- (GF);
  \node[above, text=red, font=\large] at (GG) {$\mathbf{-}$};
  \node[above, text=red, font=\large] at (GH) {$\mathbf{+}$};
  \draw[fill=white] (GI) circle (0.20);
  \draw[fill=white] (GK) circle (0.20);
  \draw[gray, thick] (GM) -- (GN);
  \node[above, text=red, font=\large] at (GO) {$\mathbf{-}$};
  \node[above, text=red, font=\large] at (GP) {$\mathbf{+}$};
  \draw[fill=white] (GQ) circle (0.20);
  \draw[fill=white] (GS) circle (0.20);
  \draw[gray, thick] (GU) -- (GV);
  \node[above, text=red, font=\large] at (GW) {$\mathbf{-}$};
  \node[above, text=red, font=\large] at (GX) {$\mathbf{+}$};
  \draw[magenta, very thick, dashed] (GY) -- (GZ);
  \draw[magenta, very thick, dashed] (HA) -- (HB);
  \draw[magenta, very thick, dashed] (HC) -- (HD);
  \draw[magenta, very thick, dashed] (HE) -- (HF);
  \draw[magenta, very thick, dashed] (HG) -- (HH);
  \draw[magenta, very thick, dashed] (HI) -- (HJ);
  \draw[magenta, very thick, dashed] (HK) -- (HL);
  \draw[magenta, very thick, dashed] (HM) -- (HN);
  \node[above, font=\footnotesize] at (HO) {$(x_1,y)$};
  \node[above, font=\footnotesize] at (HP) {$(x_2,y)$};
  \node[above, font=\footnotesize] at (HQ) {$(x_3,y_3)$};
  \node[above, font=\footnotesize] at (HR) {$(x_3+x_0,y_3)$};
  \node[above, font=\footnotesize] at (HS) {$(x_3,y_4)$};
  \node[above, font=\footnotesize] at (HT) {$(x_3+x_0,y_4)$};
  \node[below] at (DW) {$t_1$};
  \node[below] at (DK) {$t_2$};
  \node[below] at (DG) {$t_3$};
  \node[below] at (BO) {$t_4$};
  \node[below] at (BZ) {$t_5$};
\end{tikzpicture}
\end{minipage}\hspace{2cm}
\begin{minipage}[b]{.4\textwidth}
\begin{tikzpicture}[scale=0.78]
  \definecolor{custom1}{RGB}{74,80,188}
  \definecolor{custom2}{RGB}{255,173,0}
  \definecolor{custom3}{RGB}{161,255,127}

  \coordinate (A) at (4.00, 2.50);
  \coordinate (B) at (2.50, 1.00);
  \coordinate (C) at (10.00, 1.00);
  \coordinate (D) at (11.50, 2.50);
  \coordinate (E) at (4.014158, 4.490069);
  \coordinate (F) at (2.514158, 2.990069);
  \coordinate (G) at (10.014158, 2.990069);
  \coordinate (H) at (11.514158, 4.490069);
  \coordinate (Q) at (1.50, 0.50);
  \coordinate (R) at (4.25, 0.50);
  \coordinate (S) at (1.517211, 0.510315);
  \coordinate (T) at (3.277814, 2.295436);
  \coordinate (U) at (1.520085, 0.475962);
  \coordinate (V) at (1.430068, 10.33941);
  \coordinate (AA) at (4.00, 2.09);
  \coordinate (AD) at (4.356645, 1.709622);
  \coordinate (AF) at (4.75, 2.25);
  \coordinate (AG) at (5.75, 2.50);
  \coordinate (AL) at (4.00, 3.81);
  \coordinate (I) at (3.985863, 6.512508);
  \coordinate (L) at (10.234483, 6.017418);
  \coordinate (AR) at (3.991705, 5.832439);
  \coordinate (AV) at (2.485863, 5.012508);
  \coordinate (AW) at (9.985863, 5.012508);
  \coordinate (AX) at (11.485863, 6.512508);
  \coordinate (BE) at (4.411671, 7.943671);
  \coordinate (BF) at (3.998918, 7.815912);
  \coordinate (BL) at (4.003075, 8.495981);
  \coordinate (BM) at (2.503075, 6.995981);
  \coordinate (BN) at (10.003075, 6.995981);
  \coordinate (BO) at (11.503075, 8.495981);
  \coordinate (M) at (10.00, 7.50);
  \coordinate (N) at (4.00, 5.75);
  \coordinate (BP) at (4.411671, 9.953671);
  \coordinate (BQ) at (3.998918, 9.825912);
  \coordinate (BW) at (4.003075, 10.505981);
  \coordinate (BX) at (2.503075, 9.005981);
  \coordinate (BY) at (10.003075, 9.005981);
  \coordinate (BZ) at (11.503075, 10.505981);
  \coordinate (CI) at (1.10, 6.10);
  \coordinate (T_1) at (2.811619, 1.959492);
  \coordinate (CJ) at (4.002403, 8.493971);
  \coordinate (CK) at (2.502403, 6.993971);
  \coordinate (CL) at (10.002403, 6.993971);
  \coordinate (CM) at (11.502403, 8.493971);
  \coordinate (DD) at (3.985863, 6.512508);
  \coordinate (DE) at (2.485863, 5.012508);
  \coordinate (DF) at (9.985863, 5.012508);
  \coordinate (DG) at (11.485863, 6.512508);
  \coordinate (DH) at (4.014158, 4.490069);
  \coordinate (DI) at (2.514158, 2.990069);
  \coordinate (DJ) at (10.014158, 2.990069);
  \coordinate (DK) at (11.514158, 4.490069);
  \coordinate (DT) at (4.00, 2.50);
  \coordinate (DU) at (2.50, 1.00);
  \coordinate (DV) at (10.00, 1.00);
  \coordinate (DW) at (11.50, 2.50);
  \coordinate (EB) at (3.994866, 1.805166);
  \coordinate (ED) at (4.364866, 1.695166);
  \coordinate (EF) at (4.003075, 10.505981);
  \coordinate (EG) at (2.503075, 9.005981);
  \coordinate (EH) at (10.003075, 9.005981);
  \coordinate (EI) at (11.503075, 10.505981);
  \coordinate (L_1) at (10.247293, 5.747459);
  \coordinate (AI_1) at (10.217701, 3.995698);
  \coordinate (W_1) at (5.689224, 1.297178);
  \coordinate (Y_1) at (5.689224, 1.297178);
  \coordinate (W) at (8.989224, 1.297178);
  \coordinate (X) at (8.989224, 1.297178);
  \coordinate (Z) at (8.783045, 1.281076);
  \coordinate (Y_2) at (5.883045, 1.291076);
  \coordinate (AJ) at (8.981886, 0.991017);
  \coordinate (AK) at (5.689224, 3.297178);
  \coordinate (AN) at (5.689224, 3.297178);
  \coordinate (AQ) at (8.989224, 3.297178);
  \coordinate (AT) at (8.989224, 3.297178);
  \coordinate (BB) at (5.883045, 3.291076);
  \coordinate (BH) at (8.783045, 3.281076);
  \coordinate (BJ) at (5.48, 2.41);
  \coordinate (BT) at (8.981886, 2.991017);
  \coordinate (AO) at (9.083045, 6.181076);
  \coordinate (AP) at (9.289224, 6.197178);
  \coordinate (AU) at (5.989224, 6.197178);
  \coordinate (BA) at (5.989224, 6.197178);
  \coordinate (BI) at (9.289224, 6.197178);
  \coordinate (BK) at (6.183045, 6.191076);
  \coordinate (BS) at (5.98, 5.89);
  \coordinate (BU) at (9.281886, 5.891017);
  \coordinate (BV) at (9.083045, 8.181076);
  \coordinate (CA) at (9.289224, 8.197178);
  \coordinate (CB) at (5.989224, 8.197178);
  \coordinate (CE) at (5.989224, 8.197178);
  \coordinate (CF) at (9.289224, 8.197178);
  \coordinate (CG) at (6.183045, 8.191076);
  \coordinate (CH) at (5.98, 7.89);
  \coordinate (CN) at (9.281886, 7.891017);
  \coordinate (CO) at (8.783045, 9.181076);
  \coordinate (CP) at (8.989224, 9.197178);
  \coordinate (CQ) at (5.689224, 9.197178);
  \coordinate (CZ) at (5.689224, 9.197178);
  \coordinate (DA) at (8.989224, 9.197178);
  \coordinate (DB) at (5.883045, 9.191076);
  \coordinate (DC) at (5.68, 8.89);
  \coordinate (DL) at (8.984503, 8.895245);
  \coordinate (DM) at (5.70, 3.11);
  \coordinate (DN) at (5.70, 1.49);
  \coordinate (DO) at (9.00, 3.11);
  \coordinate (DX) at (9.00, 1.49);
  \coordinate (DY) at (5.48, 2.41);
  \coordinate (DZ_1) at (5.677823, 2.995576);
  \coordinate (DZ) at (5.68326, 3.510855);
  \coordinate (EA) at (5.99326, 5.990855);
  \coordinate (EN_1) at (5.63, 4.50);
  \coordinate (EP_1) at (6.00, 4.75);
  \coordinate (EN) at (8.98326, 3.510855);
  \coordinate (EO) at (8.93, 4.50);
  \coordinate (EP) at (9.30, 4.75);
  \coordinate (EQ) at (9.29326, 5.990855);
  \coordinate (EV) at (6.00, 8.00);
  \coordinate (EW) at (6.00, 6.38);
  \coordinate (EX) at (9.30, 8.00);
  \coordinate (EY) at (9.30, 6.38);
  \coordinate (EZ) at (5.98, 6.81);
  \coordinate (FA) at (6.02, 6.71);
  \coordinate (FB) at (6.00, 8.40);
  \coordinate (FC) at (6.00, 8.75);
  \coordinate (FD) at (5.722667, 8.635333);
  \coordinate (FE) at (9.30, 8.40);
  \coordinate (FF) at (9.30, 8.75);
  \coordinate (FG) at (9.022667, 8.635333);
  \coordinate (FH) at (8.98, 9.01);
  \coordinate (K) at (4.351414, 1.408369);
  \coordinate (P) at (3.981414, 1.558369);
  \coordinate (AI_2) at (6.96766, 2.527905);
  \coordinate (AB) at (8.824228, 2.546205);
  \coordinate (AM) at (8.25, 2.50);
  \coordinate (AS) at (9.50, 2.50);
  \coordinate (BD) at (10.265923, 3.78264);
  \coordinate (AI) at (10.164866, 3.795166);
  \coordinate (BG) at (10.151414, 3.508369);
  \coordinate (BR) at (10.264866, 5.795166);
  \coordinate (CC) at (10.251414, 5.508369);
  \coordinate (CD) at (9.28, 6.71);
  \coordinate (CR) at (3.964866, 3.795166);
  \coordinate (CS) at (3.951414, 3.508369);
  \coordinate (CT) at (3.964866, 5.795166);
  \coordinate (CU) at (3.951414, 5.508369);
  \coordinate (CV) at (3.964866, 7.795166);
  \coordinate (CW) at (3.951414, 7.508369);
  \coordinate (CX) at (3.964866, 9.795166);
  \coordinate (CY) at (3.951414, 9.508369);
  \coordinate (DP) at (4.364866, 7.695166);
  \coordinate (DQ) at (4.351414, 7.408369);
  \coordinate (DR) at (4.364866, 9.695166);
  \coordinate (DS) at (4.351414, 9.408369);
  \coordinate (Y) at (5.678198, 0.992578);
  \coordinate (EE) at (5.389224, 1.197178);
  \coordinate (EJ) at (5.389224, 1.197178);
  \coordinate (EK) at (8.689224, 1.197178);
  \coordinate (EL) at (8.689224, 1.197178);
  \coordinate (EM) at (8.483045, 1.181076);
  \coordinate (ER) at (5.583045, 1.191076);
  \coordinate (ES) at (8.681886, 0.891017);
  \coordinate (EU) at (5.378198, 0.892578);
  \coordinate (FI) at (5.389224, 3.197178);
  \coordinate (FJ) at (5.389224, 3.197178);
  \coordinate (FK) at (8.689224, 3.197178);
  \coordinate (FL) at (8.689224, 3.197178);
  \coordinate (FM) at (5.583045, 3.191076);
  \coordinate (FN) at (8.483045, 3.181076);
  \coordinate (FO) at (8.681886, 2.891017);
  \coordinate (FP) at (5.378198, 2.892578);
  \coordinate (FQ) at (5.389224, 5.197178);
  \coordinate (FR) at (5.389224, 5.197178);
  \coordinate (FS) at (8.689224, 5.197178);
  \coordinate (FT) at (8.689224, 5.197178);
  \coordinate (FU) at (5.583045, 5.191076);
  \coordinate (FV) at (8.483045, 5.181076);
  \coordinate (FW) at (8.681886, 4.891017);
  \coordinate (FX) at (5.378198, 4.892578);
  \coordinate (FY) at (5.389224, 7.197178);
  \coordinate (FZ) at (5.389224, 7.197178);
  \coordinate (GA) at (8.689224, 7.197178);
  \coordinate (GB) at (8.689224, 7.197178);
  \coordinate (GC) at (5.583045, 7.191076);
  \coordinate (GD) at (8.483045, 7.181076);
  \coordinate (GE) at (8.681886, 6.891017);
  \coordinate (GF) at (5.378198, 6.892578);
  \coordinate (GG) at (5.389224, 9.097178);
  \coordinate (GH) at (5.389224, 9.097178);
  \coordinate (GI) at (8.689224, 9.097178);
  \coordinate (GJ) at (8.689224, 9.097178);
  \coordinate (GK) at (5.583045, 9.091076);
  \coordinate (GL) at (8.483045, 9.081076);
  \coordinate (GM) at (8.681886, 8.791017);
  \coordinate (GN) at (5.378198, 8.792578);
  \coordinate (GO) at (5.40, 3.01);
  \coordinate (GP) at (5.40, 1.39);
  \coordinate (GQ) at (8.70, 3.01);
  \coordinate (GR) at (8.70, 1.39);
  \coordinate (GS) at (5.40, 5.01);
  \coordinate (GT) at (5.40, 3.39);
  \coordinate (GU) at (8.70, 5.01);
  \coordinate (GV) at (8.70, 3.39);
  \coordinate (GW) at (5.40, 7.01);
  \coordinate (GX) at (5.40, 5.39);
  \coordinate (GY) at (8.70, 7.01);
  \coordinate (GZ) at (8.70, 5.39);
  \coordinate (HA) at (5.40, 8.91);
  \coordinate (HB) at (5.40, 7.39);
  \coordinate (HC) at (8.70, 8.91);
  \coordinate (HD) at (8.70, 7.39);
  \coordinate (HE) at (8.68, 6.71);
  \coordinate (HF) at (5.38, 6.81);
  \coordinate (HG) at (5.42, 6.71);

  \filldraw[white, pattern color=blue, fill opacity=0.4, pattern=horizontal lines] (A) -- (B) -- (C) -- (D) -- cycle;
  \filldraw[white, pattern color=red, fill opacity=0.4, pattern=north east lines] (DT) -- (DU) -- (DV) -- (DW) -- cycle;
  \draw[fill=white] (EB) circle (0.25);
  \draw[-{Stealth[scale=2]}, thick] (Q) -- (R);
  \draw[-{Stealth[scale=2]}, thick] (S) -- (T);
  \draw[-{Stealth[scale=2]}, thick] (U) -- (V);
  \draw[custom1, very thick, dashed] (AD) .. controls (4.75, 2.25) and (5.75, 2.50) .. (AI_2);
  \draw[custom1, very thick, dashed] (AL) -- (AA);
  \filldraw[white, pattern color=blue, fill opacity=0.4, pattern=horizontal lines] (E) -- (F) -- (G) -- (H) -- cycle;
  \filldraw[white, pattern color=red, fill opacity=0.4, pattern=north east lines] (DH) -- (DI) -- (DJ) -- (DK) -- cycle;
  \draw[custom1, very thick, dashed] (AR) -- (AL);
  \draw[custom1, very thick, dashed] (L_1) -- (AI_1);
  \filldraw[white, pattern color=blue, fill opacity=0.4, pattern=horizontal lines] (I) -- (AV) -- (AW) -- (AX) -- cycle;
  \filldraw[white, pattern color=red, fill opacity=0.4, pattern=north east lines] (DD) -- (DE) -- (DF) -- (DG) -- cycle;
  \draw[magenta, very thick, dashed] (BH) -- (AT);
  \draw[custom1, very thick, dashed] (AR) -- (BF);
  \filldraw[white, pattern color=blue, fill opacity=0.4, pattern=horizontal lines] (BL) -- (BM) -- (BN) -- (BO) -- cycle;
  \filldraw[white, pattern color=red, fill opacity=0.4, pattern=north east lines] (CJ) -- (CK) -- (CL) -- (CM) -- cycle;
  \draw[gray, thick] (BK) -- (AO);
  \draw[custom1, very thick, dashed] (BQ) -- (BF);
  \draw[custom1, very thick, dashed] (BP) -- (BE);
  \filldraw[white, pattern color=red, fill opacity=0.4, pattern=north east lines] (BW) -- (BX) -- (BY) -- (BZ) -- cycle;
  \filldraw[white, pattern color=blue, fill opacity=0.4, pattern=horizontal lines] (EF) -- (EG) -- (EH) -- (EI) -- cycle;
  \node[above, font=\Large] at (CI) {$t$};
  \node[above, font=\Large] at (T_1) {$y$};
  \node[below, font=\Large] at (R) {$x$};
  \draw[fill=white] (W_1) circle (0.20);
  \draw[fill=white] (W) circle (0.20);
  \draw[gray, thick] (Y_2) -- (Z);
  \node[above, text=red, font=\large] at (AJ) {$\mathbf{-}$};
  \draw[fill=white] (AK) circle (0.20);
  \draw[fill=white] (AQ) circle (0.20);
  \draw[gray, thick] (BB) -- (BH);
  \node[above, text=red, font=\large] at (BT) {$\mathbf{-}$};
  \draw[magenta, very thick, dashed] (AO) -- (AP);
  \draw[fill=white] (AU) circle (0.20);
  \draw[fill=white] (BI) circle (0.20);
  \node[above, text=red, font=\large] at (BS) {$\mathbf{+}$};
  \node[above, text=red, font=\large] at (BU) {$\mathbf{-}$};
  \draw[magenta, very thick, dashed] (BV) -- (CA);
  \draw[fill=white] (CB) circle (0.20);
  \draw[fill=white] (CF) circle (0.20);
  \draw[gray, thick] (CG) -- (BV);
  \node[above, text=red, font=\large] at (CH) {$\mathbf{+}$};
  \node[above, text=red, font=\large] at (CN) {$\mathbf{-}$};
  \draw[magenta, very thick, dashed] (CO) -- (CP);
  \draw[fill=white] (CQ) circle (0.20);
  \draw[fill=white] (DA) circle (0.20);
  \draw[gray, thick] (DB) -- (CO);
  \node[above, text=red, font=\large] at (DC) {$\mathbf{+}$};
  \node[above, text=red, font=\large] at (DL) {$\mathbf{-}$};
  \draw[white, fill=white] (BJ) circle (0.30);
  \draw[magenta, very thick, dashed] (DM) -- (DN);
  \draw[magenta, very thick, dashed] (DO) -- (DX);
  \node[above, text=red, font=\large] at (DZ_1) {$\mathbf{+}$};
  \draw[magenta, very thick, dashed] (DZ) .. controls (5.63, 4.50) and (6.00, 4.75) .. (EA);
  \draw[magenta, very thick, dashed] (EN) .. controls (8.93, 4.50) and (9.30, 4.75) .. (EQ);
  \draw[magenta, very thick, dashed] (EV) -- (EW);
  \draw[magenta, very thick, dashed] (EX) -- (EY);
  \draw[white, fill=white, rotate around={-68.198591:(6, 6.76)}] (6, 6.76) ellipse (0.21095 and 0.203961);
  \draw[magenta, very thick, dashed] (FB) .. controls (6.00, 8.75) and (5.722667, 8.635333) .. (DC);
  \draw[fill=white] (ED) circle (0.25);
  \draw[magenta, very thick, dashed] (FE) .. controls (9.30, 8.75) and (9.022667, 8.635333) .. (FH);
  \node[above] at (K) {$a$};
  \node[above] at (P) {$\bar{a}$};
  \draw[magenta, very thick, dashed] (GQ) -- (GR);
  \draw[white, fill=white] (AB) circle (0.30);
  \draw[custom1, very thick, dashed] (AI_2) .. controls (8.25, 2.50) and (9.50, 2.50) .. (BD);
  \draw[fill=white] (AI) circle (0.25);
  \node[above] at (BG) {$a$};
  \draw[fill=white] (BR) circle (0.25);
  \node[above] at (CC) {$a$};
  \draw[white, fill=white] (CD) circle (0.20);
  \draw[magenta, very thick, dashed] (GY) -- (GZ);
  \draw[white, fill=white] (HE) circle (0.20);
  \draw[custom1, very thick, dashed] (L) .. controls (10.00, 7.50) and (4.00, 5.75) .. (BE);
  \draw[fill=white] (CR) circle (0.25);
  \node[above] at (CS) {$\bar{a}$};
  \draw[fill=white] (CT) circle (0.25);
  \node[above] at (CU) {$\bar{a}$};
  \draw[fill=white] (CV) circle (0.25);
  \node[above] at (CW) {$\bar{a}$};
  \draw[fill=white] (CX) circle (0.25);
  \node[above] at (CY) {$\bar{a}$};
  \draw[fill=white] (DP) circle (0.25);
  \node[above] at (DQ) {$a$};
  \draw[fill=white] (DR) circle (0.25);
  \node[above] at (DS) {$a$};
  \node[below] at (DW) {$t_1$};
  \node[below] at (H) {$t_2$};
  \node[below] at (DG) {$t_3$};
  \node[below] at (BO) {$t_4$};
  \node[below] at (EI) {$t_5$};
  \node[font=\footnotesize] at (K) {$(x_5,y_5)$};
  \node[right, font=\footnotesize] at (DN) {$(x_3,y_3)$};
  \node[above, text=red, font=\large] at (Y) {$\mathbf{+}$};
  \node[right, font=\footnotesize] at (DX) {$(x_3+x_0,y_3)$};
  \node[below right, font=\footnotesize] at (AI_1) {$(x_6,y_6)$};
  \node[ font=\footnotesize] at (EA) {$(x_4,y_3)$};
  \node[left, font=\footnotesize] at (BU) {$(x_4+x_0,y_3)$};
  \draw[fill=white] (EE) circle (0.20);
  \draw[fill=white] (EK) circle (0.20);
  \draw[gray, thick] (ER) -- (EM);
  \node[above, text=red, font=\large] at (ES) {$\mathbf{+}$};
  \node[above, text=red, font=\large] at (EU) {$\mathbf{-}$};
  \draw[fill=white] (FI) circle (0.20);
  \draw[fill=white] (FK) circle (0.20);
  \draw[gray, thick] (FM) -- (FN);
  \node[above, text=red, font=\large] at (FO) {$\mathbf{+}$};
  \node[above, text=red, font=\large] at (FP) {$\mathbf{-}$};
  \draw[fill=white] (FQ) circle (0.20);
  \draw[fill=white] (FS) circle (0.20);
  \draw[gray, thick] (FU) -- (FV);
  \node[above, text=red, font=\large] at (FW) {$\mathbf{+}$};
  \node[above, text=red, font=\large] at (FX) {$\mathbf{-}$};
  \draw[fill=white] (FY) circle (0.20);
  \draw[fill=white] (GA) circle (0.20);
  \draw[gray, thick] (GC) -- (GD);
  \node[above, text=red, font=\large] at (GE) {$\mathbf{+}$};
  \node[above, text=red, font=\large] at (GF) {$\mathbf{-}$};
  \draw[fill=white] (GG) circle (0.20);
  \draw[fill=white] (GI) circle (0.20);
  \draw[gray, thick] (GK) -- (GL);
  \node[above, text=red, font=\large] at (GM) {$\mathbf{+}$};
  \node[above, text=red, font=\large] at (GN) {$\mathbf{-}$};
  \draw[magenta, very thick, dashed] (GO) -- (GP);
  \draw[magenta, very thick, dashed] (GS) -- (GT);
  \draw[magenta, very thick, dashed] (GU) -- (GV);
  \draw[magenta, very thick, dashed] (HA) -- (HB);
  \draw[magenta, very thick, dashed] (HC) -- (HD);
  \draw[white, fill=white, rotate around={-68.198591:(5.4, 6.76)}] (5.4, 6.76) ellipse (0.21095 and 0.203961);
  \draw[magenta, very thick, dashed] (GW) -- (GX);
\end{tikzpicture}
\end{minipage}
\caption{The temporal slices of braiding $x-$dislocation -- disclination (Left) and Laughlin anyon -- disclination (Right) are illustrated. Since the motion of isolated disclinations is prohibited, we construct an extended dipole of disclination whose motion is facilitated by the transmission of dislocations.}
\label{EMfig1}
\end{figure}
\twocolumngrid
In the main text, we mention that the braiding between two anyons, anyon-- dislocation, and $ x$-dislocation-- $ y$-dislocation are the only feasible braiding processes subject to the restricted mobility of disclinations and dislocations. Here, we show that braiding any other excitations violates the conditions discussed in Ref. \cite{PhysRevB.100.195136}.

Consider, for example, the braiding between an $x-$dislocation and a disclination (see left diagram in Fig. \ref{EMfig1}). Isolated disclinations are immobile and hence any statistical process to braid them requires the creation of a pair of disclinations. The defect line of the extended disclination dipole and the $x-$ dislocation are described by Eq. (\ref{eqn12}) and Eq. (\ref{eqn7a}) respectively. Since the worldline of the dislocation links with the worldline of a single disclination in the figure, one might expect that evaluating the difference in phases accumulated during the processes could be interpreted as the mutual statistics of the pair. Nevertheless, the procedure described is not a valid statistical process since the motion of the disclination pair is facilitated by the exchange of a dislocation (see main text for details) and while going from the configuration at $t_2$ to $t_3$, the exchanged dislocation will intersect with the $x-$ dislocation at $(x_2,y)$. Therefore, the above statistical process will violate the second rule.

Another plausible statistical process involves braiding a Laughlin anyon (the defect being $W_L=\exp(\int_{x_5,y_5}^{x_6,y_6} dx^\mu \ A_\mu)$) and a disclination (see right diagram in Fig. \ref{EMfig1}). The figure shows that the procedure links the world lines of '$a$' anyon ($\bar{a}$ is the anyon that fuses with $a$ to give trivial particle) and the '$+$' disclination while no longer violating the second rule. The difference in the braiding phase accumulated during the processes $W_L W' W_L^{-1} W'^{-1}$ and $W_L W_L^{-1} W' W'^{-1}$ would be 
\begin{widetext}
    \begin{equation}\label{EMeqn1}
    \begin{split}
        \theta&=\int_{y_3}^{y_4} dy \int_{x_5,y_5}^{x_6,y_6} \ d\underline{x}^i\ \left[-b_y(x_3+x_0,y)+b_y(x_3,y)+\frac{1}{4l}\int_{x_3}^{x_3+x_0}dx' \ B^x_x(x',y) \ , \ A_i(\underline{x},\underline{y})\right] \\
        &=\frac{2\pi k_2}{8k_1}-\frac{2\pi k^x_4}{8lk_1}\int_{\mathcal{C}}d\underline{y} \ 1,
    \end{split}
    \end{equation}
\end{widetext}
where $\mathcal{C}$ is the path of the anyon $a$ that lies inside the rectangular region between the coordinates $(x_3,y_3)$, $(x_3+x_0,y_3)$, $(x_3,y_4)$ and $(x_3+x_0,y_4)$. We see that the phase accumulated during the process of braiding a Laughlin anyon and a disclination includes a non-topological contribution (second term in the second line of Eq. (\ref{EMeqn1})) that depends on the details of the path taken while performing the statistical process and is therefore not invariant under arbitrary deformations of the anyon path. Hence the above procedure violates the third rule in the main text.

\onecolumngrid

\newpage

\setcounter{equation}{0}
\renewcommand{\theequation}{SM\arabic{equation}}
\setcounter{figure}{0}
\renewcommand{\thefigure}{SM\arabic{figure}}
\setcounter{section}{0}
\renewcommand{\thesection}{SM\arabic{section}}

\begin{center}
{\bf Supplemental Material for ``Crystalline symmetry fractionalization''}
\end{center}

\section{Crystalline defects in lattice gauge theory}
We provide here a detailed exposition of the procedures for constructing and moving crystalline defects in the lattice gauge theory discussed in the main text. We consider the edge Hilbert space $\mathcal{H}^{G_{space}}_e$ of the simplicial complex $\Lambda$ to be spanned by states of the form $\{|a,b\rangle\}$ where $a,b\in \mathbb{Z}$. We define the following operators acting on the edge Hilbert space
\begin{equation}\label{SMeqn1}
    \hat{N}^e_R|a,b\rangle_e=a|a,b\rangle_e, \qquad\hat{N}^e_U|a,b\rangle_e=b|a,b\rangle_e, 
    \qquad\hat{T}^e_{m,n}|a,b\rangle_e=|a+m,b+n\rangle_e.
\end{equation}
\begin{figure}[b]
	\centering
    \subfloat[\label{SMsubfig1}]{%
        \begin{tikzpicture}[scale=0.92,thick,decoration={
    markings,
    mark=at position 0.5 with {\arrow[red,scale=1.3]{stealth}}}]
  \coordinate (A) at (3.25, 4.75);
  \coordinate (B) at (6.00, 3.25);
  \coordinate (C) at (5.18, 6.26);
  \coordinate (D) at (7.71, 6.19);
  \coordinate (E) at (9.50, 5.25);
  \coordinate (F) at (9.69, 2.99);
  \coordinate (G) at (11.75, 4.75);
  \coordinate (H) at (3.50, 7.75);
  \coordinate (I) at (6.00, 8.75);
  \coordinate (J) at (8.50, 8.00);
  \coordinate (K) at (4.75, 5.00);
  \coordinate (L) at (10.26, 4.29);
  \coordinate (M) at (6.00, 5.50);
  \coordinate (N) at (7.25, 3.75);
  \coordinate (O) at (5.21, 4.70);
  \coordinate (P) at (6.95, 5.31);
  \coordinate (Q) at (8.44, 4.82);
  \coordinate (R) at (9.28, 3.60);

  \draw[postaction=decorate] (A) -- (B);
  \draw[postaction=decorate] (B) -- (C);
  \draw[postaction=decorate] (B) -- (E);
  \draw[postaction=decorate] (B) -- (F);
  \draw[postaction=decorate] (F) -- (E);
  \draw[postaction=decorate] (A) -- (C);
  \draw[postaction=decorate] (D) -- (C);
  \draw[postaction=decorate] (D) -- (E);
  \draw[postaction=decorate] (E) -- (G);
  \draw[postaction=decorate] (F) -- (G);
  \draw[postaction=decorate] (A) -- (H);
  \draw[postaction=decorate] (H) -- (I);
  \draw[postaction=decorate] (I) -- (J);
  \draw[postaction=decorate] (D) -- (J);
  \draw[postaction=decorate] (C) -- (J);
  \draw[postaction=decorate] (I) -- (C);
  \draw[postaction=decorate] (H) -- (C);
  \draw[postaction=decorate] (J) -- (E);
  \draw[postaction=decorate] (D) -- (B);
  \filldraw[fill=lightgray, fill opacity=0.6] (C) -- (A) -- (B) -- cycle;
  \filldraw[fill=lightgray, fill opacity=0.6] (E) -- (F) -- (G) -- cycle;
  \draw[magenta, ultra thick, dashed] (K) .. controls (6.00, 5.50) and (7.25, 3.75) .. (L);
  \node[above, text=blue, font=\footnotesize] at (O) {$\mathbf{|1,0\rangle}$};
  \node[above, text=blue, font=\footnotesize] at (P) {$\mathbf{|-1,0\rangle}$};
  \node[above, text=blue, font=\footnotesize] at (Q) {$\mathbf{|1,0\rangle}$};
  \node[above, text=blue, font=\footnotesize] at (R) {$\mathbf{|1,0\rangle}$};
  \node[below left, text=magenta] at (B) {$0$};
  \node[left, text=magenta] at (C) {$1$};
  \node[above left, text=magenta] at (D) {$2$};
  \node[above right, text=magenta] at (E) {$3$};
  \node[below right, text=magenta] at (F) {$4$};
\end{tikzpicture}
        }\hfill
    \subfloat[\label{SMsubfig2}]{%
\begin{tikzpicture}[scale=1.2,thick,decoration={
    markings,
    mark=at position 0.5 with {\arrow[red,scale=1.3]{stealth}}}]
  \coordinate (A) at (1.01, 9.99);
  \coordinate (B) at (1.20, 5.95);
  \coordinate (C) at (1.04, 7.00);
  \coordinate (D) at (1.25, 5.50);
  \coordinate (E) at (2.05, 10.01);
  \coordinate (F) at (2.00, 8.00);
  \coordinate (G) at (2.00, 10.00);
  \coordinate (H) at (2.00, 8.75);
  \coordinate (I) at (3.02, 10.03);
  \coordinate (J) at (2.79, 5.93);
  \coordinate (K) at (3.00, 8.50);
  \coordinate (L) at (2.77, 6.02);
  \coordinate (M) at (4.01, 10.01);
  \coordinate (N) at (3.81, 5.75);
  \coordinate (O) at (4.00, 8.50);
  \coordinate (P) at (4.00, 7.25);
  \coordinate (Q) at (4.93, 5.78);
  \coordinate (R) at (4.96, 7.00);
  \coordinate (S) at (4.75, 5.75);
  \coordinate (T) at (5.00, 6.75);
  \coordinate (U) at (5.99, 10.04);
  \coordinate (V) at (5.68, 5.71);
  \coordinate (W) at (6.00, 8.50);
  \coordinate (X) at (6.00, 6.50);
  \coordinate (AA) at (0.25, 9.00);
  \coordinate (AB) at (4.00, 9.00);
  \coordinate (AC) at (0.25, 8.00);
  \coordinate (AD) at (3.98, 8.00);
  \coordinate (AG) at (6.00, 9.00);
  \coordinate (AH) at (7.00, 9.00);
  \coordinate (AI) at (6.00, 8.00);
  \coordinate (AJ) at (7.00, 8.00);
  \coordinate (AK) at (2.86, 6.99);
  \coordinate (AL) at (6.92, 7.00);
  \coordinate (AO) at (0.25, 7.00);
  \coordinate (AR) at (2.91, 8.00);
  \coordinate (AS) at (2.15, 7.25);
  \coordinate (AT) at (3.07, 7.55);
  \coordinate (AU) at (3.59, 7.06);
  \coordinate (AV) at (4.69, 7.53);
  \coordinate (AW) at (2.67, 6.64);
  \coordinate (AX) at (1.80, 8.01);
  \coordinate (AY) at (2.72, 8.02);
  \coordinate (AZ) at (3.83, 7.99);
  \coordinate (BA) at (5.02, 7.04);

  \draw[very thick, dotted] (A) .. controls (1.04, 7.00) and (1.25, 5.50) .. (B);
  \draw[very thick, dotted] (E) .. controls (2.00, 10.00) and (2.00, 8.75) .. (F);
  \draw[very thick, dotted] (I) .. controls (3.00, 8.50) and (2.77, 6.02) .. (J);
  \draw[very thick, dotted] (M) .. controls (4.00, 8.50) and (4.00, 7.25) .. (N);
  \draw[very thick, dotted] (Q) .. controls (4.75, 5.75) and (5.00, 6.75) .. (R);
  \draw[very thick, dotted] (U) .. controls (6.00, 8.50) and (6.00, 6.50) .. (V);
  \draw[very thick, dotted] (AA) -- (AB);
  \draw[very thick, dotted] (AC) -- (AD);
  \draw[very thick, dotted] (AG) -- (AH);
  \draw[very thick, dotted] (AI) -- (AJ);
  \draw[very thick, dotted] (AK) -- (AL);
  \draw[very thick, dotted] (AO) -- (C);
  \draw[-Stealth, red] (AK) -- (F);
  \draw[-Stealth, red] (AK) -- (AD);
  \draw[-Stealth, red] (AR) -- (AK);
  \draw[-Stealth, red] (R) -- (AD);
  \node[above, text=blue, font=\footnotesize] at (AS) {$\mathbf{(1,0)}$};
  \node[above, text=blue, font=\footnotesize] at (AT) {$\mathbf{(-1,0)}$};
  \node[above, text=blue, font=\footnotesize] at (AU) {$\mathbf{(1,0)}$};
  \node[above, text=blue, font=\footnotesize] at (AV) {$\mathbf{(1,0)}$};
  \node[above, text=magenta] at (AW) {$0$};
  \node[above, text=magenta] at (AX) {$1$};
  \node[above, text=magenta] at (AY) {$2$};
  \node[above, text=magenta] at (AZ) {$3$};
  \node[above, text=magenta] at (BA) {$4$};
\end{tikzpicture}
        }
     \caption{(a) Applying the operator $T^e_{\pm1,0}$ (the sign depends on the orientation of the edge) on consecutive edges in $\Lambda$ creates oppositely oriented dislocations at both ends (gray triangles). (b) The physical crystal configuration corresponding to the subfigure (a) is illustrated. A lattice gauge theory state $|a,b\rangle_e$ on the edge $e$ connecting sites $v_1$ and $v_2$ encodes the relative difference between the vector connecting the two sites in the deformed and undeformed lattice. For example, the vector joining vertices 2 and 0 in the undeformed lattice would be (-1,-1), but in the deformed state, it is (0,-1). Hence, the state encoded on the edge connecting the two vertices is $|-1,0\rangle$.}
	\label{SMfig1}
\end{figure}
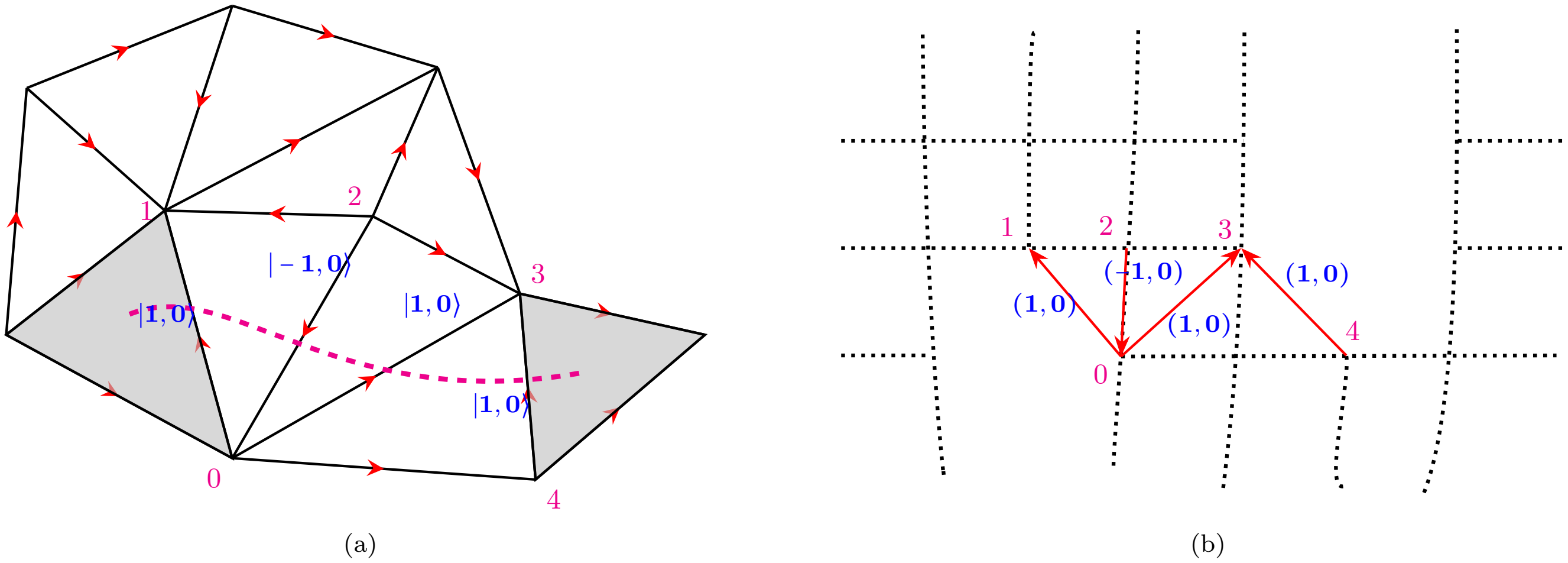%
The quantum numbers $a$ and $b$ on some edge $e$ are measures of the plastic displacement between the vertices joined by $e$, i.e., they express the difference between the vectors joining the vertices in the deformed and the undeformed crystal (see Fig. \ref{SMsubfig1} and Fig. \ref{SMsubfig2}).
According to the discussion in \cite{PhysRevLett.120.195301, PhysRevLett.124.050402, RevModPhys.96.011001}, disclinations and dislocations can be interpreted as charges and dipoles, respectively. A positively charged disclination can be constructed in a crystalline system by adding a wedge, whereas a negatively charged disclination can be created by removing a wedge of material. A dislocation defect can be introduced in a crystal by first removing a wedge, and then adding a wedge of the same angle shifted by some distance \cite{doi:10.1142/0356}, hence creating a dipole. The nonzero values of the operators $\sum_{e\in\mathcal{C}}\pm\hat{N}^e_R$ and $\sum_{e\in\mathcal{C}}\pm\hat{N}^e_U$ along some arbitrary closed path $\mathcal{C}$ can be interpreted as the region being enclosed by the path possessing a nonzero dipole moment. The sign of the operators is taken to be positive when $\mathcal{C}$ is along the edge $e$ and negative when it is against. Using this framework, we now describe the construction of defects shown in the main paper.

The dislocation pairs shown in Fig. \ref{fig1} of the main paper can be constructed by creating a charge quadrupole and then separating the constituent dipoles. Such a procedure can be accomplished in the simplicial complex $\Lambda$ by applying a string of operators $\hat{T}^e_{\pm (m,n)}$ on adjacent edges, where $m$ and $n$ characterize the dipole strength, and the sign will depend on the orientation of the edge. The dipole moment of a 2-simplex can be calculated by considering $\mathcal{C}$ to be the three edges of the triangle chosen sequentially in the anti-clockwise order. For example, the dipole moment of 2-simplex $[012]$ in Fig. \ref{SMsubfig1} can be calculated using the operator $-\hat{N}^{10}_R-\hat{N}^{02}_R+\hat{N}^{21}_R$ and $-\hat{N}^{10}_U-\hat{N}^{02}_U+\hat{N}^{21}_U$. The only 2-simplexes with nonzero dipole moments are those at the end of the string of non-trivial states (the gray shaded triangles), which represent dislocations with oppositely oriented Burgers vectors. The motion of the dipole to the adjacent 2-simplexes is facilitated by the operator $\hat{T}^e_{\pm (1,0)}$ that can be applied on either of the edges of the shaded triangle with $|0,0\rangle$ states.
\begin{figure}
	\begin{tikzpicture}[scale=0.87,thick,decoration={
    markings,
    mark=at position 0.5 with {\arrow[red,scale=1.3]{stealth}}}]
  \coordinate (A) at (4.25, 10.75);
  \coordinate (B) at (2.25, 9.50);
  \coordinate (C) at (2.75, 7.50);
  \coordinate (D) at (2.25, 5.25);
  \coordinate (E) at (3.00, 3.25);
  \coordinate (F) at (2.99, 1.46);
  \coordinate (G) at (5.00, 0.21);
  \coordinate (H) at (7.00, 9.75);
  \coordinate (I) at (6.98, 7.01);
  \coordinate (J) at (4.75, 7.50);
  \coordinate (K) at (5.75, 5.75);
  \coordinate (L) at (6.00, 2.50);
  \coordinate (M) at (11.01, 10.75);
  \coordinate (N) at (9.01, 9.50);
  \coordinate (O) at (9.51, 7.50);
  \coordinate (P) at (9.01, 5.25);
  \coordinate (Q) at (9.76, 3.25);
  \coordinate (R) at (9.75, 1.46);
  \coordinate (S) at (11.76, 0.21);
  \coordinate (T) at (13.76, 9.75);
  \coordinate (U) at (13.74, 7.01);
  \coordinate (V) at (11.51, 7.50);
  \coordinate (W) at (12.51, 5.75);
  \coordinate (X) at (12.76, 2.50);
  \coordinate (Y) at (17.81, 10.75);
  \coordinate (Z) at (15.81, 9.50);
  \coordinate (AA) at (16.31, 7.50);
  \coordinate (AB) at (15.81, 5.25);
  \coordinate (AC) at (16.56, 3.25);
  \coordinate (AD) at (16.55, 1.46);
  \coordinate (AE) at (18.56, 0.21);
  \coordinate (AF) at (20.56, 9.75);
  \coordinate (AG) at (20.54, 7.01);
  \coordinate (AH) at (18.31, 7.50);
  \coordinate (AI) at (19.31, 5.75);
  \coordinate (AJ) at (19.56, 2.50);
  \coordinate (AK) at (7.50, 5.50);
  \coordinate (AL) at (8.50, 5.50);
  \coordinate (AM) at (14.30, 5.50);
  \coordinate (AN) at (15.30, 5.50);
  \coordinate (AO) at (3.60, 9.50);
  \coordinate (AP) at (3.77, 4.77);
  \coordinate (AQ) at (3.60, 7.50);
  \coordinate (AR) at (3.35, 6.00);
  \coordinate (AS) at (4.10, 0.00);
  \coordinate (AT) at (4.35, 3.00);
  \coordinate (AU) at (5.10, 1.50);
  \coordinate (AV) at (10.54, 4.75);
  \coordinate (AW) at (11.11, 2.98);
  \coordinate (AX) at (11.86, 1.48);
  \coordinate (AY) at (10.86, -0.02);
  \coordinate (AZ) at (10.36, 9.48);
  \coordinate (BA) at (10.36, 7.48);
  \coordinate (BB) at (10.11, 5.98);
  \coordinate (BC) at (17.38, 4.78);
  \coordinate (BD) at (17.96, 3.01);
  \coordinate (BE) at (18.71, 1.51);
  \coordinate (BF) at (17.71, 0.01);
  \coordinate (BG) at (17.21, 9.51);
  \coordinate (BH) at (17.21, 7.51);
  \coordinate (BI) at (16.96, 6.01);
  \coordinate (BJ) at (3.96, 9.1);%
  \coordinate (BK) at (3.93, 8.51);%
  \coordinate (BL) at (9.86, 7.74);%
  \coordinate (BM) at (10.80, 8.93);%
  \coordinate (BN) at (17.57, 8.94);%
  \coordinate (BO) at (3.24, 8.23);
  \coordinate (BP) at (4.01, 7.55);
  \coordinate (BQ) at (4.11, 5.45);
  \coordinate (BR) at (4.59, 3.95);
  \coordinate (BS) at (4.84, 2.69);
  \coordinate (BT) at (5.10, 1.69);
  \coordinate (BU) at (4.09, 0.67);
  \coordinate (BV) at (11.00, 0.61);
  \coordinate (BW) at (12.00, 1.62);
  \coordinate (BX) at (11.74, 2.62);
  \coordinate (BY) at (11.49, 3.89);
  \coordinate (BZ) at (11.01, 5.38);
  \coordinate (CA) at (11.27, 6.62);
  \coordinate (CB) at (10.84, 8.17);
  \coordinate (CC) at (17.75, 0.60);
  \coordinate (CD) at (18.76, 1.62);
  \coordinate (CE) at (18.50, 2.62);
  \coordinate (CF) at (18.25, 3.89);
  \coordinate (CG) at (17.77, 5.38);
  \coordinate (CH) at (17.64, 6.38);
  \coordinate (CI) at (16.90, 8.17);
  \coordinate (CJ) at (3.96, 9.53);
  \coordinate (CK) at (3.96, 9.53);
  \coordinate (CL) at (3.92, 8.93);
  \coordinate (CM) at (3.92, 8.93);
  \coordinate (CN) at (10.79, 9.38);
  \coordinate (CO) at (10.79, 9.38);
  \coordinate (CP) at (9.86, 8.20);
  \coordinate (CQ) at (9.86, 8.20);
  \coordinate (CR) at (17.57, 9.37);
  \coordinate (CS) at (17.57, 9.37);
  \coordinate (CT) at (4.39, 6.77);
  \coordinate (CV) at (10.75, 7.51);
  \coordinate (CX) at (17.63, 7.27);

  \filldraw[fill=yellow] (Y) -- (Z) -- (AA) -- (AB) -- (AC) -- (AD) -- (AE) -- (AJ) -- (AI) -- (AH) -- cycle;
  \filldraw[fill=yellow] (A) -- (B) -- (J) -- cycle;
  \filldraw[fill=yellow] (M) -- (N) -- (O) -- (V) -- cycle;
  \draw[postaction=decorate](A) -- (B);
  \draw[postaction=decorate](B) -- (C);
  \draw[postaction=decorate](C) -- (D);
  \draw[postaction=decorate](D) -- (E);
  \draw[postaction=decorate](E) -- (F);
  \draw[postaction=decorate](F) -- (G);
  \draw[postaction=decorate](A) -- (H);
  \draw[postaction=decorate](H) -- (I);
  \draw[postaction=decorate](C) -- (J);
  \draw[postaction=decorate](J) -- (A);
  \draw[postaction=decorate](J) -- (B);
  \draw[postaction=decorate](J) -- (K);
  \draw[postaction=decorate](K) -- (D);
  \draw[postaction=decorate](E) -- (K);
  \draw[postaction=decorate](E) -- (L);
  \draw[postaction=decorate](K) -- (L);
  \draw[postaction=decorate](L) -- (F);
  \draw[postaction=decorate](L) -- (G);
  \draw[postaction=decorate](J) -- (I);
  \draw[postaction=decorate](H) -- (J);
  \draw[postaction=decorate](I) -- (K);
  \draw[postaction=decorate](M) -- (N);
  \draw[postaction=decorate](N) -- (O);
  \draw[postaction=decorate](O) -- (P);
  \draw[postaction=decorate](P) -- (Q);
  \draw[postaction=decorate](Q) -- (R);
  \draw[postaction=decorate](R) -- (S);
  \draw[postaction=decorate](M) -- (T);
  \draw[postaction=decorate](T) -- (U);
  \draw[postaction=decorate](O) -- (V);
  \draw[postaction=decorate](V) -- (M);
  \draw[postaction=decorate](V) -- (N);
  \draw[postaction=decorate](V) -- (W);
  \draw[postaction=decorate](W) -- (P);
  \draw[postaction=decorate](Q) -- (W);
  \draw[postaction=decorate](Q) -- (X);
  \draw[postaction=decorate](W) -- (X);
  \draw[postaction=decorate](X) -- (R);
  \draw[postaction=decorate](X) -- (S);
  \draw[postaction=decorate](V) -- (U);
  \draw[postaction=decorate](T) -- (V);
  \draw[postaction=decorate](U) -- (W);
  \draw[postaction=decorate](Y) -- (Z);
  \draw[postaction=decorate](Z) -- (AA);
  \draw[postaction=decorate](AA) -- (AB);
  \draw[postaction=decorate](AB) -- (AC);
  \draw[postaction=decorate](AC) -- (AD);
  \draw[postaction=decorate](AD) -- (AE);
  \draw[postaction=decorate](Y) -- (AF);
  \draw[postaction=decorate](AF) -- (AG);
  \draw[postaction=decorate](AA) -- (AH);
  \draw[postaction=decorate](AH) -- (Y);
  \draw[postaction=decorate](AH) -- (Z);
  \draw[postaction=decorate](AH) -- (AI);
  \draw[postaction=decorate](AA) -- (AI);
  \draw[postaction=decorate](AI) -- (AB);
  \draw[postaction=decorate](AC) -- (AI);
  \draw[postaction=decorate](AC) -- (AJ);
  \draw[postaction=decorate](AI) -- (AJ);
  \draw[postaction=decorate](AJ) -- (AD);
  \draw[postaction=decorate](AJ) -- (AE);
  \draw[postaction=decorate](AH) -- (AG);
  \draw[postaction=decorate](O) -- (W);
  \draw[postaction=decorate](C) -- (K);
  \draw[postaction=decorate](AF) -- (AH);
  \draw[postaction=decorate](AG) -- (AI);
  \draw[-Stealth, >={Stealth[scale=2]}, purple, ultra thick] (AK) -- (AL);
  \draw[-Stealth, >={Stealth[scale=2]}, purple, ultra thick] (AM) -- (AN);
  \draw[magenta, ultra thick, dashed] (AO) .. controls (3.60, 7.50) and (3.35, 6.00) .. (AP);
  \draw[magenta, ultra thick, dashed] (AP) .. controls (4.35, 3.00) and (5.10, 1.50) .. (AS);
  \draw[magenta, ultra thick, dashed] (AV) .. controls (11.11, 2.98) and (11.86, 1.48) .. (AY);
  \draw[magenta, ultra thick, dashed] (AZ) .. controls (10.36, 7.48) and (10.11, 5.98) .. (AV);
  \draw[magenta, ultra thick, dashed] (BC) .. controls (17.96, 3.01) and (18.71, 1.51) .. (BF);
  \draw[magenta, ultra thick, dashed] (BG) .. controls (17.21, 7.51) and (16.96, 6.01) .. (BC);
  \draw[dotted, fill=white] (CJ) circle (0.35);
  \draw[dotted, fill=white] (CL) circle (0.35);
  \draw[dotted, fill=white] (CN) circle (0.35);
  \draw[dotted, fill=white] (CP) circle (0.35);
  \draw[dotted, fill=white] (CR) circle (0.35);
  \node[above, text=red, font=\Huge] at (BJ) {$\mathbf{+}$};
  \node[above, text=red, font=\Huge] at (BK) {$\mathbf{-}$};
  \node[above, text=red, font=\Huge] at (BL) {$\mathbf{-}$};
  \node[above, text=red, font=\Huge] at (BM) {$\mathbf{+}$};
  \node[above, text=red, font=\Huge] at (BN) {$\mathbf{+}$};
  \node[above, text=blue, font=\footnotesize] at (BO) {$\mathbf{|-1,-1\rangle}$};
  \node[above, text=blue, font=\footnotesize] at (BP) {$\mathbf{|1,1\rangle}$};
  \node[above, text=blue, font=\footnotesize] at (BQ) {$\mathbf{|-1,-1\rangle}$};
  \node[above, text=blue, font=\footnotesize] at (BR) {$\mathbf{|1,1\rangle}$};
  \node[above, text=blue, font=\footnotesize] at (BS) {$\mathbf{|1,1\rangle}$};
  \node[above, text=blue, font=\footnotesize] at (BT) {$\mathbf{|-1,-1\rangle}$};
  \node[above, text=blue, font=\footnotesize] at (BU) {$\mathbf{|1,1\rangle}$};
  
  \node[above, text=blue, font=\footnotesize] at (BV) {$\mathbf{|2,2\rangle}$};
  \node[above, text=blue, font=\footnotesize] at (BW) {$\mathbf{|-2,-2\rangle}$};
  \node[above, text=blue, font=\footnotesize] at (BX) {$\mathbf{|2,2\rangle}$};
  \node[above, text=blue, font=\footnotesize] at (BY) {$\mathbf{|2,2\rangle}$};
  \node[above, text=blue, font=\footnotesize] at (BZ) {$\mathbf{|-2,-2\rangle}$};
  \node[above, text=blue, font=\footnotesize] at (CA) {$\mathbf{|2,2\rangle}$};
  \node[above, text=blue, font=\footnotesize] at (CB) {$\mathbf{|-1,-1\rangle}$};
  \node[above, text=blue, font=\footnotesize] at (CV) {$\mathbf{|2,2\rangle}$};
  
  \node[above, text=blue, font=\footnotesize] at (CC) {$\mathbf{|7,7\rangle}$};
  \node[above, text=blue, font=\footnotesize] at (CD) {$\mathbf{|-6,-6\rangle}$};
  \node[above, text=blue, font=\footnotesize] at (CE) {$\mathbf{|5,5\rangle}$};
  \node[above, text=blue, font=\footnotesize] at (CF) {$\mathbf{|4,4\rangle}$};
  \node[above, text=blue, font=\footnotesize] at (CG) {$\mathbf{|-3,-3\rangle}$};
  \node[above, text=blue, font=\footnotesize] at (CH) {$\mathbf{|2,2\rangle}$};
  \node[above, text=blue, font=\footnotesize] at (CI) {$\mathbf{|-1,-1\rangle}$};
  
  \node[above, text=blue, font=\footnotesize] at (CT) {$\mathbf{|1,1\rangle}$};
  \node[above, text=blue, font=\footnotesize] at (CX) {$\mathbf{|1,1\rangle}$};
\end{tikzpicture}
	\caption{Illustration of the procedure to construct a disclination defect in the lattice gauge theory. (Left) A pair of dipoles is created and separated by applying a string of $\hat{T}_{\pm(1,1)}^e$ on edges that are intersected by the dotted pink line. The triangle shaded yellow will then possess a non-zero dipole moment. (Center) The procedure performed in the previous diagram is repeated to create an equivalent dipole in the adjacent triangle. We have chosen the adjacent 2-simplex to lie on the dotted pink line in order to maintain clarity. (Right) The previous steps can be repeated indefinitely until we construct a string of dipoles extending to infinity. Two adjacent dipoles can equivalently be interpreted as a single long dipole; hence, the long string of dipoles created represents a dipole with opposite charges at the two ends of the pink line.}
	\label{SMfig2}
\end{figure}
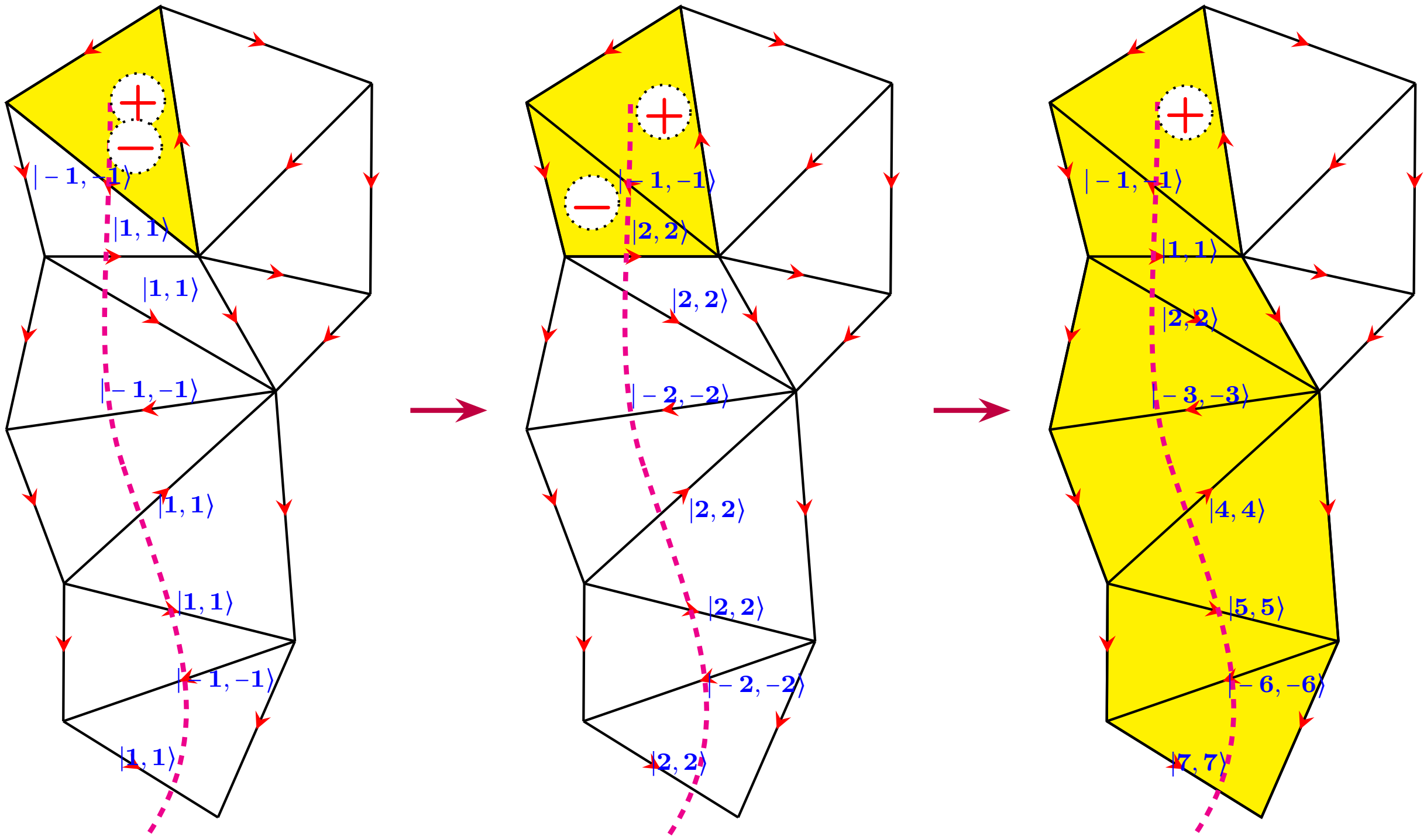
\begin{figure}[h!]
    \begin{tikzpicture}[scale=0.83,thick,decoration={
    markings,
    mark=at position 0.5 with {\arrow[red,scale=1.3]{stealth}}}]
  \definecolor{custom3}{RGB}{16,103,0}
  \coordinate (A) at (4.75, 10.96);
  \coordinate (B) at (2.52, 9.97);
  \coordinate (C) at (4.50, 8.50);
  \coordinate (D) at (2.25, 7.75);
  \coordinate (E) at (4.50, 7.00);
  \coordinate (F) at (1.73, 5.67);
  \coordinate (G) at (2.00, 3.39);
  \coordinate (H) at (5.25, 4.75);
  \coordinate (I) at (4.50, 2.75);
  \coordinate (J) at (3.04, 0.99);
  \coordinate (K) at (6.75, 2.25);
  \coordinate (L) at (6.75, 6.75);
  \coordinate (M) at (6.75, 9.50);
  \coordinate (N) at (8.00, 4.75);
  \coordinate (O) at (8.75, 10.50);
  \coordinate (P) at (10.00, 8.00);
  \coordinate (Q) at (9.75, 5.00);
  \coordinate (R) at (10.00, 2.25);
  \coordinate (S) at (7.00, 11.50);
  \coordinate (T) at (16.32, 10.97);
  \coordinate (U) at (14.09, 9.98);
  \coordinate (V) at (16.07, 8.51);
  \coordinate (W) at (13.82, 7.76);
  \coordinate (X) at (16.07, 7.01);
  \coordinate (Y) at (13.30, 5.68);
  \coordinate (Z) at (13.57, 3.40);
  \coordinate (AA) at (16.82, 4.76);
  \coordinate (AB) at (16.07, 2.76);
  \coordinate (AC) at (14.61, 1.00);
  \coordinate (AD) at (18.32, 2.26);
  \coordinate (AE) at (18.32, 6.76);
  \coordinate (AF) at (18.32, 9.51);
  \coordinate (AG) at (19.57, 4.76);
  \coordinate (AH) at (20.32, 10.51);
  \coordinate (AI) at (21.57, 8.01);
  \coordinate (AJ) at (21.32, 5.01);
  \coordinate (AK) at (21.57, 2.26);
  \coordinate (AL) at (18.57, 11.51);
  \coordinate (AM) at (10.75, 6.75);
  \coordinate (AN) at (12.50, 6.75);
  \coordinate (AO) at (3.72, 10.00);
  \coordinate (AP) at (3.22, 6.69);
  \coordinate (AQ) at (3.22, 8.75);
  \coordinate (AR) at (3.00, 8.00);
  \coordinate (AS) at (4.00, 0.75);
  \coordinate (AT) at (3.75, 3.75);
  \coordinate (AU) at (3.25, 1.75);
  \coordinate (AV) at (16.00, 1.25);
  \coordinate (AW) at (15.25, 5.75);
  \coordinate (AX) at (14.25, 2.50);
  \coordinate (AY) at (14.50, 6.00);
  \coordinate (AZ) at (20.26, 6.77);
  \coordinate (BA) at (18.25, 4.75);
  \coordinate (BB) at (20.00, 5.25);
  \coordinate (BC) at (19.00, 10.50);
  \coordinate (BD) at (20.50, 8.00);
  \coordinate (BE) at (20.00, 9.00);
  \coordinate (BF) at (4.11, 9.04);
  \coordinate (BH) at (3.74, 7.56);
  \coordinate (BJ) at (2.69, 6.90);
  \coordinate (BM) at (3.79, 6.24);
  \coordinate (BN) at (2.53, 5.01);
  \coordinate (BP) at (3.00, 3.98);
  \coordinate (BQ) at (4.01, 2.96);
  \coordinate (BR) at (4.28, 1.72);
  \coordinate (BS) at (15.88, 1.72);
  \coordinate (BT) at (15.61, 2.96);
  \coordinate (BU) at (14.61, 3.98);
  \coordinate (BV) at (14.13, 5.00);
  \coordinate (BW) at (16.72, 6.22);
  \coordinate (BX) at (17.90, 5.44);
  \coordinate (BY) at (19.02, 4.99);
  \coordinate (BZ) at (20.45, 5.68);
  \coordinate (CA) at (19.47, 7.48);
  \coordinate (CB) at (20.54, 8.70);
  \coordinate (CC) at (19.99, 9.72);
  \coordinate (CF) at (16.00, 10.50);
  \coordinate (CG) at (12.75, 7.00);
  \coordinate (CH) at (4.10, 9.6);
  \coordinate (CI) at (4.10, 10.02);
  \coordinate (CJ) at (4.10, 10.02);
  \coordinate (CK) at (15.69, 5.89);
  \coordinate (CL) at (15.69, 6.32);
  \coordinate (CM) at (15.69, 6.32);
  \coordinate (CN) at (18.91, 10.67);
  \coordinate (CO) at (18.91, 10.67);
  \coordinate (CP) at (18.91, 10.25);
  \coordinate (CQ) at (20.68, 6.73);
  \coordinate (CR) at (20.68, 6.73);
  \coordinate (CS) at (20.67, 6.3);

  \filldraw[fill=yellow] (A) -- (B) -- (D) -- (F) -- (G) -- (J) -- (I) -- (H) -- (E) -- (C) -- cycle;
  \filldraw[fill=yellow] (X) -- (Y) -- (Z) -- (AC) -- (AB) -- (AA) -- cycle;
  \filldraw[fill=yellow] (AL) -- (AF) -- (AE) -- (AJ) -- (AI) -- (AH) -- cycle;
  \draw[postaction=decorate] (A) -- (B);
  \draw[postaction=decorate] (C) -- (B);%
  \draw[postaction=decorate] (A) -- (C);
  \draw[postaction=decorate] (B) -- (D);
  \draw[postaction=decorate] (D) -- (E);
  \draw[postaction=decorate] (E) -- (C);
  \draw[postaction=decorate] (D) -- (C);
  \draw[postaction=decorate] (F) -- (D);%
  \draw[postaction=decorate] (F) -- (E);
  \draw[postaction=decorate] (F) -- (G);
  \draw[postaction=decorate] (H) -- (E);
  \draw[postaction=decorate] (H) -- (G);%
  \draw[postaction=decorate] (F) -- (H);
  \draw[postaction=decorate] (I) -- (G);%
  \draw[postaction=decorate] (I) -- (H);
  \draw[postaction=decorate] (G) -- (J);
  \draw[postaction=decorate] (J) -- (I);
  \draw[postaction=decorate] (I) -- (K);
  \draw[postaction=decorate] (K) -- (H);%
  \draw[postaction=decorate] (H) -- (L);
  \draw[postaction=decorate] (E) -- (L);
  \draw[postaction=decorate] (C) -- (L);
  \draw[postaction=decorate] (C) -- (M);
  \draw[postaction=decorate] (A) -- (M);
  \draw[postaction=decorate] (M) -- (L);
  \draw[postaction=decorate] (L) -- (N);
  \draw[postaction=decorate] (H) -- (N);
  \draw[postaction=decorate] (K) -- (N);
  \draw[postaction=decorate] (M) -- (O);
  \draw[postaction=decorate] (O) -- (P);
  \draw[postaction=decorate] (M) -- (P);
  \draw[postaction=decorate] (L) -- (P);
  \draw[postaction=decorate] (P) -- (Q);
  \draw[postaction=decorate] (N) -- (Q);
  \draw[postaction=decorate] (L) -- (Q);
  \draw[postaction=decorate] (N) -- (R);
  \draw[postaction=decorate] (K) -- (R);
  \draw[postaction=decorate] (Q) -- (R);
  \draw[postaction=decorate] (M) -- (S);
  \draw[postaction=decorate] (S) -- (O);
  
  \draw[postaction=decorate] (T) -- (U);
  \draw[postaction=decorate] (V) -- (U);%
  \draw[postaction=decorate] (T) -- (V);
  \draw[postaction=decorate] (U) -- (W);
  \draw[postaction=decorate] (W) -- (X);
  \draw[postaction=decorate] (X) -- (V);
  \draw[postaction=decorate] (W) -- (V);
  \draw[postaction=decorate] (Y) -- (W);%
  \draw[postaction=decorate] (Y) -- (X);
  \draw[postaction=decorate] (Y) -- (Z);
  \draw[postaction=decorate] (X) -- (AA);
  \draw[postaction=decorate] (AA) -- (Z);%
  \draw[postaction=decorate] (Y) -- (AA);
  \draw[postaction=decorate] (AB) -- (Z);%
  \draw[postaction=decorate] (AB) -- (AA);
  \draw[postaction=decorate] (Z) -- (AC);
  \draw[postaction=decorate] (AC) -- (AB);
  \draw[postaction=decorate] (AB) -- (AD);
  \draw[postaction=decorate] (AD) -- (AA);%
  \draw[postaction=decorate] (AA) -- (AE);
  \draw[postaction=decorate] (X) -- (AE);
  \draw[postaction=decorate] (V) -- (AE);
  \draw[postaction=decorate] (V) -- (AF);
  \draw[postaction=decorate] (T) -- (AF);
  \draw[postaction=decorate] (AF) -- (AE);
  \draw[postaction=decorate] (AE) -- (AG);
  \draw[postaction=decorate] (AA) -- (AG);
  \draw[postaction=decorate] (AD) -- (AG);
  \draw[postaction=decorate] (AF) -- (AH);
  \draw[postaction=decorate] (AH) -- (AI);
  \draw[postaction=decorate] (AF) -- (AI);
  \draw[postaction=decorate] (AE) -- (AI);
  \draw[postaction=decorate] (AI) -- (AJ);
  \draw[postaction=decorate] (AG) -- (AJ);
  \draw[postaction=decorate] (AE) -- (AJ);
  \draw[postaction=decorate] (AG) -- (AK);
  \draw[postaction=decorate] (AD) -- (AK);
  \draw[postaction=decorate] (AJ) -- (AK);
  \draw[postaction=decorate] (AF) -- (AL);
  \draw[postaction=decorate] (AL) -- (AH);
  \draw[-Stealth, >={Stealth[scale=1.9]}, purple, very thick] (AM) -- (AN);
  \draw[magenta, ultra thick, dashed] (AO) .. controls (3.22, 8.75) and (3.00, 8.00) .. (AP);
  \draw[magenta, ultra thick, dashed] (AP) .. controls (3.75, 3.75) and (3.25, 1.75) .. (AS);
  \draw[magenta, ultra thick, dashed] (AV) .. controls (14.25, 2.50) and (14.50, 6.00) .. (AW);
  \draw[magenta, ultra thick, dashed] (AW) .. controls (18.25, 4.75) and (20.00, 5.25) .. (AZ);
  \draw[magenta, ultra thick, dashed] (AZ) .. controls (20.50, 8.00) and (20.00, 9.00) .. (BC);
  \draw[red, very thick] (B) -- (A) -- (C) -- cycle;
  \draw[red, very thick] (Y) -- (X) -- (AA) -- cycle;
  \draw[blue, very thick] (AE) -- (AI) -- (AJ) -- cycle;
  \draw[red, very thick] (AL) -- (AF) -- (AH) -- cycle;
  \node[above, text=blue, font=\footnotesize] at (BF) {$\mathbf{|-1,-1\rangle}$};
  \node[above, text=blue, font=\footnotesize] at (BH) {$\mathbf{|2,2\rangle}$};
  \node[above, text=blue, font=\footnotesize] at (BJ) {$\mathbf{|3,3\rangle}$};
  \node[above, text=blue, font=\footnotesize] at (BM) {$\mathbf{|4,4\rangle}$};
  \node[above, text=blue, font=\footnotesize] at (BN) {$\mathbf{|5,5\rangle}$};
  \node[above, text=blue, font=\footnotesize] at (BP) {$\mathbf{|-6,-6\rangle}$};
  \node[above, text=blue, font=\footnotesize] at (BQ) {$\mathbf{|-7,-7\rangle}$};
  \node[above, text=blue, font=\footnotesize] at (BR) {$\mathbf{|8,8\rangle}$};
  
  \node[above, text=blue, font=\footnotesize] at (BS) {$\mathbf{|8,8\rangle}$};
  \node[above, text=blue, font=\footnotesize] at (BT) {$\mathbf{|-7,-7\rangle}$};
  \node[above, text=blue, font=\footnotesize] at (BU) {$\mathbf{|-6,-6\rangle}$};
  \node[above, text=blue, font=\footnotesize] at (BV) {$\mathbf{|5,5\rangle}$};
  \node[above, text=blue, font=\footnotesize] at (BW) {$\mathbf{|4,4\rangle}$};
  \node[above, text=blue, font=\footnotesize] at (BX) {$\mathbf{|-4,-4\rangle}$};
  \node[above, text=blue, font=\footnotesize] at (BY) {$\mathbf{|4,4\rangle}$};
  \node[above, text=blue, font=\footnotesize] at (BZ) {$\mathbf{|4,4\rangle}$};
  \node[above, text=blue, font=\footnotesize] at (CA) {$\mathbf{|3,3\rangle}$};
  \node[above, text=blue, font=\footnotesize] at (CB) {$\mathbf{|2,2\rangle}$};
  \node[above, text=blue, font=\footnotesize] at (CC) {$\mathbf{|1,1\rangle}$};
  \draw[custom3, thick, dotted,ultra thick] (12.50, 7.25) arc (-137.1:17.5:4.78);
  \draw[Stealth-Stealth, custom3] (CF) -- node[above, sloped, font=\large, text=custom3, pos=0.8] {$r_{loc}$} (CG);
  \draw[dotted, fill=white] (CI) circle (0.35);
  \node[above, text=red, font=\Huge] at (CH) {$\mathbf{+}$};
  \draw[dotted, fill=white] (CL) circle (0.35);
  \node[above, text=red, font=\Huge] at (CK) {$\mathbf{+}$};
  \draw[dotted, fill=white] (CN) circle (0.35);
  \node[above, text=red, font=\Huge] at (CP) {$\mathbf{+}$};
  \draw[dotted, fill=white] (CQ) circle (0.35);
  \node[above, text=red, font=\Huge] at (CS) {$\mathbf{-}$};
\end{tikzpicture}
\caption{Illustration of the procedure to move a disclination defect in the lattice gauge theory. (Left) The initial position of the disclination is shown in the subfigure. The 2-simplexes shaded in yellow possess nonzero dipole moments. The triangle with borders highlighted red encloses one end of the long dipole that extends till infinity (see Fig. \ref{SMfig2} for details). (Right) The motion of a defect can only proceed via the application of operators within some length $r_{loc}$ in a single step. The figure exhibits an intermediate state for moving the disclination to a new 2-simplex. The triangle with borders highlighted in blue is the negative end of the dipole, which has been shifted to a new location (the string of triangles shaded yellow on the right side of the simplicial complex). }
\label{SMfig3a}
\end{figure}
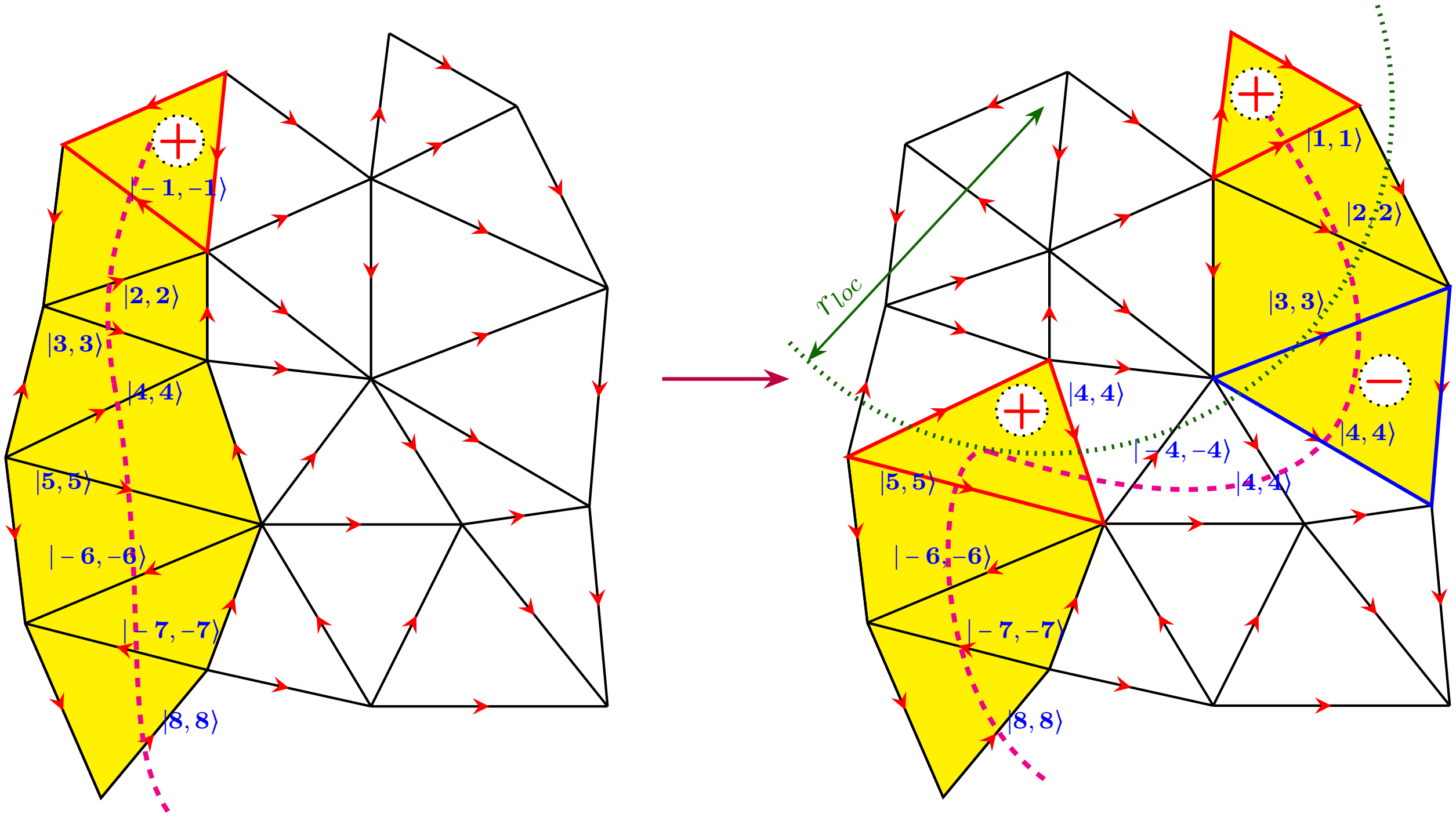

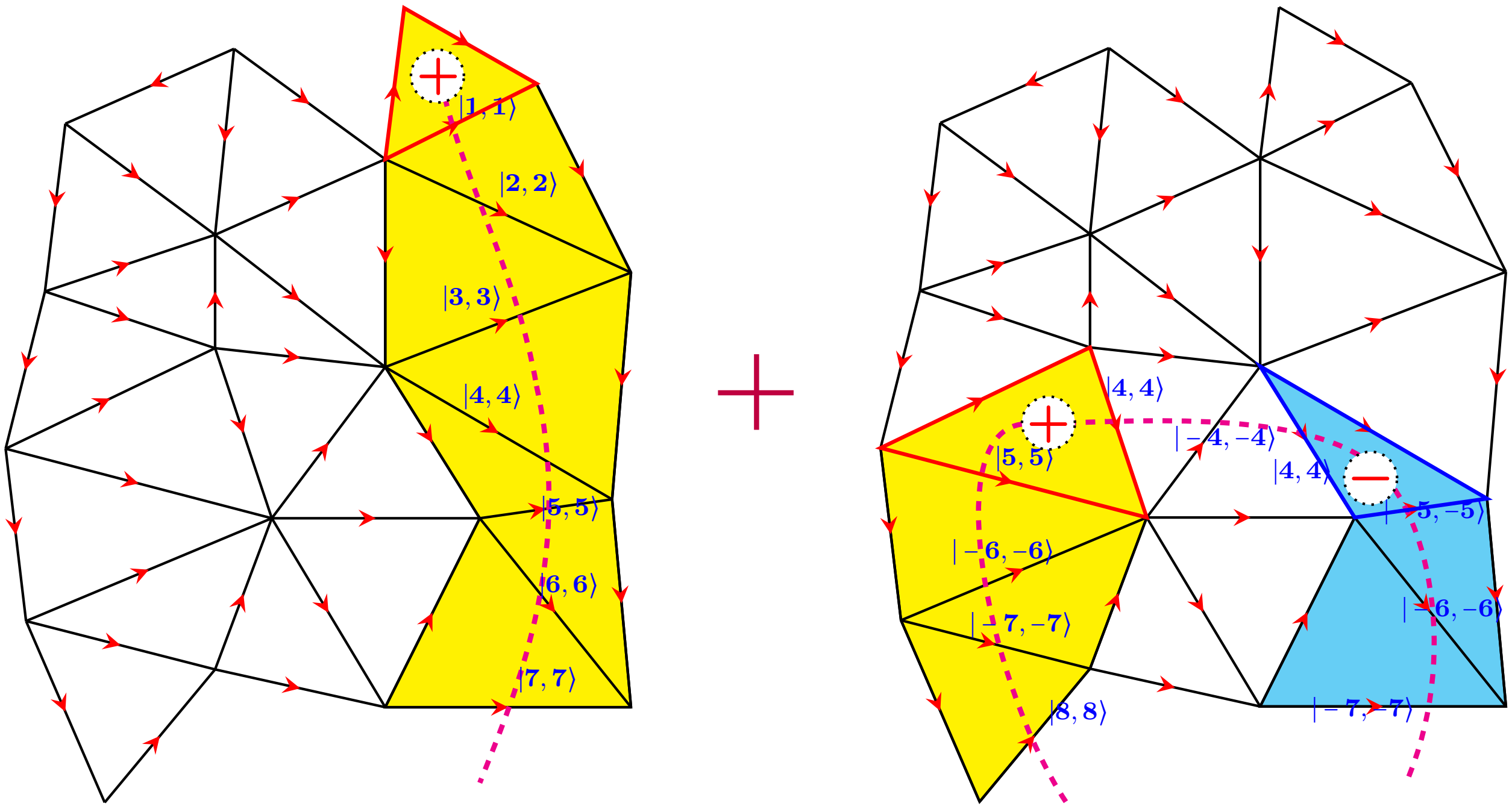
\begin{figure}
\begin{tikzpicture}[scale=0.83,thick,decoration={
    markings,
    mark=at position 0.5 with {\arrow[red,scale=1.3]{stealth}}}]
  \coordinate (A) at (4.75, 10.96);
  \coordinate (B) at (2.52, 9.97);
  \coordinate (C) at (4.50, 8.50);
  \coordinate (D) at (2.25, 7.75);
  \coordinate (E) at (4.50, 7.00);
  \coordinate (F) at (1.73, 5.67);
  \coordinate (G) at (2.00, 3.39);
  \coordinate (H) at (5.25, 4.75);
  \coordinate (I) at (4.50, 2.75);
  \coordinate (J) at (3.04, 0.99);
  \coordinate (K) at (6.75, 2.25);
  \coordinate (L) at (6.75, 6.75);
  \coordinate (M) at (6.75, 9.50);
  \coordinate (N) at (8.00, 4.75);
  \coordinate (O) at (8.75, 10.50);
  \coordinate (P) at (10.00, 8.00);
  \coordinate (Q) at (9.75, 5.00);
  \coordinate (R) at (10.00, 2.25);
  \coordinate (S) at (7.00, 11.50);
  \coordinate (T) at (16.32, 10.97);
  \coordinate (U) at (14.09, 9.98);
  \coordinate (V) at (16.07, 8.51);
  \coordinate (W) at (13.82, 7.76);
  \coordinate (X) at (16.07, 7.01);
  \coordinate (Y) at (13.30, 5.68);
  \coordinate (Z) at (13.57, 3.40);
  \coordinate (AA) at (16.82, 4.76);
  \coordinate (AB) at (16.07, 2.76);
  \coordinate (AC) at (14.61, 1.00);
  \coordinate (AD) at (18.32, 2.26);
  \coordinate (AE) at (18.32, 6.76);
  \coordinate (AF) at (18.32, 9.51);
  \coordinate (AG) at (19.57, 4.76);
  \coordinate (AH) at (20.32, 10.51);
  \coordinate (AI) at (21.57, 8.01);
  \coordinate (AJ) at (21.32, 5.01);
  \coordinate (AK) at (21.57, 2.26);
  \coordinate (AL) at (18.57, 11.51);
  \coordinate (AM) at (7.48, 10.57);
  \coordinate (AN) at (8.75, 6.50);
  \coordinate (AO) at (7.75, 9.25);
  \coordinate (AP) at (8.50, 8.00);
  \coordinate (AQ) at (8.00, 1.25);
  \coordinate (AR) at (9.25, 4.25);
  \coordinate (AS) at (8.50, 2.50);
  \coordinate (AT) at (15.75, 1.00);
  \coordinate (AU) at (15.25, 6.00);
  \coordinate (AV) at (14.75, 2.50);
  \coordinate (AW) at (14.00, 6.00);
  \coordinate (AX) at (19.75, 5.50);
  \coordinate (AY) at (16.25, 6.00);
  \coordinate (AZ) at (18.75, 6.25);
  \coordinate (BA) at (20.25, 1.25);
  \coordinate (BB) at (20.50, 5.00);
  \coordinate (BC) at (21.00, 3.00);
  \coordinate (BD) at (11.66, 6.92);
  \coordinate (BE) at (11.66, 5.92);
  \coordinate (BF) at (11.15, 6.41);
  \coordinate (BH) at (12.15, 6.41);
  \coordinate (BJ) at (8.11, 9.86);
  \coordinate (BM) at (8.65, 8.85);
  \coordinate (BN) at (7.90, 7.34);
  \coordinate (BP) at (8.17, 6.04);
  \coordinate (BR) at (9.20, 4.56);
  \coordinate (BS) at (9.18, 3.54);
  \coordinate (BT) at (8.90, 2.30);
  \coordinate (BU) at (15.92, 1.86);
  \coordinate (BV) at (15.16, 3.02);
  \coordinate (BW) at (14.92, 3.99);
  \coordinate (BX) at (15.21, 5.22);
  \coordinate (BY) at (16.67, 6.14);
  \coordinate (BZ) at (17.86, 5.49);
  \coordinate (CA) at (18.88, 5.05);
  \coordinate (CB) at (20.63, 4.52);
  \coordinate (CC) at (20.87, 3.22);
  \coordinate (CD) at (19.68, 1.90);
  \coordinate (CE) at (7.44, 10.60);
  \coordinate (CF) at (7.44, 10.60);
  \coordinate (CG) at (7.45, 10.18);
  \coordinate (CH) at (15.52, 6.01);
  \coordinate (CI) at (15.52, 6.01);
  \coordinate (CJ) at (15.52, 5.58);
  \coordinate (CK) at (19.78, 5.28);
  \coordinate (CL) at (19.78, 5.28);
  \coordinate (CM) at (19.78, 4.86);

  \filldraw[fill=yellow] (S) -- (M) -- (L) -- (N) -- (K) -- (R) -- (Q) -- (P) -- (O) -- cycle;
  \filldraw[fill=cyan, fill opacity=0.6] (AE) -- (AG) -- (AD) -- (AK) -- (AJ) -- cycle;
  \filldraw[fill=yellow] (X) -- (Y) -- (Z) -- (AC) -- (AB) -- (AA) -- cycle;
  \draw[postaction=decorate](A) -- (B);
  \draw[postaction=decorate](B) -- (C);
  \draw[postaction=decorate](A) -- (C);
  \draw[postaction=decorate](B) -- (D);
  \draw[postaction=decorate](D) -- (E);
  \draw[postaction=decorate](E) -- (C);
  \draw[postaction=decorate](D) -- (C);
  \draw[postaction=decorate](D) -- (F);
  \draw[postaction=decorate](F) -- (E);
  \draw[postaction=decorate](F) -- (G);
  \draw[postaction=decorate](E) -- (H);
  \draw[postaction=decorate](G) -- (H);
  \draw[postaction=decorate](F) -- (H);
  \draw[postaction=decorate](G) -- (I);
  \draw[postaction=decorate](I) -- (H);
  \draw[postaction=decorate](G) -- (J);
  \draw[postaction=decorate](J) -- (I);
  \draw[postaction=decorate](I) -- (K);
  \draw[postaction=decorate](H) -- (K);
  \draw[postaction=decorate](H) -- (L);
  \draw[postaction=decorate](E) -- (L);
  \draw[postaction=decorate](C) -- (L);
  \draw[postaction=decorate](C) -- (M);
  \draw[postaction=decorate](A) -- (M);
  \draw[postaction=decorate](M) -- (L);
  \draw[postaction=decorate](L) -- (N);
  \draw[postaction=decorate](H) -- (N);
  \draw[postaction=decorate](K) -- (N);
  \draw[postaction=decorate](M) -- (O);
  \draw[postaction=decorate](O) -- (P);
  \draw[postaction=decorate](M) -- (P);
  \draw[postaction=decorate](L) -- (P);
  \draw[postaction=decorate](P) -- (Q);
  \draw[postaction=decorate](N) -- (Q);
  \draw[postaction=decorate](L) -- (Q);
  \draw[postaction=decorate](N) -- (R);
  \draw[postaction=decorate](K) -- (R);
  \draw[postaction=decorate](Q) -- (R);
  \draw[postaction=decorate](M) -- (S);
  \draw[postaction=decorate](S) -- (O);
  \draw[postaction=decorate](T) -- (U);
  \draw[postaction=decorate](U) -- (V);
  \draw[postaction=decorate](T) -- (V);
  \draw[postaction=decorate](U) -- (W);
  \draw[postaction=decorate](W) -- (X);
  \draw[postaction=decorate](X) -- (V);
  \draw[postaction=decorate](W) -- (V);
  \draw[postaction=decorate](W) -- (Y);
  \draw[postaction=decorate](Y) -- (X);
  \draw[postaction=decorate](Y) -- (Z);
  \draw[postaction=decorate](X) -- (AA);
  \draw[postaction=decorate](Z) -- (AA);
  \draw[postaction=decorate](Y) -- (AA);
  \draw[postaction=decorate](Z) -- (AB);
  \draw[postaction=decorate](AB) -- (AA);
  \draw[postaction=decorate](Z) -- (AC);
  \draw[postaction=decorate](AC) -- (AB);
  \draw[postaction=decorate](AB) -- (AD);
  \draw[postaction=decorate](AA) -- (AD);
  \draw[postaction=decorate](AA) -- (AE);
  \draw[postaction=decorate](X) -- (AE);
  \draw[postaction=decorate](V) -- (AE);
  \draw[postaction=decorate](V) -- (AF);
  \draw[postaction=decorate](T) -- (AF);
  \draw[postaction=decorate](AF) -- (AE);
  \draw[postaction=decorate](AE) -- (AG);
  \draw[postaction=decorate](AA) -- (AG);
  \draw[postaction=decorate](AD) -- (AG);
  \draw[postaction=decorate](AF) -- (AH);
  \draw[postaction=decorate](AH) -- (AI);
  \draw[postaction=decorate](AF) -- (AI);
  \draw[postaction=decorate](AE) -- (AI);
  \draw[postaction=decorate](AI) -- (AJ);
  \draw[postaction=decorate](AG) -- (AJ);
  \draw[postaction=decorate](AE) -- (AJ);
  \draw[postaction=decorate](AG) -- (AK);
  \draw[postaction=decorate](AD) -- (AK);
  \draw[postaction=decorate](AJ) -- (AK);
  \draw[postaction=decorate](AF) -- (AL);
  \draw[postaction=decorate](AL) -- (AH);
  \draw[magenta, ultra thick, dashed] (AM) .. controls (7.75, 9.25) and (8.50, 8.00) .. (AN);
  \draw[magenta, ultra thick, dashed] (AN) .. controls (9.25, 4.25) and (8.50, 2.50) .. (AQ);
  \draw[magenta, ultra thick, dashed] (AT) .. controls (14.75, 2.50) and (14.00, 6.00) .. (AU);
  \draw[magenta, ultra thick, dashed] (AU) .. controls (16.25, 6.00) and (18.75, 6.25) .. (AX);
  \draw[magenta, ultra thick, dashed] (AX) .. controls (20.50, 5.00) and (21.00, 3.00) .. (BA);
  \draw[purple, ultra thick] (BD) -- (BE);
  \draw[purple, ultra thick] (BF) -- (BH);
  \node[above, text=blue, font=\footnotesize] at (BJ) {$\mathbf{|1,1\rangle}$};
  \node[above, text=blue, font=\footnotesize] at (BM) {$\mathbf{|2,2\rangle}$};
  \node[above, text=blue, font=\footnotesize] at (BN) {$\mathbf{|3,3\rangle}$};
  \node[above, text=blue, font=\footnotesize] at (BP) {$\mathbf{|4,4\rangle}$};
  \node[above, text=blue, font=\footnotesize] at (BR) {$\mathbf{|5,5\rangle}$};
  \node[above, text=blue, font=\footnotesize] at (BS) {$\mathbf{|6,6\rangle}$};
  \node[above, text=blue, font=\footnotesize] at (BT) {$\mathbf{|7,7\rangle}$};
  \node[above, text=blue, font=\footnotesize] at (BU) {$\mathbf{|8,8\rangle}$};
  \node[above, text=blue, font=\footnotesize] at (BV) {$\mathbf{|-7,-7\rangle}$};
  \node[above, text=blue, font=\footnotesize] at (BW) {$\mathbf{|-6,-6\rangle}$};
  \node[above, text=blue, font=\footnotesize] at (BX) {$\mathbf{|5,5\rangle}$};
  \node[above, text=blue, font=\footnotesize] at (BY) {$\mathbf{|4,4\rangle}$};
  \node[above, text=blue, font=\footnotesize] at (BZ) {$\mathbf{|-4,-4\rangle}$};
  \node[above, text=blue, font=\footnotesize] at (CA) {$\mathbf{|4,4\rangle}$};
  \node[above, text=blue, font=\footnotesize] at (CB) {$\mathbf{|-5,-5\rangle}$};
  \node[above, text=blue, font=\footnotesize] at (CC) {$\mathbf{|-6,-6\rangle}$};
  \node[above, text=blue, font=\footnotesize] at (CD) {$\mathbf{|-7,-7\rangle}$};
  \draw[red, very thick] (S) -- (M) -- (O) -- cycle;
  \draw[red, very thick] (X) -- (Y) -- (AA) -- cycle;
  \draw[blue, very thick] (AE) -- (AG) -- (AJ) -- cycle;
  \draw[dotted, fill=white] (CE) circle (0.35);
  \node[above, text=red, font=\Huge] at (CG) {$\mathbf{+}$};
  \draw[dotted, fill=white] (CH) circle (0.35);
  \node[above, text=red, font=\Huge] at (CJ) {$\mathbf{+}$};
  \draw[dotted, fill=white] (CK) circle (0.35);
  \node[above, text=red, font=\Huge] at (CM) {$\mathbf{-}$};
\end{tikzpicture}
	\caption{Illustration of the shifted disclination shown in the right subfigure of Fig. \ref{SMfig3a} as an aggregate of multiple defects. The 2-simplexes with yellow shading have a nonzero dipole moment, whereas those shaded cyan possess a dipole moment that is equal in magnitude but opposite in direction. The shifted disclination can be interpreted as a new disclination that has been shifted to the new position (Left) along with two oppositely oriented dipoles (Right) with the positive end of one dipole (triangle with red-highlighted borders in the string of yellow-shaded 2-simplexes extending to infinity) and the negative end of the other dipole (triangle with blue-highlighted borders in the string of cyan-shaded 2-simplexes extending to infinity) being created simultaneously.} 
	\label{SMfig3}
\end{figure}

We now discuss the procedure to construct the disclination defect shown in Fig. \ref{fig2} of the main paper. We begin by creating a quadrupole and translating one of the constituent dipoles to infinity, as explained in the paragraph above (shown in the left image in Fig. \ref{SMfig2}). In the next step, we repeat the previous step to create a dipole in the adjacent 2-simplex so that, now, two adjacent triangles in $\Lambda$ have parallel dipole moments (center image in Fig. \ref{SMfig2}). We keep repeating this procedure until we obtain a string of 2-simplexes, each with a nonzero dipole moment, that extends from the location of the first simplex to infinity (right image in Fig. \ref{SMfig2}). This string of dipoles can equivalently be interpreted as a long dipole with one of the charges at the 2-simplex in which the first dipole was constructed and the opposite charge at infinity.

Since a disclination is a nonlocal defect, it is not possible to construct an operator that moves the complete excitation simultaneously. Let us suppose that $r_{loc}$ is a length scale associated with locality, i.e., we can only apply operators within a radius of $r_{loc}$ in a single step.
For example, consider the disclination defect shown in the left subfigure of Fig. \ref{SMfig3a}, where all the 2-simplexes along the pink dashed line have nonzero dipole moments aligned parallel to each other; hence resulting in a long dipole, as explained above, with the positively charged end in the triangle with the borders highlighted red and the negatively charged end at infinity. We can now apply the operator $\hat{T}^e_{m,n}$ on the various edges of $\Lambda$ within $r_{loc}$ distance of the positively charged end, such that we obtain the configuration shown in the right subfigure in Fig. \ref{SMfig3a}. The triangle with blue-highlighted borders is the negatively charged end of the dipole. The state described in the right sub-figure can be interpreted as a combination of the two configurations shown in Fig. \ref{SMfig3} (here by combination we mean that if some edge has the state $\hat{T}^e_{a,b}|0,0\rangle_e=|a,b\rangle_e$ in the first sub-figure and $\hat{T}^e_{c,d}|0,0\rangle_e=|c,d\rangle_e$ in the second sub-figure, then their combination will be $\hat{T}^e_{a,b}\hat{T}^e_{c,d}|0,0\rangle_e=|a+c,b+d\rangle_e$). The left sub-figure shows a disclination shifted to a new 2-simplex, and the second sub-figure illustrates two new disclinations with opposite charges. Therefore, we see that the motion of disclinations proceeds via the creation of additional excitations. We would like to point out that this is analogous to the discussion of defects of the continuum field theory discussed in the main paper, in which the motion of a pair of disclinations proceeds via the exchange of dipoles. The oppositely charged disclinations in the right subfigure in Fig. \ref{SMfig3} play the role of a dipole in the lattice gauge theory formulation.

\section{Derivation of the continuum Lagrangian density $\mathcal{L}^G$}
In this section, we describe the procedure to obtain $\mathcal{L}^G$ from  $\mathcal{L}':=\mathcal{L}+\mathcal{L}_{Higgs}$. As a result of the potential terms in the $\mathcal{L}_{Higgs}$, the scalar fields $\Phi_x$ and $\Phi_y$ will acquire a nonzero amplitude $\Phi_x=v_R e^{iu_x}$ and $\Phi_y=v_R e^{iu_y}$ \cite{propitius1995topologicalinteractionsbrokengauge, PhysRevLett.112.141602}. The symmetry-broken theory will be of the form
\begin{equation}\label{SMeqn2}
	\mathcal{L}'=
	-v_R^2(\partial_\mu u_a+R^a_{\mu}-l^{-1}\epsilon^{ai}\omega_\mu r^i)^2-v_\omega^2(\partial_\mu\theta+4\omega_\mu)^2+\mathcal{L}.
\end{equation}
In the $R^a_0=\omega_0=A_0=0$ gauge, the energy density corresponding to $\mathcal{L}'$ for time-independent field configurations is non-negative and therefore, the net energy can only be finite when the fields at $r\to \infty$ are of the form
\begin{equation}
	\partial_k\theta+4\omega_k=0,\qquad \partial_k u_a+R^a_{k}-l^{-1}\epsilon^{ai}\omega_k r^i=0.
\end{equation}
These constraints, along with the compact nature of $\theta$ and $u_a$ fields, impose flux-quantization conditions on the configuration space of the gauge fields:
\begin{equation}
	\oint_{\gamma_{(r\to\infty)}} \omega=\int R^C\in\frac{2\pi\mathbb{Z}}{4}\mod{2\pi},\qquad \oint_{\gamma_{(r\to\infty)}} R^a-l^{-1}\epsilon^{ai}\omega r^i\approx\int T^a-l^{-1}\epsilon^{ai}r^i R^C\in2\pi\mathbb{Z},
\end{equation}
where $\gamma$ is some path in the constant-time spatial slice. The usage of the “$\approx$” sign anywhere in this document implies that we have used the infinitesimal-defect approximation ($\omega_\mu\approx 0$ and $R^a_\mu\approx l^{-1}\delta^a_\mu$) mentioned in the main paper. We proceed by simplifying Eq. (\ref{SMeqn2}) by applying the Hubbard-Stratonovich transformation to make the quadratic terms linear via the introduction of the new fields $\psi^\mu$ and $\phi^\mu_a$:
\begin{equation}\label{SMeqn5}
	\mathcal{L}'=-\phi^\mu_a(\partial_\mu u_{a}+R^a_{\mu}-l^{-1}\epsilon^{ai}\omega_\mu r^i)-\psi^\mu(\partial_\mu\theta+4\omega_\mu)+\frac{1}{4v_R^2}(\phi_a^\mu)^2+\frac{1}{4v_\omega^2}(\psi^\mu)^2+\mathcal{L}.
\end{equation}
In general, the fields $u_a$ and $\theta$ will consist of spatially smooth and singular contributions, but for the sake of this discussion, having the foresight that we are only interested in the case with no external currents, we will use the same labels to refer to the spatially smooth component of the fields. So far, we have not included conservation of unit cell number as a constraint in our theory. Prohibiting the creation and annihilation of interstitials is equivalent to necessitating that the area of the crystalline material does not change with time as a result of the displacement field. Since in the above discussion, the field $u_a$ plays a role analogous to the displacement field, we require that the constraint $\partial_a \partial_t u_a-\partial_t \partial_a u_a=0$ \cite{PhysRevLett.120.195301} holds true. We impose it in our calculation as a Lagrange multiplier constraint $\mathcal{L}+\alpha(\partial_a \partial_t u_a-\partial_t \partial_a u_a)$.

We proceed by integrating out the fields $u_a$ and $\theta$, which ends up enforcing the conditions
\begin{equation}\label{SMeqn6}
    \partial_t(\phi_a^t+\partial_a\alpha)+\partial_i(\phi_a^i-\delta^i_a \partial_t\alpha)=0, \qquad 
	\partial_t \psi^t+\partial_i\psi^i=0.
\end{equation}
The two constraints in Eq. (\ref{SMeqn6}) can be viewed as Maxwell's equations for some electric and magnetic fields, thereby making their solution in terms of gauge fields evident \cite{PhysRevLett.124.050402}:
\begin{equation}
    \begin{split}
        \phi_a^t&=-(\partial_x B^a_y-\partial_y B^a_x)-\partial_a\alpha,\\
        \phi_a^i&=\epsilon^{ij}(\partial_t B^a_j-\partial_j B^a_t)+\delta_a^i\partial_t\alpha,\\
        \psi^t&=-(\partial_x b'_y-\partial_y b'_x),\\
        \psi^i&=\epsilon^{ij}(\partial_t b'_j-\partial_j b'_t),
    \end{split}
\end{equation}
where the gauge fields transform as $B^a_\mu\to B^a_\mu+\partial_\mu \lambda^a$ and $b'_\mu\to b'_\mu+\partial_\mu \eta$. Now, since we are interested in the low-energy field theory, we take the limit $v_R,v_\omega\to\infty$:
\begin{equation}\label{SMeqn8}
    \mathcal{L}'=\frac{1}{2\pi} \epsilon^{\mu\nu\rho}(R^a_{\mu}-l^{-1}\epsilon^{ai}r^i\omega_\mu)\partial_\nu B^a_{\rho}+\frac{4}{2\pi}\epsilon^{\mu\nu\rho}\omega_\mu \partial_\nu b'_\rho-\alpha (\partial_a R_t^a-l^{-1}\epsilon^{ai}\partial_a\omega_t r^i-\partial_t R_a^a+l^{-1}\epsilon^{ai}\partial_t\omega_a r^i)+\mathcal{L}.
\end{equation}
The Lagrange multiplier field $\alpha$ can now be integrated out, hence enforcing the condition $T^a_{[at]}-l^{-1}\epsilon^{ai}R^C_{[at]}r^i\approx0$, which specifies that isolated dislocations cannot move perpendicular to their Burgers vector. The gauge field $B^a_\mu$ couples to both dislocations and disclinations in Eq. (\ref{SMeqn8}). To construct defect operators for isolated excitations, we define a new gauge field $b_\mu:=b'_\mu-\frac{1}{4l}B^a_{\mu}\epsilon^{ai}r^i$ \cite{SciPostPhys.15.4.153} that solely couples to disclinations and undergoes gauge transformations of the form
\begin{equation}\label{SMeqn9}
    \begin{split}
        b_\mu&\to b_\mu+\partial_\mu\eta-\frac{1}{4l}\epsilon^{ai}r^i\partial_\mu\lambda^a\\
        &=b_\mu+\partial_\mu\eta'+\frac{1}{4l}\epsilon^{a\mu}\lambda^a,
    \end{split}
\end{equation}
where $\eta':=\eta-\frac{1}{4l}\epsilon^{ai}r^i\lambda^a$. Upon substituting the gauge field defined above into Eq. (\ref{eqn9},) we finally obtain
\begin{equation}
    \mathcal{L}'\approx\mathcal{L}^G=\frac{1}{2\pi}B^a\wedge T^a+\frac{4}{2\pi}b\wedge d\omega+\frac{2k_3}{4\pi}\omega\wedge d\omega+\frac{1}{2\pi}\omega\wedge \vec{k}_5.\vec{T}+\frac{2k_1}{4\pi}a\wedge da+\frac{k_2}{2\pi}a\wedge d\omega +\frac{1}{2\pi}a\wedge \vec{k}_4.\vec{T}.
\end{equation}

\section{Derivation of the continuum Lagrangian density for M=3 rotational symmetry}
Eq. (\ref{eqn4}) is constructed in \cite{PhysRevResearch.3.013040, PhysRevLett.129.275301} by considering a basis in which the $x$ and $y$ axes subtend an angle of $\frac{2\pi}{M}$ for a crystal with $M$-fold rotation symmetry. In contrast to the case with $M=4$, where the above definition coincides with the orthogonal axes for the coordinates $x^\mu$, for $M=3$, we need to transform the coframe fields to agree with the convention used in constructing the Lagrangian density. In this section, we will continue to label the translation fields by $R^a_\mu$, whereas we will denote the coframe fields by $e^a_\mu$. The transformation between the two sets of fields is:
\begin{equation}\label{SMeqn11}
    \vec{R}_\mu=
    \begin{bmatrix}
        1&0\\
        -\frac{1}{2}&\frac{\sqrt{3}}{2}
    \end{bmatrix}
    \vec{e}_\mu.
\end{equation}
We will label the transformation matrix in Eq. (\ref{SMeqn11}) as $S$. To characterize the dislocation density along the $x-$axis and the $y-$axis (along $U(\frac{2\pi}{3})\hat{x}$), we define a rotated torsion tensor $\vec{T}:=d\vec{R}+\hat{g} \omega\wedge\vec{R}$, where $\hat{g}:=iS\sigma_y S^{-1}$. The gauge transformation for the field $R^a_i$ will be of the form
\begin{equation}
	R^a_{\mu}\to R^a_{\mu}+\partial_\mu\alpha^a+l^{-1}S^{ac} \epsilon^{c\mu}\beta ,
\end{equation}
whereas the gauge transformations for the other fields will be unchanged. To impose the flux quantization conditions on the configuration space of the crystalline gauge fields, we will couple Higgs terms to $\mathcal{L}$:
\begin{equation}\label{SMeqn13}
	\mathcal{L}'=\sum_{a'=x,y}-|(-i\partial_\mu+R^{a'}_\mu-l^{-1}S^{a'c}\epsilon^{ci}\omega_\mu r^i)\Phi_{a'}|^2-v_\omega^2(\partial_\mu \theta+3\omega_\mu)^2
    -\frac{\lambda}{4}(|\Phi_a|^2-v_R^2)^2+\mathcal{L},
\end{equation}
where the primed index $a'$ indicates that its repetition does not imply summation. The Goldstone field transforms as $\theta\to\theta +3\beta$ and the scalar fields $\Phi_{a'}$ transform under a combination of local $U(1)$ charge and dipole symmetry as $\Phi_{a'}\to\Phi_{a'} e^{-i(\alpha^{a'}+\beta  l^{-1}S^{a'c}\epsilon^{ci} r^i)}$. The potential term in Eq. (\ref{SMeqn13}) imparts a non-zero amplitude to the scalar fields as $\Phi_{a'}=v_R e^{iu_{a'}}$, and the compactness of the fields $u_{a'}$ and $\theta$ restricts the configuration space of the crystalline gauge fields to configurations with quantized fluxes of the form
\begin{equation}
	\oint_{\gamma_{(r\to\infty)}} \omega=\int R^C\in\frac{2\pi\mathbb{Z}}{3}\mod{2\pi},\qquad \oint_{\gamma_{(r\to\infty)}} R^{a}-l^{-1}S^{ac}\epsilon^{ci}\omega r^i\approx\int T^a-l^{-1} S^{ac} \epsilon^{ci} r^i R^C\in2\pi\mathbb{Z}.
\end{equation}
The condition of lattice-site number conservation can be imposed by introducing the area conservation constraint $(S^{-1})^{ab}\partial_a \partial_t u_b-(S^{-1})^{ab} \partial_t \partial_a u_b=0$. We can now repeat the procedure followed in the previous section from Eq. (\ref{SMeqn5})-(\ref{SMeqn8}),  thereby leading to
\begin{equation}
    \mathcal{L}'\approx\mathcal{L}^G=\frac{1}{2\pi}B^a\wedge T^a+\frac{3}{2\pi}b\wedge d\omega+\mathcal{L},
\end{equation}
with the additional constraint $(S^{-1})^{ba}T^a_{[bt]}-\epsilon^{ai} r^i R^C_{[at]}\approx0$ that appears as a result of imposing unit cell number conservation. The gauge transformations for the new fields are
\begin{equation}
\begin{split}
    B_\mu^a&\to B_\mu^a+\partial_\mu\lambda^a\\
    b_\mu&\to b_\mu+\partial_\mu\eta+\frac{1}{3l}S^{ac}\epsilon^{c\mu}\lambda^{a}
\end{split}
\end{equation}

\section{Details of canonical quantization}

We will first discuss the quantization of the theory described by Eq. (\ref{eqn9}) in the main text by applying the Hamiltonian method \cite{dirac2013lectures,matschull1996diracscanonicalquantizationprogramme, WonTaeKim_1999, dunne1999aspectschernsimonstheory}. The Lagrangian density Eq. (\ref{eqn9}) is of the form $\mathcal{L}^G=\frac{\epsilon^{ij}}{4\pi}c^I_i\dot{c}^J_j K^{IJ}+\frac{\epsilon^{ij}}{2\pi}c^I_t F^J_{[ij]} K^{IJ}+\alpha (\dot{R}_a^a-l^{-1}\epsilon^{ai}\dot{\omega}_a r^i)-\alpha (\partial_a R_t^a+\epsilon^{ab}\omega_a R^b_t-\epsilon^{ab}\omega_t R^b_a-l^{-1}\epsilon^{ai}\partial_a\omega_t r^i)$ where the gauge field $c^I_\mu\in\{a_\mu,\omega_\mu,R^a_\mu,B^a_\mu,b_\mu\}$ and $\epsilon^{ij}F^J_{[ij]}K^{IJ}$ are the fluxes

\begin{equation}\label{SMeqn17aa}
    4\epsilon^{ij}\partial_i\omega_j,
\end{equation}
\begin{equation}\label{SMeqn19aa}
    \epsilon^{ij}(\partial_i R_j^a+\epsilon^{ab}\omega_i R_j^b),
\end{equation}
\begin{equation}\label{SMeqn18aa}
    \epsilon^{ij}(2 k_1\partial_i a_j+k_2\partial_i \omega_j+\vec{k}_4.\vec{T}_{[ij]}),
\end{equation}
\begin{equation}\label{SMeqn20aa}
    \epsilon^{ij}(\partial_i B^a_{j}+\epsilon^{ab}\omega_i B^b_{j}+k_5^a \partial_i \omega_j+k_4^a \partial_i a_j+\epsilon^{ab}k_4^b\omega_i a_j),
\end{equation}
\begin{equation}\label{SMeqn21aa}
    \epsilon^{ij}(-\epsilon^{ab}B^a_{i}R^b_j+4\partial_i b_j+2k_3\partial_i\omega_j+k_5^a\partial_i R_j^a+k_2\partial_i a_j-k_4^a\epsilon^{ab}a_i R_j^b).
\end{equation}
Here we have used the notation $\dot{c}_\mu^I:=\partial_t c_\mu^I$. The canonical conjugate momenta for the gauge fields will be defined as $\Pi_{c_\mu^I}:=\frac{\delta\mathcal{L}^G}{\delta \dot{c}_\mu^I}$ and $\Pi_{\alpha}:=\frac{\delta\mathcal{L}^G}{\delta \dot{\alpha}}$. Note that only in this section, we use the notation where the ‘$\approx$' symbol is to be interpreted as a weak equality, i.e., an equality that is only true on the constraint subspace. The Hamiltonian density corresponding to the above Lagrangian will be
\begin{equation}
\begin{split}
    \mathcal{H}^G=&\sum _{c_t^I} u_{c_t^I} \Pi_{c_t^I}+u_{\alpha}\Pi_{\alpha}-\frac{\epsilon^{ij}}{2\pi}c^I_t F^J_{[ij]} K^{IJ}+\sum_{c_i^I\notin \{R^x_x,R^y_y,\omega_i\}} u_{c_i^I}\Big(\Pi_{c_i^I}-\frac{\epsilon^{ij}}{4\pi}c_j^J K^{IJ}\Big)\\
    &+\sum_{c_i^I\in\{R_x^x,R_y^y\}}u_{c_i^I}\Big(\Pi_{c_i^I}-\frac{\epsilon^{ij}}{4\pi}c_j^J K^{IJ}-\alpha\Big)+\sum_{c_i^I\in\{\omega_i\}}u_{c_i^I}\Big(\Pi_{c_i^I}-\frac{\epsilon^{ij}}{4\pi}c_j^J K^{IJ}+l^{-1}\epsilon^{ij} r^j\alpha\Big)\\
    &+\alpha (\partial_a R_t^a+\epsilon^{ab}\omega_a R^b_t-\epsilon^{ab}\omega_t R^b_a-l^{-1}\epsilon^{ai}\partial_a\omega_t r^i),
\end{split}
\end{equation}
where, in terms of the form $u\Phi$, the coefficient $u$ is an arbitrary function on the phase space and $\Phi$ is some primary constraint. In addition to the primary constraint imposed on the phase space, we need to ensure that the time evolution of the constraint functionals remains (weakly) zero, i.e., $\{\Phi,\mathcal{H}^G\}\approx 0$, thereby enforcing secondary constraints. Requiring the Poisson brackets $\{\Pi_{c_t^I},\mathcal{H}\}\approx 0$ introduces additional constraints $\chi$ whereas $\{\Pi_\alpha,\mathcal{H}\}\approx 0$ can be enforced by solving for the coefficients $u_{c_i^I}$. We can now construct an extended Hamiltonian that includes the new constraints:
\begin{equation}\label{SMeqn23a}
\begin{split}
    \mathcal{H}^G_E=&\sum _{c_t^I} u_{c_t^I} \Pi_{c_t^I}+u_{\alpha}\Pi_{\alpha}+\sum_{c_t^I\in\{\omega_t\}} v_{c_t^I}\Big(\frac{\epsilon^{ij}}{2\pi} F^J_{[ij]} K^{IJ}-l^{-1}\epsilon^{ai}\partial_a (r^i\alpha) +\epsilon^{ab}R^b_a\alpha\Big)\\
    &+\sum_{c_t^I\notin \{R^x_t,R^y_t,\omega_t\}}v_{c_t^I}\frac{\epsilon^{ij}}{2\pi} F^J_{[ij]} K^{IJ}+\sum_{c_t^I\in\{R_t^a\}}v_{c_t^I}\Big(\frac{\epsilon^{ij}}{2\pi} F^J_{[ij]} K^{IJ}+\partial_a \alpha+\epsilon^{ab}\omega_b\alpha\Big)\\
    &+\sum_{c_i^I\notin \{R^x_x,R^y_y,\omega_i\}} u_{c_i^I}\Big(\Pi_{c_i^I}-\frac{\epsilon^{ij}}{4\pi}c_j^J K^{IJ}\Big)+\sum_{c_i^I\in\{R_x^x,R_y^y\}}u_{c_i^I}\Big(\Pi_{c_i^I}-\frac{\epsilon^{ij}}{4\pi}c_j^J K^{IJ}-\alpha\Big)\\
    &+\sum_{c_i^I\in\{\omega_i\}}u_{c_i^I}\Big(\Pi_{c_i^I}-\frac{\epsilon^{ij}}{4\pi}c_j^J K^{IJ}+l^{-1}\epsilon^{ij} r^j\alpha\Big),
\end{split}
\end{equation}
where, in terms of the form $v\chi$, the coefficient $v$ is an arbitrary function on the phase space and $\chi$ is some secondary constraint. The classification of constraints into first-class and second-class is more relevant to our discussion of canonical quantization. As described in \cite{dirac2013lectures,matschull1996diracscanonicalquantizationprogramme}, first-class constraints of the classical theory are imposed in the quantum counterpart of the theory by restricting the Hilbert space only to include states that are zero eigenvalues of the constraint operators. On the other hand, second-class constraints can be dealt with by using Dirac brackets instead of Poisson brackets while quantizing the theory. The constraints in the third and fourth lines of Eq. (\ref{SMeqn23a}) are second-class constraints, whereas the constraints in the first and second lines can be made first-class by taking their linear combination with the second-class constraints. The linear combination to make the constraint Eq. (\ref{SMeqn17aa})  first-class will be of the form
\begin{equation}
    \frac{4}{2\pi} \epsilon^{ij}\partial_i\omega_j\to\partial_i\Pi_{b_i}+\frac{4}{4\pi} \epsilon^{ij}\partial_i\omega_j,
\end{equation}
where we have taken the linear combination $\partial_i(\Pi_{b_i}-\frac{4}{4\pi}\epsilon^{ij}\omega_j)+\frac{4}{2\pi} \epsilon^{ij}\partial_i\omega_j$. Similar procedure can be repeated for the constraints in Eqs. (\ref{SMeqn19aa})-(\ref{SMeqn21aa}). We will underline the gauge field whenever it is introduced as a coefficient in the linear combination in order to emphasize that it should not be included inside Poisson brackets:
\begin{equation}
    \frac{\epsilon^{ij}}{2\pi}(\partial_i R_j^a+\epsilon^{ab}\omega_i R_j^b)\longrightarrow\partial_i\Pi_{B^a_i}+\frac{\epsilon^{ij}}{4\pi}\partial_i R_j^a+\frac{\epsilon^{ij}}{2\pi}\epsilon^{ab}\omega_i R_j^b-\frac{1}{4}\epsilon^{ab}\underline{R_i^b}\Big(\Pi_{b_i}-\frac{4\epsilon^{ij}}{4\pi}\omega_j\Big)+\epsilon^{ab}\underline{\omega_i}\Big(\Pi_{B^b_i}-\frac{\epsilon^{ij}}{4\pi}R^b_j\Big),
\end{equation}
\begin{equation}
\begin{split}
    \frac{\epsilon^{ij}}{2\pi}(2 k_1\partial_i a_j+k_2\partial_i \omega_j+\vec{k}_4.\vec{T}_{[ij]})\longrightarrow&\partial_i \Pi_{a_i}+\frac{\epsilon^{ij}}{4\pi}(2 k_1\partial_i a_j+k_2\partial_i \omega_j+k_4^a\partial_i R^a_j)+\frac{\epsilon^{ij}}{2\pi}k_4^a\epsilon^{ab}\omega_i R^b_j\\
    &-\frac{k_4^a}{4}\epsilon^{ab}\underline{R_i^b}\Big(\Pi_{b_i}-\frac{4\epsilon^{ij}}{4\pi}\omega_j\Big)+k_4^a\epsilon^{ab}\underline{\omega_i}\Big(\Pi_{B^b_i}-\frac{\epsilon^{ij}}{4\pi}R^b_j\Big),
\end{split}
\end{equation}
\begin{equation}
    \begin{split}
        \frac{\epsilon^{ij}}{2\pi}(\partial_i B^a_{j}+\epsilon^{ab}\omega_i B^b_{j}+k_5^a \partial_i \omega_j+&k_4^a \partial_i a_j+\epsilon^{ab}k_4^b\omega_i a_j)\\
        \longrightarrow&\partial_i\Pi_{R_i^a}+\frac{\epsilon^{ij}}{4\pi}(\partial_i B^a_{j}+k_5^a \partial_i \omega_j+k_4^a \partial_i a_j)- \partial_a\alpha+\frac{\epsilon^{ij}}{2\pi}(\epsilon^{ab}\omega_i B^b_{j}+\epsilon^{ab}k_4^b\omega_i a_j)\\
        &+\underline{\omega_i}\epsilon^{ab}\Big(\Pi_{R^b_i}-\frac{\epsilon^{ij}}{4\pi}(k_5^b\omega_j+k^b_4 a_j+B^b_j)-\delta^i_b\alpha\Big)\\
        &-\frac{1}{4}\epsilon^{ab}(\underline{B^b_{i}}+k_4^b \underline{a_i}+k_5^b\underline{\omega_i}+4\pi \epsilon^{bi} \underline{\alpha})\Big(\Pi_{b_i}-\frac{4}{4\pi}\epsilon^{ij}\omega_j\Big)+\partial_a \alpha+\epsilon^{ab}\omega_b\alpha,
    \end{split}
\end{equation}
\begin{equation}
    \begin{split}
        \frac{\epsilon^{ij}}{2\pi}(-\epsilon^{ab}B^a_{i}R^b_j&+4\partial_i b_j+2k_3\partial_i\omega_j+k_5^a\partial_i R_j^a+k_2\partial_i a_j-k_4^a\epsilon^{ab}a_i R_j^b)\\
        \longrightarrow & \partial_i\Pi_{w_i}+\frac{\epsilon^{ij}}{4\pi}(4\partial_i b_j+2k_3\partial_i\omega_j+k_5^a\partial_i R_j^a+k_2\partial_i a_j)+l^{-1}\epsilon^{ij} r^j\partial_i\alpha+\frac{\epsilon^{ij}}{2\pi}(\epsilon^{ab}B^a_{i}R^b_j+k_4^a\epsilon^{ab}a_i R_j^b)\\
        &+\underline{R^a_i}\epsilon^{ab}\Big(\Pi_{R^b_i}-\frac{\epsilon^{ij}}{4\pi}(k_5^b\omega_j+k^b_4 a_j+B^b_j)+\delta^i_b \alpha \Big)-(\epsilon^{ab} \underline{B^b_{i}}+\epsilon^{ab}k_4^b \underline{a_i}+4\pi\delta^a_i \underline{\alpha})\Big(\Pi_{B^a_i}-\frac{1}{4\pi}\epsilon^{ij}R^a_j\Big)\\
        &-\frac{1}{4}k_5^b\epsilon^{ab} \underline{R^a_i}\Big(\Pi_{b_i}-\frac{4}{4\pi}\epsilon^{ij}\omega_j\Big)-l^{-1}\epsilon^{ai}\partial_a (r^i\alpha) +\epsilon^{ab}R^b_a\alpha,
    \end{split}
\end{equation}
The constraint $\Pi_\alpha\approx0$ can be made first-class by the following linear combination:
\begin{equation}
    \Pi_\alpha\to\Pi_\alpha-2\pi\epsilon^{ab}\Big(\Pi_{B^a_b}-\frac{1}{4\pi}\epsilon^{bd}R^a_d\Big)+\frac{2\pi}{4l}r^i\Big(\Pi_{b_i}-\frac{4}{4\pi}\epsilon^{ij}\omega_j\Big).
\end{equation}
Therefore, the maximal set of second-class constraints is saturated by the constraints in the third and fourth lines of Eq. (\ref{SMeqn23a}). The Dirac brackets between two gauge fields will be of the form
\begin{equation}\label{SMeqn24a}
    \{c^I_i,c^J_j\}_D=\{c_i^I,c_j^J\}-\{c^I_i,\Psi_\alpha\}(\Delta^{-1})_{\alpha\beta}\{\Psi_\beta,c^J_j\},
\end{equation}
where $\Psi_\mu$ is a second-class constraint, and this will result in the commutation relations Eq. (\ref{eqn13}) in the quantized theory.

We now describe an alternative method for constructing a phase space that satisfies the constraints discussed in the main text. In the case of $U(1)$ Chern-Simons theory, restricting the gauge fields to flat-connection configurations maps the theory to the classical mechanical problem of a charged particle in a constant magnetic field \cite{PhysRevB.40.7387}. Here, we follow a similar approach: we consider the theory defined on a square plane of side length $L$ and show that the Lagrangian density with various flux constraints can be expressed as a classical mechanical Lagrangian once certain boundary conditions are specified. We choose to work in the Coulomb gauge, where $B^a_t,b_t,\omega_t,R^a_t,a_t=0$ and the spatial divergence of all the gauge fields is zero (for example, $\partial_i a_i=0$), while implementing the following constraints:
\begin{equation}\label{SMeqn17}
    \epsilon^{ij}\partial_i\omega_j=0,
\end{equation}
\begin{equation}\label{SMeqn18}
    \epsilon^{ij}\partial_i a_j=0,
\end{equation}
\begin{equation}\label{SMeqn19}
    \epsilon^{ij}(\partial_i R_j^a+\epsilon^{ab}\omega_i R_j^b)=0,
\end{equation}
\begin{equation}\label{SMeqn20}
    \epsilon^{ij}(\partial_i B^a_{j}+\epsilon^{ab}\omega_i B^b_{j}+\epsilon^{ab}k_4^b\omega_i a_j)+\partial_a\alpha+\epsilon^{ab}\omega_b\alpha=0,
\end{equation}
\begin{equation}\label{SMeqn21}
    \epsilon^{ij}(-\epsilon^{ab}B^a_{i}R^b_j+4\partial_i b_j+k_5^a\partial_i R_j^a-k_4^a\epsilon^{ab}a_i R_j^b)-l^{-1}\epsilon^{ai}\partial_a(\alpha r^i)+\epsilon^{ab}R^b_a\alpha=0,
\end{equation}
\begin{equation}\label{SMeqn21a}
    \partial_a R_t^a+\epsilon^{ab}\omega_a R^b_t-\epsilon^{ab}\omega_t R^b_a-l^{-1}\epsilon^{ai}\partial_a\omega_t r^i=0.
\end{equation}
Since Eq. (\ref{SMeqn21a}) is identically zero in the Coulomb gauge, we can set the Lagrange multiplier field $\alpha=0$. Eq. (\ref{SMeqn17}), along with the Coulomb gauge condition, implies that the field $\omega_i$ is divergence-free and curl-free. The general solution for a vector field with these conditions is $\omega_i=\partial_i\varphi+\frac{q_i(t)}{L}$, where $\varphi$ is the solution of the 2-D Laplace's equation $\nabla^2 \varphi=0$ and $q_i(t)$ is a spatially constant (and dimensionless) temporally varying field. To select a unique solution, we introduce the Dirichlet boundary condition: $\varphi|_{boundary}=0$, hence, fixing the specific solution $\omega_i=\frac{q_i(t)}{L}$. Following an analogous procedure for Eq. (\ref{SMeqn18}), the field can be established to be of the form $a_i=\frac{z_i(t)}{L}$.

To solve for Eq. (\ref{SMeqn19}), we begin by describing the vector field with respect to the vector $q_i(t)$ as $R_i^a=(q_i \gamma^a+\epsilon^{ij}q_j \beta^a)/L$ where $\gamma^a$ and $\beta^a$ are space-time dependent scalar fields. We further simplify the equations by recasting the field $\beta^a=\lambda(x,t)F^a$ where 
\begin{equation}
    F^a=\begin{cases}
    \cos(q_i r^i/L) & a=x\\
    \sin(q_i r^i/L) & a=y.
\end{cases}
\end{equation}
The constraint equation Eq. (\ref{SMeqn19}) and the divergence-free condition can be written in terms of the new fields as 
\begin{equation}\label{SMeqn23}
    q_j\epsilon^{ij}\partial_i \gamma^a-q_iF^a\partial_i \lambda=0,
\end{equation}
\begin{equation}\label{SMeqn24}
    q_j\partial_j \gamma^a+q_j\epsilon^{ij}F^a\partial_i \lambda=0,
\end{equation}
respectively. The general solution of Eqs. (\ref{SMeqn23}) and (\ref{SMeqn24}) will be $\gamma^a=F^a q_i\partial_i\psi+g^a(t)$ and $\lambda=q_j\epsilon^{ij}\partial_i\psi+h(t)$ where the field $\psi$ is the solution of the elliptic partial differential equation (PDE)
\begin{equation}\label{SMeqn25}
    F^a \nabla^2\psi-L^{-1}\epsilon^{ab}F^b q_i \partial_i\psi=0.
\end{equation}
The weak maximum principle \cite{evans} for elliptic PDEs necessitates that the extremum of their solution can only be attained on the boundary. Therefore, imposing the Dirichlet boundary condition: $\psi|_{boundary}=0$ chooses the solution of Eq. (\ref{SMeqn25}) to be $\psi=0$. The solutions of Eqs. (\ref{SMeqn23}) and (\ref{SMeqn24}) will then be $\gamma^a=g^a(t)$ and $\lambda=h(t)$. The above discussion can be repeated for evaluating the solutions to Eqs. (\ref{SMeqn20}) and (\ref{SMeqn21}):
\begin{equation}
    B^a_{i}=(q_i G^a(t)+\epsilon^{ij}q_j F^a H(t)-k_4^a z_i)/L,
\end{equation}
\begin{equation}
b_i=\frac{Q_i(t)}{L}-\frac{F^a}{4L}(H g^a\epsilon^{ij}q_j
+G^a h\epsilon^{ij}q_j
+k_5^a h\epsilon^{ij}q_j).
\end{equation}
The discussion till now does not take into account the conservation of the number of lattice sites. In the Coulomb gauge, the area conservation condition derived in the previous sections will be of the form $\dot{R}_x^x+\dot{R}_y^y-l^{-1}(y\dot{\omega}_x-x\dot{\omega}_y)=0$. Upon the inclusion of this condition in $\mathcal{L}^G$, we obtain
\begin{equation}\label{SMeqn28}
\begin{split}
    \mathcal{L}^G=&\frac{1}{2\pi}\Bigl(\epsilon^{ij}(B^x_i+k_5^x \omega_i+k_4^x a_i)\dot{R}^x_j-(B^y_x+k_5^y \omega_x+k_4^y a_x)(\dot{R}_x^x-l^{-1}\epsilon^{ak}r^k\dot{\omega}_a)-(B^y_y+k_5^y \omega_y+k_4^y a_y)\dot{R}^y_x\\    &+4\epsilon^{ij}b_i\dot{\omega}_j+2k_3\epsilon^{ij}\omega_i\dot{\omega_j}+2k_1\epsilon^{ij}a_i\dot{a}_j+k_2\epsilon^{ij}a_i\dot{\omega}_j\Bigr).
\end{split}
\end{equation}
In terms of the newly introduced degrees of freedom, the time derivative of the gauge field $R_i^a$ can be calculated to be $\dot{R}_i^a=(\dot{q}_i g^a+q_i \dot{g}^a+\epsilon^{ij}\dot{q}_j h F^a+\epsilon^{ij}q_j \dot{h} F^a-\epsilon^{ij}\epsilon^{ab}q_j \dot{q}_k r^k h F^b/L)/L$. The spatial integrals in the action can now be evaluated over the Lagrangian density Eq. (\ref{SMeqn28}). The integrals relevant to the current discussion are
\begin{equation}
    \frac{1}{L^2}\iint 1 \ =1,
\end{equation}
\begin{equation}
    \frac{1}{L^3}\iint \ r^b=\frac{1}{2},
\end{equation}
\begin{equation}
    \frac{1}{L^2}\iint \ F^a=
    \begin{cases}
        \mathcal{I}_1[q_x,q_y]:=-\frac{\cos(q_x+q_y)-\cos(q_x)-\cos(q_y)+1}{q_x q_y}  & a=x\\
        \mathcal{I}_2[q_x,q_y]:=-\frac{\sin(q_x+q_y)-\sin(q_x)-\sin(q_y)}{q_x q_y} & a=y
    \end{cases},
\end{equation}
\begin{equation}
    \frac{1}{L^3}\iint \ r^k F^a=
    \begin{cases}
        \frac{\delta}{\delta q_k}\mathcal{I}_2[q_x,q_y] & a=x\\
        -\frac{\delta}{\delta q_k}\mathcal{I}_1[q_x,q_y] & a=y
    \end{cases},
\end{equation}
\begin{equation}
    \frac{1}{L^2}\iint \ F^a F^b=
    \begin{cases}
        \frac{1}{2}(\mathcal{I}_1[2q_x,2q_y]+1) & a=x,b=x\\
        \frac{1}{2}\mathcal{I}_2[2q_x,2q_y] & a=x,b=y \text{ or } a=y,b=x\\
        \frac{1}{2}(1-\mathcal{I}_1[2q_x,2q_y]) & a=y,b=y
    \end{cases},
\end{equation}
\begin{equation}
    \frac{1}{L^3}\iint \ r^k F^a F^b=
    \begin{cases}
        \frac{1}{4}\frac{\delta}{\delta q_k}\mathcal{I}_2[2q_x,2q_y]+\frac{1}{4} & a=x,b=x\\
        -\frac{1}{4}\frac{\delta}{\delta q_k}\mathcal{I}_1[2q_x,2q_y] & a=x,b=y \text{ or } a=y,b=x\\
        \frac{1}{4}-\frac{1}{4}\frac{\delta}{\delta q_k}\mathcal{I}_2[2q_x,2q_y] & a=y,b=y
    \end{cases}.
\end{equation}
Upon substituting the above integrals into the spatial integration of Eq. (\ref{SMeqn28}) and rewriting the gauge fields in terms of the new degrees of freedom introduced earlier, we obtain the Lagrangian $L^G$, which is a functional of a classical particle's coordinates in an unconstrained, multi-dimensional configuration space. For convenience, we can add a kinetic term corresponding to each degree of freedom (for example, $\frac{1}{2}m \dot{q}_x^2$ for $q_x$) and then let the mass go to zero at the end. The quantization of such a classical mechanical theory by replacing the Poisson brackets between the coordinates and their corresponding canonical momenta by commutators is straightforward.
\end{document}